\documentclass[aps,prd,12pt,onecolumn,notitlepage,superscriptaddress,nofootinbib,floatfix,longbibliography]{revtex4-2}
\usepackage[T1]{fontenc}
\usepackage{lmodern}
\usepackage[a4paper,margin=1.5cm,top=1.85cm,bottom=2.0cm]{geometry}
\usepackage{amsmath,amssymb,bm,graphicx,booktabs,mathtools,mathrsfs,microtype}
\usepackage{xcolor}
\definecolor{navy}{RGB}{28,57,116}
\usepackage[colorlinks=true,linkcolor=navy,citecolor=navy,urlcolor=navy]{hyperref}
\graphicspath{{figures/}}
\newcommand{\dd}{\mathrm{d}}
\newcommand{\eq}[1]{Eq.~\eqref{#1}}
\newcommand{\fig}[1]{Fig.~\ref{#1}}
\hypersetup{pdftitle={Interparticle potential and scattering in Lorentz violating quadratic gravity},pdfauthor={A. A. Ara\'ujo Filho and P. H. M. Barros}}
\newcommand{\twoplot}[4]{\begin{figure}[tbp]\centering\includegraphics[width=.494\linewidth]{#1}\hfill\includegraphics[width=.494\linewidth]{#2}\caption{#3}\label{#4}\end{figure}}
\ExplSyntaxOn
\ior_new:N \g_paper_bib_ior
\iow_new:N \g_paper_bib_iow
\ior_open:Nn \g_paper_bib_ior {bib.tex}
\iow_open:Nn \g_paper_bib_iow {bib.bib}
\ior_str_map_inline:Nn \g_paper_bib_ior
  { \iow_now:Nn \g_paper_bib_iow {#1} }
\ior_close:N \g_paper_bib_ior
\iow_close:N \g_paper_bib_iow
\ExplSyntaxOff
\begin{document}
\renewcommand{\baselinestretch}{1.12}\normalsize
\raggedbottom

\title{Anisotropic interactions and elastic scattering \texorpdfstring{\\}{ }in quadratic bumblebee gravity}

\author{A. A. Ara\'{u}jo Filho}
\email{dilto@fisica.ufc.br}
\affiliation{Departamento de F\'isica, Universidade Federal da Para\'iba, Caixa Postal 5008, 58051--970, Jo\~ao Pessoa, Para\'iba, Brazil.}
\affiliation{Departamento de F\'isica, Universidade Federal de Campina Grande, Caixa Postal 10071, 58429--900 Campina Grande, Para\'iba, Brazil.}
\affiliation{Center for Theoretical Physics, Khazar University, 41 Mehseti Street, Baku, AZ-1096, Azerbaijan.}

\author{P. H. M. Barros}
\email{phmbarros@ufpi.edu.br}
\affiliation{Departamento de Matemática e F\'{i}sica, Universidade  Estadual do Maranhão (UEMA), Caxias - MA, 65604-380, Brazil}

\begin{abstract}
We derive the interparticle potential in quadratic gravity coupled to a dynamical bumblebee field. For spacelike and null vacua, the Newtonian singularity cancels separately in each direction of momentum transfer. The radial slope at the origin is isotropic, and the first angular correction is quadratic in the separation. For a timelike vacuum at rest, the norm fluctuation can produce an oscillatory term whose residue vanishes at a particular choice of the curvature couplings. We compute the differential cross sections for electrons and scalar particles incident on a heavy source. For a beam inclined by $45^\circ$ to a spacelike vacuum and a deflection of $90^\circ$, we compare opposite detectors in the plane of the beam and the preferred direction. At small velocities and momentum transfers, the fourth root of the gravitational cross section ratio equals the axial to equatorial potential ratio at large distances. We obtain the same ratio for the long wavelength tensor speeds along these directions. Rotating the scattering plane at fixed transfer keeps a scalar contribution even for ultrarelativistic electrons. Finally, we evaluate the Lamb shifts of muonic hydrogen, deuterium and helium--4. For the spacelike solutions considered, with inverse ranges between $0.5$ and $10\,\mathrm{MeV}$.
\end{abstract}

\maketitle

\begingroup
\makeatletter
\let\l@subsection\@gobbletwo
\let\l@subsubsection\@gobbletwo
\def\l@f@section{\addpenalty{\@secpenalty}}
\def\toc@@font{\fontsize{9.8pt}{10.25pt}\selectfont}
\makeatother
\vspace{-1.5em}
\tableofcontents
\endgroup
\clearpage
\section{Introduction}\label{sec:intro}

Let us consider two particles at rest and rotate the line joining them while keeping their separation fixed. In the presence of a preferred direction, the energy of the pair can depend on its orientation. We may then ask whether the same angular dependence can be inferred from the scattering of one particle by the other. At small velocities, both calculations involve the perturbation of the time component of the metric generated by the source. For a relativistic particle, however, the spatial components of the metric also contribute. In this case, even a rotation of the scattering plane that leaves the momentum transfer unchanged can affect the differential cross section.

In particular, quadratic gravity gives a simple setting in which the range of the scalar interaction can be varied independently of the tensor dispersion relation. The inclusion of terms quadratic in the curvature improves the ultraviolet behavior of the graviton propagator and leads to a perturbatively renormalizable theory~\cite{Stelle77,Salvio18}. In the weak field regime, the exchange of a massive spin two field and a scalar field adds two Yukawa terms to the Newton potential~\cite{Stelle78}. Their relative strengths are fixed by the coupling of the metric to the energy--momentum tensor. In units of the Newtonian contribution, they are $-4/3$ and $1/3$, respectively. The coefficient of $1/r$ then vanishes at the origin, independently of the two masses. This cancellation has been investigated for polynomial theories with additional derivatives and for coincident and complex poles~\cite{Modesto15,Giacchini17}. The regularity of the derivatives of the potential imposes further conditions on the propagator~\cite{Giacchini19,BurzCommit}.

A vector field with a nonzero vacuum expectation value introduces an additional dependence on the direction of the exchanged momentum. In bumblebee gravity, the preferred direction arises through spontaneous Lorentz symmetry breaking~\cite{Kostelecky04,BK05}. Fluctuations along the vacuum can then modify the field of a stationary source~\cite{BFK08}. In this regard, the response depends on the equation obeyed by the norm of the vector and on the data imposed on its solutions. The effects of displacing the field from the minimum of its potential have been studied for static spherical configurations~\cite{BaileyMurray25}. The dynamical restrictions on the vector have also been examined in the post--Newtonian expansion and in analyses of the constraints and stability of the theory~\cite{ZhuPN26,BluhmConstraints08,Zhu26,BaileyStability26}.

The angular dependence of the gravitational interaction is of particular interest in tests of Lorentz symmetry. In the gravitational sector of the Standard Model Extension, the leading modifications of the Newton potential depend on the orientation of the source and the test body~\cite{Bailey06}. Operators of higher mass dimension can also generate anisotropic contributions proportional to $1/r^3$~\cite{Bailey15,Kostelecky17}. Searches for sidereal variations of the force between laboratory masses exploit precisely this dependence~\cite{Shao15,Shao16}. On the other hand, tests of the inverse square law at separations down to $52\,\mu\mathrm m$ constrain the strength and range of an isotropic Yukawa interaction~\cite{Lee20}. Keeping the symmetry breaking coefficients to all orders can give rise to more general radial profiles even in the isotropic limit~\cite{Bailey23}.

The relation between Lorentz symmetry breaking and higher derivatives has been investigated both for prescribed background coefficients and for a dynamical vector field~\cite{Hernaski14,Lehum24}. Recently, Alfaia \textit{et al.}~\cite{Alfaia26} studied the one loop divergences and classical solutions of quadratic gravity coupled to a bumblebee field. The propagation of gravitational perturbations in a preferred background has been addressed in the metric and metric--affine formulations~\cite{Maluf14,Liang22,Amarilo24,AFGW26,AFPalatini26}, as well as in the presence of Lorentz violating operators in the linearized gravitational action~\cite{Kostelecky16,AFMinimal26,AFProp26}. A distinction between propagation and exchange is particularly simple in quadratic gravity. The linearized Ricci scalar vanishes for a transverse traceless tensor wave. Varying the coefficient of $R^2$ leaves its dispersion relation unchanged, although it changes the field produced by a mass.

For the interparticle potential, Maluf \textit{et al.}~\cite{Maluf13} obtained an anisotropic correction and a contact interaction from the scattering amplitude of two scalar particles in bumblebee gravity. More recently, the nonrelativistic Breit potential for spinor matter~\cite{Breit26} and the effects of nonmetricity on electron scattering~\cite{AFNonmetric26} have been investigated in the metric--affine theory. In higher derivative gravity, the dependence on the matter source has been examined through fermion scattering, light deflection and interactions beyond the mass monopole~\cite{Ganjali20,Accioly15,AcciolyHerdy18,deBrito20}. Moreover, Cunha and Lehum~\cite{Cunha26} included the interference between photon and graviton exchange in the scattering of charged particles in dimensionless quadratic gravity. For an electron incident on a heavy source, this interference raises a practical question. How much of the angular variation of the gravitational amplitude survives in the presence of the Coulomb field?

An independent test of the radial dependence is given by muonic atoms. The $2S$ and $2P$ states have the same expectation value of $1/r$ in the nonrelativistic Coulomb problem. A finite range interaction lifts this degeneracy, with the largest sensitivity occurring when its range is comparable to the muonic Bohr radius. The proton radius puzzle motivated studies of light mediators and short distance modifications of gravity in these systems~\cite{Tucker11,Onofrio13,Dahia16}. Precision measurements in muonic hydrogen, deuterium and helium--4~\cite{AntogniniMuon13,PohlMuon16,KrauthMuon21}, together with calculations of nuclear structure effects~\cite{PachuckiMuon24}, allow us to test such interactions spectroscopically. In particular, Matias \textit{et al.}~\cite{MatiasMuon26} used the muonic helium Lamb shift and the difference between the squared deuteron and proton charge radii to constrain non--Newtonian gravity. The role of the nuclear form factors in Yukawa searches has also been investigated in Ref.~\cite{Huang26}. In quadratic gravity the massive contributions have opposite signs. 

In this work, we calculate the response of the metric to a conserved source, retaining the fluctuation of the bumblebee norm. In Sec.~\ref{sec:model}, we obtain the exchange amplitude and the tensor dispersion relation. In Sec.~\ref{sec:potential}, we derive the potential for timelike, spacelike and null vacua and examine whether the short distance cancellation holds before angular averaging. In Sec.~\ref{sec:scattering}, we relate the axial and equatorial potentials to the tensor speeds and two differential cross sections and distinguish a rotation of the outgoing momentum from a rotation of the scattering plane at fixed transfer. Finally, in Sec.~\ref{sec:atoms}, we determine which combinations of the residues and inverse ranges can be constrained by muonic spectroscopy. Our conclusions are presented in Sec.~\ref{sec:conclusion}.
\section{The bumblebee field in quadratic gravity}\label{sec:model}
\subsection{The action and the choice of background}

We consider the classical action of Alfaia \textit{et al.}~\cite{Alfaia26} with a Maxwell kinetic term for the bumblebee field. With signature $(+,-,-,-)$, $\hbar=c=1$ and $R^\rho{}_{\sigma\mu\nu}=\partial_\mu\Gamma^\rho_{\nu\sigma}-\partial_\nu\Gamma^\rho_{\mu\sigma}+\cdots$, the action reads
\begin{equation}
\begin{split}
S=\int\dd^4x\sqrt{-g}\,\bigg[&
 -F R+\beta R^2-\alpha R_{\mu\nu}R^{\mu\nu}
 -\frac14 B_{\mu\nu}B^{\mu\nu}-\frac{\lambda}{4}(B^\mu B_\mu-b^2)^2\\
 &+\xi B^\mu B^\nu R_{\mu\nu}+\zeta B^\mu B_\mu R\bigg]+S_{\rm m}[g,\Psi] .
\end{split}\label{eq:action}
\end{equation}
In \eq{eq:action}, $g$ denotes the determinant of the metric $g_{\mu\nu}$, with Levi--Civita connection $\Gamma^\rho_{\mu\nu}$ and associated covariant derivative $\nabla_\mu$. We take $R_{\mu\nu}=R^\rho{}_{\mu\rho\nu}$ and $R=g^{\mu\nu}R_{\mu\nu}$. The vector field strength is $B_{\mu\nu}=\partial_\mu B_\nu-\partial_\nu B_\mu$. The matter action $S_{\rm m}$ describes fields $\Psi$ minimally coupled to the metric. We include no direct coupling of these fields to $B_\mu$.

The coefficient $F$ sets the gravitational scale and has dimension of mass squared. The dimensionless parameters $\alpha$ and $\beta$ multiply the two curvature invariants, whereas the dimensionless couplings $\xi$ and $\zeta$ govern the interaction of the vector with curvature. The field $B_\mu$ has dimension of mass. Its potential has dimensionless strength $\lambda$ and fixes the signed vacuum norm $b^2$. In the notation of Eq.~(2) of Ref.~\cite{Alfaia26}, $F=\gamma/\kappa^2$, where $\gamma$ is the dimensionless coefficient of the Einstein term in units of the gravitational scale $\kappa^{-2}$. Their Ricci tensor coupling $\xi_1$ equals $\xi$, and the trace subtraction in that coupling gives $\zeta=\xi_2-\xi_1/4$, where $\xi_2$ multiplies $B^\mu B_\mu R$. Our normalization gives $\lambda=4\lambda_{\rm A}$, where $\lambda_{\rm A}$ is the coefficient of the squared norm deviation in that work.

In particular, we set the coefficient of $(\nabla_\mu B^\mu)^2$ to zero. We make this choice at tree level. Alfaia \textit{et al.}~\cite{Alfaia26} showed that the one loop divergences require a longitudinal counterterm. Including the corresponding kinetic operator in \eq{eq:action} would change the norm equation and the static response.

For $\lambda>0$, Minkowski spacetime and a constant $B_\mu=b_\mu$ with $b_\mu b^\mu=b^2$ solve the vacuum field equations. In addition to the timelike and spacelike vacua of Ref.~\cite{Alfaia26}, we consider $b^2=0$. In this case both $b_\mu=0$ and a nonzero null vector minimize the potential. A nonzero $b_\mu$ selects a preferred direction through spontaneous Lorentz symmetry breaking~\cite{Kostelecky04,BK05,BFK08,Lehum24}. We shall calculate the linear response about each such solution. The existence of the minimum of the potential alone does not establish the stability of the coupled system~\cite{BluhmConstraints08,Zhu26,BaileyStability26}. In particular, the sign of a residue in a classical exchange amplitude and the definition of a quantum state of positive norm are separate issues~\cite{Salvio18,Hernaski14}.

The spacetime metric is flat in the chosen vacuum. This differs from the effective dispersion relations for particles on curved backgrounds studied in Refs.~\cite{AFKR25,AFWorm25,AFBB26}. In the present case, an electron and a scalar particle probe the same metric Green function through different matrix elements of their energy--momentum tensors.

\subsection{Fluctuations of the norm}

Initially, let us write $g_{\mu\nu}=\eta_{\mu\nu}+h_{\mu\nu}$ and $B_\mu=b_\mu+a_\mu$. We raise the indices of the perturbations with the Minkowski metric $\eta_{\mu\nu}$. Since $g^{\mu\nu}=\eta^{\mu\nu}-h^{\mu\nu}+O(h^2)$, raising the index of $B_\mu$ also brings in the metric perturbation. Accordingly, the linear change in the norm is
\begin{equation}
 X\equiv\delta(B^\mu B_\mu)=2b^\mu a_\mu-b^\mu b^\nu h_{\mu\nu}.
 \label{eq:X}
\end{equation}
A static mass can excite $X$ even in the absence of a direct coupling between the source and $B_\mu$. For a timelike background at rest, $b^\mu=(B,\mathbf 0)$ with $B=\sqrt{b^2}>0$, the second term in \eq{eq:X} is $-B^2h_{00}$, precisely the metric component entering the nonrelativistic potential.

The superscript $(1)$ will denote the part linear in the perturbations. In particular, $\Gamma^{(1)\rho}_{\mu\nu}$ is the linearized connection. It is convenient to define $A=F-\zeta b^2$, $f_{\mu\nu}=\partial_\mu a_\nu-\partial_\nu a_\mu$ and $D_{\mu\nu}=\partial_\mu a_\nu-b_\rho\Gamma^{(1)\rho}_{\mu\nu}$. Up to a total derivative, the contraction $B^\mu B^\nu R_{\mu\nu}$ equals $(\nabla_\mu B^\mu)^2-\nabla_\mu B^\nu\nabla_\nu B^\mu$. Since the covariant derivative of the background vanishes, only $D_{\mu\nu}$ is required to evaluate these two terms. The quadratic Lagrangian takes the form
\begin{equation}
\begin{split}
\mathcal L_2={}&
 \frac{A}{2}h^{\mu\nu}G^{(1)}_{\mu\nu}
 +\beta (R^{(1)})^2-\alpha R^{(1)}_{\mu\nu}R^{(1)\mu\nu}
 -\frac14 f_{\mu\nu}f^{\mu\nu}-\frac{\lambda}{4}X^2\\
 &+\xi\left[(D_\mu{}^\mu)^2-D_{\mu\nu}D^{\nu\mu}\right]
 +\zeta X R^{(1)}-\frac12 h_{\mu\nu}T^{\mu\nu},
\end{split}\label{eq:L}
\end{equation}
where $G^{(1)}_{\mu\nu}=R^{(1)}_{\mu\nu}-\eta_{\mu\nu}R^{(1)}/2$ is the linearized Einstein tensor. The variation of $S_{\rm m}$ defines the source by $\delta S_{\rm m}=-\tfrac12\int\dd^4 x\,T^{\mu\nu}\delta g_{\mu\nu}$ on the flat background. We assume $\partial_\mu T^{\mu\nu}=0$.

Varying \eq{eq:L} with respect to $a_\nu$, we obtain
\begin{equation}
 \partial_\mu f^{\mu\nu}-\lambda X b^\nu
 +2\xi b_\mu R^{(1)\mu\nu}+2\zeta b^\nu R^{(1)}=0.
 \label{eq:vec}
\end{equation}
Let us take the divergence of this equation. The Maxwell term vanishes by antisymmetry, whereas the contracted Bianchi identity gives $2\partial_\nu R^{(1)\mu\nu}=\partial^\mu R^{(1)}$. Defining $g_b=\xi+2\zeta$, we are left with
\begin{equation}
 (b\cdot\partial)\left[\lambda X-g_b R^{(1)}\right]=0.
 \label{eq:constraint}
\end{equation}
For a spacelike vector along the $z$ axis, $b^\mu=(0,0,0,B)$ with $B=\sqrt{-b^2}$, the quantity in brackets is independent of $z$. If it vanishes at spatial infinity, it vanishes everywhere. On the other hand, for $b^\mu=(B,\mathbf0)$, the same quantity is independent of time and may vary throughout space~\cite{BFK08}. Notice that by dividing the Fourier transform of \eq{eq:constraint} by the frequency before taking the static limit would discard this freedom.

\subsection{Metric response between conserved sources}

We use the Fourier convention $e^{-ip\cdot x}$, where $p^\mu=(\omega,\mathbf k)$ is the four momentum of the perturbation, $\omega$ its frequency and $\mathbf k$ its wave vector. For $b^\mu=(b^0,\mathbf b)$, we write $s=p^2=\omega^2-|\mathbf k|^2$ and $w=b\cdot p=b^0\omega-\mathbf b\cdot\mathbf k$. We also introduce the invariant
\begin{equation}
 Q=b^2s-w^2.
 \label{eq:inv}
\end{equation}
For $s\ne0$ we choose $p^\mu h_{\mu\nu}=0$. In this gauge the linearized Ricci tensor reads
\begin{equation*}
 R^{(1)}_{\mu\nu}=\frac12(s h_{\mu\nu}+p_\mu p_\nu H),
\end{equation*}
where $H=\eta^{\mu\nu}h_{\mu\nu}$. Taking the trace gives $R^{(1)}=sH$. Therefore, for $w\ne0$, \eq{eq:constraint} fixes the fluctuation of the norm,
\begin{equation}
 X=\frac{g_b}{\lambda}sH.
 \label{eq:normsolution}
\end{equation}

The projector $\theta_{\mu\nu}=\eta_{\mu\nu}-p_\mu p_\nu/s$ selects the subspace orthogonal to $p^\mu$. The projected background $c_\mu=\theta_{\mu\nu}b^\nu$ has squared norm $C=c^2=Q/s$. We denote the transverse part of the vector perturbation by $a_{\perp\mu}=\theta_{\mu\nu}a^\nu$. Writing $v_\mu=h_{\mu\nu}c^\nu$, the transverse projection of \eq{eq:vec} gives
\begin{equation*}
 -s a_{\perp\mu}+\xi s v_\mu+(2\zeta sH-\lambda X)c_\mu=0 .
\end{equation*}
Upon substituting \eq{eq:normsolution}, the terms proportional to $\zeta$ cancel. We obtain
\begin{equation}
 a_{\perp\mu}=\xi(v_\mu-Hc_\mu).
 \label{eq:transversea}
\end{equation}
Finally, we use $a_\mu=a_{\perp\mu}+p_\mu(p\cdot a)/s$ in \eq{eq:X}. With $d=c\cdot v$, the longitudinal component follows from
\begin{equation}
 p\cdot a=\frac{s}{2w}\left(X+d-2c\cdot a_\perp\right).
 \label{eq:solvea}
\end{equation}
The factor $1/w$ in \eq{eq:solvea} explains why we must return to \eq{eq:vec} when $w=0$.

We now eliminate $a_\mu$ in \eq{eq:L}. Denoting the resulting metric operator by $\mathcal O$ and the contraction of two tensors by $h:T=h_{\mu\nu}T^{\mu\nu}$, we obtain $4\mathcal L_{\rm eff}=h:\mathcal O h-2h:T$, with
\begin{equation}
 h:\mathcal O h=
 \mathcal T(h:h-H^2)+\ell s^2H^2
 +2\xi s(Hd-v^2)+2\xi^2s(v-Hc)^2 ,
 \label{eq:O}
\end{equation}
where $\mathcal T=As-\alpha s^2-\xi w^2$ and $\ell=4\beta-2\alpha+g_b^2/\lambda$. The term proportional to $g_b^2/\lambda$ follows from substituting the norm fluctuation. The last term in \eq{eq:O} follows from the transverse vector. Both terms would be missed if the vector were held fixed in the perturbed action.

Varying the effective Lagrangian gives $\mathcal O h=T$ on the transverse subspace. We denote by $\mathcal G$ its inverse between conserved sources, so that $h=\mathcal G T$. For $C\ne0$, the projector along $c_\mu$ is $D_{\mu\nu}^{\parallel}=c_\mu c_\nu/C$. The complementary projector $R_{\mu\nu}^{\perp}=\theta_{\mu\nu}-D_{\mu\nu}^{\parallel}$ has trace two. Denoting $R^\perp:h$ by $X_1$ and $D^\parallel:h$ by $X_2$, we can write the scalar part of the perturbation as
\begin{equation*}
 h^{\rm S}_{\mu\nu}=\frac{X_1}{2}R^\perp_{\mu\nu}+X_2 D^\parallel_{\mu\nu}.
\end{equation*}
For this perturbation $H=X_1+X_2$ and $v_\mu=X_2c_\mu$. Substituting into \eq{eq:O} gives the quadratic form $U X_1^2+2J X_1 X_2+Z_s X_2^2$. It is convenient to introduce $a_0=A-\xi b^2$, $f_s=a_0-\alpha s$ and $q_b=\xi(4\xi-1)/2$. Collecting the coefficients of this quadratic form, we obtain the scalar matrix
\begin{equation}
\begin{pmatrix}U&J\\J&Z_s\end{pmatrix}=
\begin{pmatrix}
-s f_s/2+q_b Q+\ell s^2&-s f_s+\ell s^2\\ -s f_s+\ell s^2&\ell s^2
\end{pmatrix}.
\label{eq:block}
\end{equation}
The determinant $U Z_s-J^2=s^2\mathcal D$ defines the scalar denominator. The traceless perturbations within $R^\perp$ have coefficient $\mathcal T$. The perturbations with one index along $c_\mu$ and the other in $R^\perp$ have coefficient $\mathcal V$. We put $c_0=\alpha+3\ell/2$. Both $a_0$ and $c_0$ denote scalar coefficients throughout. The three denominators are
\begin{equation}
\begin{aligned}
\mathcal T&=s f_s+\xi Q,\\
\mathcal V&=s f_s+\xi^2 Q,\\
\mathcal D&=f_s(c_0s-a_0)+q_b\ell Q.
\end{aligned}
\label{eq:sectors}
\end{equation}

Let us now contract the inverse operator with a conserved source. We denote the trace of $T_{\mu\nu}$ by $\tau$, its contraction with $b^\nu$ by $j_\mu$ and the double contraction by $B_T=b\cdot j$. Conservation gives $c^\nu T_{\mu\nu}=j_\mu$, so the projection along $c_\mu$ is $z_T=D^\parallel:T=sB_T/Q$. The remaining trace is shared between two directions, giving $\rho_T=R^\perp:T/2=(\tau-z_T)/2$. In this manner, varying the source term with respect to $X_1$ and $X_2$ gives the column $(\rho_T,z_T)^{\rm T}$, where $\mathrm T$ denotes transposition. Inverting the matrix formed by the coefficients in \eq{eq:block}, we find
\begin{equation*}
 \begin{pmatrix} X_1\\X_2 \end{pmatrix}
 =\frac{1}{s^2\mathcal D}
 \begin{pmatrix}Z_s&-J\\-J&U\end{pmatrix}
 \begin{pmatrix}\rho_T\\z_T\end{pmatrix}.
\end{equation*}
For the vector part, we subtract from $j_\mu$ its component along $c_\mu$. The resulting squared norm is $j^2-Cz_T^2$. Either index of $T_{\mu\nu}$ can lie along $c_\mu$, so this sector contributes $N_{\rm V}=2(j^2-Cz_T^2)/C$ to $T:T$. The traceless part accounts for the remainder,
\begin{equation*}
 N_{\rm T}=T:T-2\rho_T^2-z_T^2-N_{\rm V}.
\end{equation*}
Adding the three contributions, we obtain
\begin{equation}
 T:\mathcal G T=\frac{N_{\rm T}}{\mathcal T}+
 \frac{N_{\rm V}}{\mathcal V}
 +\frac{Z_s\rho_T^2-2J\rho_T z_T+Uz_T^2}{s^2\mathcal D}.
 \label{eq:exchangeProjected}
\end{equation}
The inverse powers of $Q$ in the individual projections cancel in the sum. In terms of the original source, the contraction $T:h=T:\mathcal G T$ takes the form 
\begin{equation}
\begin{split}
 T:\mathcal G T={}&\frac{T:T-\tau^2/2}{\mathcal T}
 +\frac{\ell\tau^2}{4\mathcal D}
 +\frac{2s\xi(1-\xi)j^2}{\mathcal T\mathcal V}
 +\frac{\xi[f_s+2(\xi-1)\ell s]\tau B_T}{\mathcal T\mathcal D}\\
 &+\frac{\xi^2[(\xi-1)^2\ell s^2+(2\xi^2-\tfrac12)sf_s+q_b\xi Q]B_T^2}
 {\mathcal T\mathcal V\mathcal D}.
\end{split}\label{eq:exchange}
\end{equation}
All expressions above denote real bilinears, with momenta $p$ and $-p$ paired. For two distinct sources, the coefficient of the cross term divided by two gives $T_1:\mathcal G T_2$. This representation also applies at $Q=0$ by continuity whenever $w\ne0$ and the inverse is regular.

\subsection{Modified dispersion relation}

For a traceless tensor polarization orthogonal to $p_\mu$ and $b_\mu$, both $H$ and $v_\mu$ vanish. The source free equation reduces to $\mathcal T=0$. Defining $M^2=A/\alpha$ for $A,\alpha>0$, we find
\begin{equation}
 (\omega^2-k^2)\left(1-\frac{\omega^2-k^2}{M^2}\right)
 =\frac{\xi}{A}(b^0\omega-\mathbf b\cdot\mathbf k)^2 ,
 \label{eq:MDR}
\end{equation}
where $k=|\mathbf k|$. The term $R^2$ drops out since $R^{(1)}=0$. In the limit $\alpha\to0$ we recover the tensor cone of metric bumblebee gravity. Comparing the frequencies at fixed $\mathbf k$, the coupling of Refs.~\cite{Maluf14,Amarilo24} corresponds to $-\xi/A$, whereas that of Ref.~\cite{Liang22} corresponds to $\xi/A$. The same low frequency cone can occur in metric--affine gravity~\cite{AFGW26,AFPalatini26}. This agreement leaves the scalar denominator in \eq{eq:sectors} undetermined.

For a timelike vector at rest, we denote the dimensionless coupling $\xi B^2/A$ by $\delta_t$. Substituting $\omega^2=s+k^2$ into \eq{eq:MDR} yields
\begin{equation*}
 s^2-M^2(1-\delta_t)s+M^2\delta_t k^2=0 .
\end{equation*}
For a purely spacelike background, $b^\mu=(0,B\widehat{\mathbf b})$, the unit vector $\widehat{\mathbf b}$ specifies the preferred direction. We denote $\xi B^2/A$ in this vacuum by $\delta$, since $A=F-\zeta b^2$ depends on the signed norm. Only the component $k_\parallel=\widehat{\mathbf b}\cdot\mathbf k$ enters the correction, giving
\begin{equation*}
 s^2-M^2s+M^2\delta k_\parallel^2=0 .
\end{equation*}
Solving for $s$ and restoring the frequency, we obtain
\begin{equation}
\omega_{\pm}^2=k^2+\frac{M^2}{2}
\begin{cases}
1-\delta_t\ \pm\sqrt{(1-\delta_t)^2-4\delta_t k^2/M^2}, & b^2>0,\\[2pt]
1\ \pm\sqrt{1-4\delta k_\parallel^2/M^2}, & b^2<0,
\end{cases}
\label{eq:roots}
\end{equation}
where the upper and lower signs give the massive and light modes at small momentum, respectively. For a null background $b^\mu=B(1,\widehat{\mathbf b})$, where $B=b^0=|\mathbf b|>0$ in the chosen frame, the right hand side of \eq{eq:MDR} is $\xi B^2(\omega-k_\parallel)^2/A$. The term linear in $\omega$ distinguishes the two senses of propagation. In the first line of \eq{eq:roots} we assume $1-\delta_t>0$. The two tensor frequencies are real only where their squared values and the corresponding discriminant are nonnegative. For the two cases in \eq{eq:roots}, the residues of $1/\mathcal T$ at distinct real poles in $\omega^2$ have opposite signs~\cite{Stelle78,Salvio18}.

For a purely spacelike vacuum and $\mathbf k\perp\mathbf b$, the light solution has $s=w=0$. The projector $\theta_{\mu\nu}$ is then undefined, so we check this solution directly in \eq{eq:L}. For a transverse traceless wave, choose $p\cdot a=0$ and $2b\cdot a=b^\mu b^\nu h_{\mu\nu}$. In this manner, $X$ and $R^{(1)}_{\mu\nu}$ vanish. Moreover, $D_{\mu\nu}$ has zero trace and vanishes upon contraction with $p$ on either index. The source free equations are satisfied at $\omega^2=k^2$, in agreement with Ref.~\cite{Liang22}.

The light mode in a spatial vacuum obeys $\omega_-^2=k^2+\delta k_\parallel^2+\delta^2 k_\parallel^4/M^2+\cdots$. In particular, its first dispersive correction is quadratic in $\delta$. This differs from corrections linear in the preferred direction coupling that appear in the static interaction below. Such a distinction matters when relating propagation tests~\cite{Kostelecky16,AFProp26} to experiments involving virtual exchange. For a given momentum measure and particle content, the dispersion relation determines the density of states~\cite{AFHD21,AFGrand26}. For an exchanged field, we also need the residues and their contraction with the sources. In the present model, these quantities are fixed by \eq{eq:exchange}.
\section{Interparticle potential}\label{sec:potential}
\subsection{Static exchange and its normalization}

Let us consider two particles of masses $m_a$ and $m_b$ at rest with a common four velocity $u^\mu=(1,\mathbf0)$. The first particle, placed at the origin, has $T^{\mu\nu}=m_a u^\mu u^\nu\delta^{(3)}(\mathbf r)$, where $\delta^{(3)}$ is the three dimensional Dirac delta distribution. Since the source is stationary, the exchanged momentum is $p^\mu=(0,\mathbf q)$. We denote the response of $h_{00}$ per unit source mass by
\begin{equation*}
K(\mathbf q)=u^\mu u^\nu\mathcal G_{\mu\nu,\rho\sigma}(0,\mathbf q)u^\rho u^\sigma .
\end{equation*}
The second particle lies at $\mathbf r$ with $r=|\mathbf r|$. Its action to first order in the perturbation is
\begin{equation*}
S_b=-m_b\int\dd x^0\,\sqrt{1+h_{00}(\mathbf r)}
\simeq -m_b\int\dd x^0\,\left[1+\tfrac12 h_{00}(\mathbf r)\right].
\end{equation*}
The interaction energy is therefore $m_b h_{00}/2$. Fourier transforming the field generated by the first particle, we obtain the gravitational potential
\begin{equation}
V(\mathbf r)=\frac{m_a m_b}{2}
\int\frac{\dd^3\mathbf q}{(2\pi)^3}\,e^{i\mathbf q\cdot\mathbf r} K(\mathbf q).
\label{eq:static}
\end{equation}
In the Einstein limit of general relativity (GR) the kernel reduces to $-1/(2F\mathbf q^2)$. The transform of $1/\mathbf q^2$ is $1/(4\pi r)$, so \eq{eq:static} gives $V=-Gm_a m_b/r$ with $G=1/(16\pi F)$. This fixes the sign and normalization of the interaction.

We write $\mathbf q=t\mathbf n$, where $t=|\mathbf q|$ is the momentum transfer and $\mathbf n$ is a unit vector. With $x=t^2$, the invariant $s$ becomes $-x$. The component of $b^\mu$ along the source velocity enters the numerator through $u_b=(b\cdot u)^2$. The projection along the exchanged momentum gives $w=-t\,\mathbf b\cdot\mathbf n$. In this sese, $Q=-xY$, where $Y=b^2+(\mathbf b\cdot\mathbf n)^2$.

Initially, we take $w\ne0$. For the unit mass source $T^{\mu\nu}=u^\mu u^\nu$, the trace $\tau$ and the contraction $T:T$ are both unity. Moreover, $j_\mu=(b\cdot u)u_\mu$, so both $j^2$ and $B_T$ reduce to $u_b$. The tensor and vector terms in \eq{eq:sectors} involve the angular coefficients $L_1=a_0+\xi Y$ and $L_2=a_0+\xi^2Y$, respectively. For the scalar denominator, we substitute $f_s=a_0+\alpha x$ and collect the coefficient of $x$ in $-\mathcal D$, denoted by $L_s=a_0(\alpha+c_0)+q_b\ell Y$. This gives
\begin{equation}
\begin{aligned}
\mathcal T&=-x(L_1+\alpha x),\\
\mathcal V&=-x(L_2+\alpha x),\\
\mathcal D&=-(a_0+\alpha x)(a_0+c_0x)-q_b\ell xY =-\left(a_0^2+L_s x+\alpha c_0x^2\right).
\end{aligned}
\label{eq:staticden}
\end{equation}
Substituting the source contractions into \eq{eq:exchange}, we obtain
\begin{equation}
\begin{split}
K={}&\frac{1}{2\mathcal T}+\frac{\ell}{4\mathcal D}
-\frac{2x\xi(1-\xi)u_b}{\mathcal T\mathcal V}
+\frac{\xi[f_s+2(1-\xi)\ell x]u_b}{\mathcal T\mathcal D}\\
&+\frac{\xi^2[(1-\xi)^2\ell x^2-(2\xi^2-\tfrac12)xf_s-q_b\xi xY]u_b^2}
{\mathcal T\mathcal V\mathcal D}.
\end{split}\label{eq:fullK}
\end{equation}
For a purely spatial background only the first two terms survive. For a purely temporal background $w$ vanishes for every $\mathbf q$. In this case \eq{eq:constraint} leaves $X$ undetermined and we shall solve for it directly.
\subsection{Fourier transform for an arbitrary orientation}

At fixed $\mathbf n$, the kernel is a rational function of $x$. We first cancel any common factors of the numerator and denominator. The index $j=0$ labels the massless pole. We use $j>0$ to enumerate the remaining poles at $x=-\mu_j^2$, where $\mu_j$ is an inverse range. For simple poles, we write
\begin{equation}
K(x,\mathbf n)=\frac{R_0(\mathbf n)}{x}
+\sum_{j>0}\frac{R_j(\mathbf n)}{x+\mu_j^2(\mathbf n)} .
\label{eq:residues}
\end{equation}
For each pole we multiply $K$ by the corresponding denominator and then take the limit. In particular, $R_0=\lim_{x\to0}xK$. At a nonzero pole labelled by $j$, the residue is
\begin{equation*}
R_j=\lim_{x\to-\mu_j^2}(x+\mu_j^2)K .
\end{equation*}
The tensor and vector denominators in \eq{eq:staticden} give the squared inverse ranges $\mu_T^2=L_1/\alpha$ and $\mu_V^2=L_2/\alpha$, respectively. For the scalar modes, substituting $x=-\mu^2$ gives the quadratic equation $\alpha c_0\mu^4-L_s\mu^2+a_0^2=0$ in $\mu^2$. For $\alpha c_0\ne0$ its, roots are
\begin{equation}
\mu_\pm^2=\frac{L_s\pm\sqrt{L_s^2-4\alpha c_0a_0^2}}{2\alpha c_0}.
\label{eq:ranges}
\end{equation}
For simple roots only nonzero residues contribute. For example, the vector pole drops out of \eq{eq:fullK} when $u_b=0$. In general, $\mu_j$ depends on the direction of the exchanged momentum. The rest frequencies in \eq{eq:roots} follow from setting the spatial momentum to zero, whereas \eq{eq:ranges} follows from setting the frequency to zero.

For the transform below, we take $a_0$, $\alpha$ and $c_0$ positive and require $L_1$ and $L_2$ to be positive in every direction. To check whether a scalar pole lies on the integration contour, we write
\begin{equation*}
-\mathcal D=(a_0-\sqrt{\alpha c_0}\,x)^2+
 \left(L_s+2a_0\sqrt{\alpha c_0}\right)x .
\end{equation*}
It follows that $L_s>-2a_0\sqrt{\alpha c_0}$ suffices to exclude real poles at $t>0$. We choose $\operatorname{Re}\mu_j>0$ and combine complex conjugate roots. For $L_s\geq2a_0\sqrt{\alpha c_0}$ both scalar inverse ranges are real. At coincident poles we take the limit of their sum in \eq{eq:residues}, since the individual residues can diverge. Equivalently, a pole of order $n$ follows from
\begin{equation*}
\frac{1}{(x+\mu^2)^n}
=\frac{(-\partial_{\mu^2})^{n-1}}{(n-1)!}\frac{1}{x+\mu^2}.
\end{equation*}

At large $x$, both $\mathcal T$ and $\mathcal V$ approach $-\alpha x^2$, while $\mathcal D$ approaches $-\alpha c_0 x^2$ to leading order. In \eq{eq:fullK} the contributions linear in $u_b$ then start at order $x^{-3}$ and the one quadratic in $u_b$ starts at order $x^{-4}$. The first two terms give
\begin{equation}
K=-\frac{\mathcal C}{x^2}+\mathcal O(x^{-3}),
\label{eq:UV}
\end{equation}
where $\mathcal C=1/(2\alpha)+\ell/(4\alpha c_0)$ is independent of $\mathbf n$.
On the other hand, the expansion of \eq{eq:residues} yields
\begin{equation*}
K=\frac{1}{x}\left(R_0+\sum_{j>0}R_j\right)
-\frac{1}{x^2}\sum_{j>0}R_j\mu_j^2+\mathcal O(x^{-3}).
\end{equation*}
Comparing the coefficients of the first two powers of $1/x$, we obtain, for each direction $\mathbf n$,
\begin{equation}
\begin{aligned}
R_0+\sum_{j>0}R_j&=0,\qquad \, \,
\sum_{j>0}R_j\mu_j^2&=\mathcal C .
\end{aligned}
\label{eq:sumrules}
\end{equation}

The first identity simplifies the radial integral. Indeed, the measure contributes a factor $t^2$. Using $t^2/(t^2+\mu_j^2)=1-\mu_j^2/(t^2+\mu_j^2)$, we find
\begin{equation*}
t^2 K=-\sum_{j>0}\frac{R_j\mu_j^2}{t^2+\mu_j^2}.
\end{equation*}
Since $K$ is even under $\mathbf n\to-\mathbf n$, only the cosine in \eq{eq:static} contributes. With $z_r=\mathbf n\cdot\mathbf r$ and $\mu$ any one of the inverse ranges, the remaining radial integral reads
\begin{equation*}
\int_0^\infty\frac{\cos(t z_r)}{t^2+\mu^2}\,\dd t
=\frac{\pi}{2\mu}e^{-\mu |z_r|}.
\end{equation*}
Denoting the solid angle of $\mathbf n$ by $\dd\Omega_{\mathbf n}$ and the angular average by $\langle f\rangle_{\mathbf n}=(4\pi)^{-1}\int\dd\Omega_{\mathbf n}\,f(\mathbf n)$, we obtain
\begin{equation}
V(\mathbf r)=-\frac{m_a m_b}{8\pi}
\left\langle\sum_{j>0}R_j\mu_j
e^{-\mu_j|\mathbf n\cdot\mathbf r|}\right\rangle_{\mathbf n}.
\label{eq:directional}
\end{equation}
The momentum direction enters both the inverse ranges and the projection of the separation. In this manner, even for a fixed separation along $\widehat{\mathbf r}=\mathbf r/r$, the transform samples all momentum directions.

To isolate the monopole we average over $\widehat{\mathbf r}$ at fixed $\mathbf n$. Writing $v=\mathbf n\cdot\widehat{\mathbf r}$, we have
\begin{equation*}
\frac12\int_{-1}^{1}\dd v\,e^{-\mu_jr|v|}
=\frac{1-e^{-\mu_jr}}{\mu_jr}.
\end{equation*}
Using the first identity in \eq{eq:sumrules} once more gives
\begin{equation}
\overline V(r)=\frac{m_a m_b}{8\pi r}
\left\langle R_0+\sum_{j>0}R_j e^{-\mu_j r}\right\rangle_{\mathbf n}.
\label{eq:monopole}
\end{equation}
For an isotropic response this is the entire potential. In an anisotropic vacuum, it is the part of the potential that enters the first order shift of the centroid of an unpolarized atomic level.
\subsection{Spacelike vacuum}

Let us consider that $b^\mu=(0,B\widehat{\mathbf b})$ with $B>0$. We use $\widehat{\mathbf b}=\mathbf b/|\mathbf b|$ for the preferred spatial direction and $\chi$ for its angle with $\mathbf n$. Since $b^2=-B^2$, we have $a_0=A+\xi B^2$. The projection $Y=-B^2\sin^2\chi$ then gives $L_1=A+\xi B^2\cos^2\chi$. Moreover, the contraction $T_{\mu\nu}b^\nu$ vanishes for a static mass. Accordingly, \eq{eq:fullK} reduces to
\begin{equation}
K_{\rm sp}=-\frac{1}{2x(L_1+\alpha x)}
-\frac{\ell}{4[(a_0+\alpha x)(a_0+c_0x)-q_b\ell B^2 x\sin^2\chi]} .
\label{eq:spatial}
\end{equation}
The tensor contribution separates into a massless term and a massive one,
\begin{equation*}
-\frac{1}{2x(L_1+\alpha x)}
=-\frac{1}{2L_1}\left(\frac1x-\frac{1}{x+\mu_T^2}\right).
\end{equation*}
The massless residue is $R_0=-1/(2L_1)$ and the massive tensor residue is $R_T=-R_0$. Factoring the scalar denominator as $\alpha c_0(x+\mu_+^2)(x+\mu_-^2)$ gives
\begin{equation}
R_\pm=\pm\frac{\ell}{4\alpha c_0(\mu_+^2-\mu_-^2)} .
\label{eq:sres}
\end{equation}
In this manner, the tensor and scalar pairs satisfy the first identity in \eq{eq:sumrules} separately. Substituting $R_T$ and $R_\pm$ into \eq{eq:directional} gives the potential at any separation.

For a point mass the Fourier transform of the density is constant. The plane $\mathbf b\cdot\mathbf q=0$ has zero measure in \eq{eq:static}, and we continue \eq{eq:spatial} across it without adding an independent solution supported on the plane. In reconstructing the longitudinal vector in \eq{eq:solvea}, we can use a principal value inverse of $b\cdot\partial$. The two asymptotic values of this vector component along a line need not coincide. A source invariant under translations along $\mathbf b$ carries a delta function on the plane and requires the constrained solution given below.

To obtain the leading term at large distances, let $q_\parallel=\mathbf q\cdot\widehat{\mathbf b}$ and denote the transverse momentum by $\mathbf q_\perp$. The massless contribution to \eq{eq:spatial} is
\begin{equation*}
\frac{R_0}{x}=-\frac{1}{2A[\mathbf q_\perp^2+(1+\delta)q_\parallel^2]}.
\end{equation*}
For $\delta>-1$ the change of variable $q'_\parallel=\sqrt{1+\delta}\,q_\parallel$ makes the denominator isotropic. It contributes a factor $1/\sqrt{1+\delta}$ to the measure and replaces $r_\parallel$ in the Fourier phase by $r_\parallel/\sqrt{1+\delta}$. Let $\theta$ denote the angle between $\widehat{\mathbf r}$ and $\widehat{\mathbf b}$. Since $r_\parallel=r\cos\theta$ and $r_\perp=r\sin\theta$, the distance in the transformed integral is
\begin{equation*}
\sqrt{r_\perp^2+\frac{r_\parallel^2}{1+\delta}}
=r\sqrt{\frac{1+\delta\sin^2\theta}{1+\delta}}.
\end{equation*}
With $G_A=1/(16\pi A)$, the measure and the transformed distance give
\begin{equation}
V_{\rm sp}^{(0)}(r,\theta)=
-\frac{G_A m_a m_b}{r\sqrt{1+\delta\sin^2\theta}} .
\label{eq:ellipsoid}
\end{equation}
At fixed $r$ and positive $\delta$, the radial attraction in the equatorial plane is weaker than on the axis by a factor $1/\sqrt{1+\delta}$. In addition to the radial force, differentiating the potential with respect to $\theta$ gives the polar component
\begin{equation*}
F_\theta=-\frac{1}{r}\frac{\partial V_{\rm sp}^{(0)}}{\partial\theta}
=-\frac{G_A m_a m_b}{r^2}
\frac{\delta\sin\theta\cos\theta}{(1+\delta\sin^2\theta)^{3/2}}.
\end{equation*}
This component vanishes on the axis and in the equatorial plane. To first order in $\delta$, the angular factor in \eq{eq:ellipsoid} is $1-\delta/3+(\delta/3)P_2(\cos\theta)$, where $P_2(z)=(3z^2-1)/2$ is the Legendre polynomial of degree two. A measurement of the Newton constant can absorb the isotropic rescaling. The quadrupole remains, as in the weak field analysis of Refs.~\cite{Bailey06,Maluf13}.

There is a second angular contribution with a different radial dependence. Expanding \eq{eq:spatial} at small $x$ gives
\begin{equation}
K_{\rm sp}=-\frac{1}{2L_1 x}
+\frac{\alpha}{2L_1^2}-\frac{\ell}{4a_0^2}+\mathcal O(x).
\label{eq:lowK}
\end{equation}
The constant scalar term gives a delta function at the origin. The tensor coefficient of $x^0$ depends on $\chi$. Its expansion reads
\begin{equation*}
\frac{\alpha}{2L_1^2}
=\frac{\alpha}{2A^2}
-\frac{\alpha\delta}{A^2}\frac{q_\parallel^2}{\mathbf q^2}
+\mathcal O(\delta^2).
\end{equation*}
The first term again gives a contact interaction. In the second one, multiplication by $q_\parallel^2$ corresponds to $-\partial_\parallel^2$ in coordinate space, where $\partial_\parallel=\widehat{\mathbf b}\cdot\boldsymbol\nabla$. In this manner, for $r>0$,
\begin{equation*}
\partial_\parallel^2\frac{1}{4\pi r}
=\frac{3r_\parallel^2-r^2}{4\pi r^5}
=\frac{P_2(\cos\theta)}{2\pi r^3}.
\end{equation*}
Inserting this derivative into \eq{eq:static} and using $M^2=A/\alpha$, we obtain at separations much larger than the ranges of the massive modes
\begin{equation}
V_{\rm sp}=-\frac{G_Am_a m_b}{r}
\left[\frac{1}{\sqrt{1+\delta\sin^2\theta}}
-\frac{4\delta}{M^2r^2}P_2(\cos\theta)
+\mathcal O\!\left(\frac{\delta^2}{M^2r^2},\frac{1}{M^4r^4}\right)\right].
\label{eq:tail}
\end{equation}
We have omitted exponentially decreasing terms. To first order in $\delta$, the $1/r^3$ correction changes sign at $\cos^2\theta=1/3$. Its vanishing angular average makes it inaccessible to a measurement of the monopole alone. Anisotropic inverse powers of the separation also arise in searches for short range Lorentz violation~\cite{Bailey15,Kostelecky17}. Bailey \textit{et al.}~\cite{Bailey23} examined the isotropic limit to all orders in the symmetry breaking coefficients. In \eq{eq:tail}, the coefficient of the anisotropic correction is fixed by the same $\alpha$ and $\xi$ that govern \eq{eq:MDR}. The static correction is linear in $\delta$, although the quartic momentum term of the light wave is quadratic in $\delta$.

\subsection{Null vacuum and a moving preferred frame}

On the other hand, let us now consider $b^\mu=B(1,\widehat{\mathbf b})$. The vanishing norm sets both $A$ and $a_0$ equal to $F$. The angular projection reduces to $Y=B^2\cos^2\chi$. Since $u_b=B^2$ is nonzero, all five terms of \eq{eq:fullK} contribute in general. Let the index $i$ run over $T,V,+,-$, corresponding to the four possible nonzero poles. We clear their denominators and the massless factor by defining
\begin{equation}
\mathcal N(x)=x\prod_{i=T,V,+,-}(x+\mu_i^2)K(x,\mathbf n).
\end{equation}
The large momentum behavior in \eq{eq:UV} implies that $\mathcal N$ has degree at most three in $x$. For distinct nonzero inverse ranges, we cancel the factor $x+\mu_j^2$ and evaluate the remaining denominator at $x=-\mu_j^2$. This gives
\begin{equation}
R_j=-\frac{\mathcal N(-\mu_j^2)}
{\mu_j^2\displaystyle\prod_{i\ne j}(\mu_i^2-\mu_j^2)}.
\end{equation}
For the angular integration we choose the polar axis along $\widehat{\mathbf b}$ and measure the azimuth $\phi_q$ of $\mathbf n$ from the plane containing $\widehat{\mathbf r}$ and the polar axis. For $z=\cos\chi$, the projection $v$ in the radial integral becomes
\begin{equation*}
v=\mathbf n\cdot\widehat{\mathbf r}
=z\cos\theta+\sqrt{1-z^2}\sin\theta\cos\phi_q.
\end{equation*}
The integrand in \eq{eq:directional} is invariant under $\mathbf n\to-\mathbf n$. Integrating over one hemisphere, we obtain
\begin{equation}
V_{\rm null}=-\frac{m_a m_b}{8\pi}
\int_0^1\dd z\int_0^{2\pi}\frac{\dd\phi_q}{2\pi}
\sum_{j=T,V,+,-} R_j\mu_j e^{-\mu_j r |v|}.
\label{eq:null}
\end{equation}
As $z\to0$, $Y$ vanishes and $-\mathcal D$ tends to $(F+\alpha x)(F+c_0x)$. The tensor and vector poles then coincide with one scalar root at $x=-F/\alpha$. We combine the corresponding contributions before taking the limit. Equations~\eqref{eq:staticden} and \eqref{eq:null} apply also when $b^0$ and $|\mathbf b|$ are nonzero and unequal, upon restoring $a_0$, $Y$ and $u_b$ of that frame.

To isolate the long range interaction we keep the terms of order $x^{-1}$ in \eq{eq:fullK}. The term $\ell/(4\mathcal D)$ is finite at $x=0$. In the remaining terms we use the limits $f_s\to a_0$ and $\mathcal D\to-a_0^2$. Multiplying by $x$ and collecting powers of $u_b$, we find
\begin{equation*}
\begin{split}
R_0={}&-\frac{1}{2L_1}
+\frac{\xi u_b}{L_1L_2}\left[\frac{L_2}{a_0}-2(1-\xi)\right] +\frac{\xi^2u_b^2}{a_0^2 L_1L_2}
\left[\left(2\xi^2-\tfrac12\right)a_0+q_b\xi Y\right].
\end{split}
\end{equation*}
The last bracket equals $2\xi^2L_1-L_2/2$. Separating the terms with denominators $L_1$ and $L_2$, we obtain
\begin{equation}
R_0=-\frac{(1+\xi u_b/a_0)^2}{2L_1}
+\frac{2\xi^2u_b}{a_0 L_2}\left(1+\frac{\xi^2u_b}{a_0}\right).
 \label{eq:mixedR}
\end{equation}
The term with $L_2$ originates from the vector response. For either $\rho=\xi$ or $\rho=\xi^2$, let $D_\rho=a_0+\rho b^2$. We can transform the two denominators in $R_0/x$ separately, since
\begin{equation*}
x(a_0+\rho Y)=D_\rho\mathbf q_\perp^2+
\big(D_\rho+\rho|\mathbf b|^2\big)q_\parallel^2 .
\end{equation*}
Rescaling $q_\parallel$ as in \eq{eq:ellipsoid}, we find that the transform of $1/[x(a_0+\rho Y)]$ is $\mathcal J_\rho(\theta)/(4\pi r)$, where
\begin{equation*}
\mathcal J_\rho(\theta)=
[D_\rho(D_\rho+\rho|\mathbf b|^2\sin^2\theta)]^{-1/2}.
\end{equation*}
For a null vacuum, both values of $D_\rho$ reduce to $F$. With $e_1=\xi B^2/F$ and $e_2=\xi^2 B^2/F$, the leading potential at large distances reads
\begin{equation}
V_{\rm null}^{(0)}=-\frac{Gm_a m_b}{r}
\left[\frac{(1+e_1)^2}{\sqrt{1+e_1\sin^2\theta}}
-\frac{4e_2(1+e_2)}{\sqrt{1+e_2\sin^2\theta}}\right].
\label{eq:nullLong}
\end{equation}
A null vacuum can therefore affect the static force even though its norm vanishes. The contraction of the background with the velocity of the source supplies the scale $B$. In particular, the substitution $b^2=0$ in the potential of the purely spatial case would lose the second term of \eq{eq:nullLong}.

\subsection{Timelike vacuum and the static constraint}

Equation~\eqref{eq:constraint} fixes the derivative of $\lambda X-g_b R^{(1)}$ along $b^\mu$. For $b^\mu=B u^\mu$, this direction coincides with the time axis of the source. All static Fourier components then satisfy $w=0$. In particular, taking the limit of a time dependent solution of \eq{eq:normsolution} would impose an extra condition on $X$. We return to \eq{eq:L} and assume that both $h_{\mu\nu}$ and $a_\mu$ are independent of time. This choice excludes initial data for which the field strength is stationary while the longitudinal potential depends on time~\cite{BFK08}.

For a spacelike vacuum, the same calculation applies to the part of the source supported on the plane $w=0$. For either nonnull vacuum let $B=\sqrt{|b^2|}$ and $e^\mu=b^\mu/B$, with $\sigma=e^2$ equal to $+1$ or $-1$. Since $p\cdot e=0$, the tensor $P_{\mu\nu}=\theta_{\mu\nu}-\sigma e_\mu e_\nu$ projects onto the two directions orthogonal to both $p^\mu$ and $e^\mu$. We denote the trace of the metric perturbation on this plane by $r_{\rm s}=P:h$ and its projection along $e^\mu$ by $z_{\rm s}=e^\mu e^\nu h_{\mu\nu}$. The scalar part of the metric is then
\begin{equation*}
 h_{\mu\nu}^{\rm sc}=\frac{r_{\rm s}}{2}P_{\mu\nu}+z_{\rm s}e_\mu e_\nu .
\end{equation*}
The scalar part of $a_\mu$ has the form $u_{\rm s}e_\mu+a_p p_\mu$, where $u_{\rm s}=\sigma e^\mu a_\mu$ and $a_p=p\cdot a/s$. The longitudinal amplitude $a_p$ drops out of both the field strength and the norm at $w=0$. The metric trace is $H=r_{\rm s}+\sigma z_{\rm s}$. Equation~\eqref{eq:X} now reads $X=2\sigma B u_{\rm s}-B^2 z_{\rm s}$ and determines $u_{\rm s}$ in terms of $X$ and $z_{\rm s}$.

Since $P$ has trace two, the contraction $h^{\rm sc}:h^{\rm sc}$ is $r_{\rm s}^2/2+z_{\rm s}^2$. The Maxwell contribution to $4\mathcal L_2$ is $-2\sigma s u_{\rm s}^2$. Combining these terms with the two nonminimal couplings and the potential yields the scalar part in the absence of sources,
\begin{equation*}
\begin{split}
4\mathcal L_{\rm sc}^{(0)}={}&s(A-\alpha s)(r_{\rm s}^2/2+z_{\rm s}^2)
+s[-A+(4\beta-\alpha)s](r_{\rm s}+\sigma z_{\rm s})^2\\
&-\frac{\sigma s}{2B^2}(X+B^2z_{\rm s})^2
+2\sigma\xi s z_{\rm s}X+4\zeta s X(r_{\rm s}+\sigma z_{\rm s})-\lambda X^2 .
\end{split}
\end{equation*}
The source adds $-r_{\rm s}P:T-2z_{\rm s}e_\mu e_\nu T^{\mu\nu}$ to this expression. Varying with respect to the three amplitudes, we obtain
\begin{equation}
 \underbrace{\begin{pmatrix}
 s a &s d_s&s v_1\\
 s d_s&s c_s&s v_2\\
 s v_1&s v_2&h_X
 \end{pmatrix}}_{\mathcal K_\perp}
 \begin{pmatrix}r_{\rm s}\\z_{\rm s}\\X\end{pmatrix}
 =
 \begin{pmatrix}P:T/2\\e_\mu e_\nu T^{\mu\nu}\\0\end{pmatrix},
 \label{eq:wzero}
\end{equation}
where $\mathcal K_\perp$ is the matrix of the scalar equations. The $r_{\rm s}^2$ term gives $a=-A/2+(4\beta-3\alpha/2)s$, while the mixed term in $r_{\rm s}z_{\rm s}$ gives $d_s=\sigma[-A+(4\beta-\alpha)s]$. The Maxwell term shifts the coefficient of $z_{\rm s}^2$ so that $c_s=(4\beta-2\alpha)s-\sigma B^2/2$.

The mixing of $X$ with $r_{\rm s}$ comes entirely from the coupling to $R$, giving $v_1=2\zeta$. For $z_{\rm s}X$, the two curvature couplings and the Maxwell term give $v_2=\sigma(\xi+2\zeta-1/2)$. Finally, the coefficient of $X^2$ is $h_X=-\lambda-\sigma s/(2B^2)$.

For a unit mass at rest in the timelike frame ($\sigma=1$), the source column in \eq{eq:wzero} is $(0,1,0)^{\mathrm T}$. Since $h_{00}=z_{\rm s}$, the kernel is the second diagonal entry of the inverse. Removing the second row and column gives the cofactor $s a h_X-s^2v_1^2$. Factoring $s^2$ out of the determinant, we write $\det\mathcal K_\perp=s^2\mathcal P_\perp(s)$, where
\begin{equation*}
\mathcal P_\perp(s)=h_X(ac_s-d_s^2)-s(av_2^2-2d_s v_1v_2+c_s v_1^2).
\end{equation*}
Dividing the cofactor by the determinant gives
\begin{equation}
K_{\rm t}(x)=\left.\frac{a h_X-sv_1^2}{s\mathcal P_\perp(s)}\right|_{s=-x}.
\label{eq:time}
\end{equation}
At zero momentum $\mathcal P_\perp(0)=\lambda A(A-B^2/4)$, so the massless residue in $x$ is $R_0=-1/[2(A-B^2/4)]$. We assume $A>B^2/4$, so the massless term is attractive. Let $N(s)/[sP(s)]$ denote the fraction in \eq{eq:time} after cancellation of common factors. We denote the nonzero roots of $P$ by $s_j$. For each positive $s_j$ the inverse range is $\mu_j=\sqrt{s_j}$. For a complex pair we choose conjugate square roots with positive real parts. Near a simple root, $s-s_j=-(x+s_j)$, so the residue in the variable $x$ reads
\begin{equation*}
 R_j=-\frac{N(s_j)}{s_j P'(s_j)}.
\end{equation*}
The prime denotes differentiation with respect to $s$. The timelike vacuum preserves spatial rotations in this frame. It follows from \eq{eq:monopole} that
\begin{equation}
V_{\rm t}(r)=\frac{m_a m_b}{8\pi r}
\left[R_0+\sum_j R_j e^{-\sqrt{s_j}r}\right].
\label{eq:timeV}
\end{equation}
A negative $s_j$ requires a prescription on the integration contour, which we discuss below.

For a purely spatial vacuum, translation invariance of the source along $\mathbf b$ produces a factor $2\pi\delta(q_\parallel)$ in its Fourier transform. The source samples only the plane $w=0$. In this case $\sigma=-1$. Dividing out the density leaves the scalar source column $(1/2,0,0)^{\mathrm T}$ in \eq{eq:wzero}. The scalar part of $h_{00}$ is $r_{\rm s}/2$, which gives a factor $1/4$ multiplying the first diagonal entry of $\mathcal K_\perp^{-1}$. Subtracting the trace within $P$ leaves a traceless source with $00$ component $1/2$. Since this component has inverse propagator $s(A-\alpha s)$, the kernel on the plane is
\begin{equation}
K_{\rm plane}=\frac{1}{2s(A-\alpha s)}+\frac{c_s h_X-sv_2^2}{4s\mathcal P_\perp(s)} .
\label{eq:plane}
\end{equation}
For this extended source $\lim_{s\to0}s K_{\rm plane}=1/[2(A+B^2/4)]$. For a localized mass, taking $\chi\to\pi/2$ in \eq{eq:spatial} gives $\lim_{s\to0}sK_{\rm sp}=1/(2A)$. The difference comes from the independent norm fluctuation on $w=0$. Only the localized source leads to the three dimensional transform in \eq{eq:directional}.

For a null vacuum, the same translational symmetry of the source again selects $w=0$, but $b^\mu$ cannot be normalized. We can solve this case without introducing $e^\mu$. Let $\mathcal G_c$ denote the continuation of the metric inverse in \eq{eq:exchange} from $w\ne0$ to the plane. We write the departure of $a_{\perp\mu}$ from \eq{eq:transversea} as $y_\mu=a_{\perp\mu}-\xi(v_\mu-Hb_\mu)$ and introduce the tensor
\begin{equation*}
\mathcal U_{\mu\nu}=(2\xi-1)b_\mu b_\nu-
\left(2\xi b^2+\frac{g_b s}{\lambda}\right)\theta_{\mu\nu}.
\end{equation*}
Since $c_\mu=b_\mu$ on this plane, insertion of $a_{\perp\mu}$ in \eq{eq:X} gives
\begin{equation*}
X-\frac{g_b s H}{\lambda}=2b\cdot y+\mathcal U:h .
\end{equation*}
Completing the squares in $4\mathcal L_2$ leaves $-2s y^2-\lambda(2b\cdot y+\mathcal U:h)^2$ in addition to the continued metric action. Varying with respect to $y_\mu$ and contracting once with $b^\mu$, we find
\begin{equation*}
y_\mu=-\frac{\lambda b_\mu}{s+2\lambda b^2}\,\mathcal U:h .
\end{equation*}
Substitution into the metric equation gives
\begin{equation*}
h=\mathcal G_c T+\frac{\lambda s}{s+2\lambda b^2}
(\mathcal G_c\mathcal U)(\mathcal U:h).
\end{equation*}
We first contract this relation with $\mathcal U$ to solve for $\mathcal U:h$. Denoting the resulting inverse on $w=0$ by $\mathcal G_\perp$, we then contract with the conserved source to find
\begin{equation}
T:\mathcal G_{\perp}T=T:\mathcal G_c T+
\frac{\lambda s(T:\mathcal G_c\mathcal U)^2}
{s+2\lambda b^2-\lambda s\,\mathcal U:\mathcal G_c\mathcal U}.
\label{eq:orthogonal}
\end{equation}
For a null vacuum we set $b^2=0$ after cancellation of removable factors. The bilinears on the right are then regular at $Q=0$ away from the poles. A localized mass carries no $\delta(q_\parallel)$, so its potential in \eq{eq:null} receives no separate contribution from this plane.

\subsection{Oscillatory terms and boundary conditions}

The leading coefficient of $ac_s-d_s^2$ is $-2\alpha(3\beta-\alpha)$. In the timelike frame, multiplication by $h_X$ in \eq{eq:time} yields
\begin{equation*}
\mathcal P_\perp(s)=\frac{\alpha(3\beta-\alpha)}{B^2}s^3+\mathcal O(s^2).
\end{equation*}
For $\alpha>0$ and $3\beta>\alpha$ the polynomial is negative as $s\to-\infty$ and positive at $s=0$. At least one root is therefore negative. The observable contribution depends on the cofactor in \eq{eq:time}. For example, if $v_1=v_2=0$, the factor $h_X$ cancels from \eq{eq:time}. A pole at $s=-2\lambda B^2$ can then occur only if the metric denominator $ac_s-d_s^2$ also vanishes there.

For a simple negative root $s_j$ that survives the contraction, the radial contour crosses a pole at $t=\nu$, where $\nu=\sqrt{-s_j}$. We choose the Cauchy principal value by averaging the two prescriptions $\mathbf q^2-\nu^2\pm i0$. Their transforms are proportional to $e^{\mp i\nu r}$, so the average is real and gives
\begin{equation}
\int\frac{\dd^3\mathbf q}{(2\pi)^3}\,e^{i\mathbf q\cdot\mathbf r}
 \operatorname{PV}\frac{1}{\mathbf q^2-\nu^2} =\frac{\cos(\nu r)}{4\pi r}.
\label{eq:pv}
\end{equation}
We therefore replace $e^{-\sqrt{s_j}r}$ in \eq{eq:timeV} by $\cos(\nu r)$. The homogeneous solution $\sin(\nu r)/r$ is regular at the origin and decays at infinity. These conditions alone leave its amplitude free. We set this amplitude to zero, as prescribed by \eq{eq:pv}. The pole determines a spatial period $2\pi/\nu$. Dynamical stability would require the frequency dependent equations.

A useful check follows by setting $\alpha=\beta=\xi=\zeta=0$ while retaining $B$. With $\epsilon=B^2/(4F)<1$, the partial fractions of \eq{eq:time} are
\begin{equation*}
K_{\rm t}(x)=-\frac{1}{2F(1-\epsilon)}
\left[\frac1x-\frac{\epsilon}{x-2\lambda B^2(1-\epsilon)}\right].
\end{equation*}
Substituting into \eq{eq:static} and using \eq{eq:pv}, we obtain
\begin{equation}
V_{\rm t}(r)=-\frac{Gm_a m_b}{(1-\epsilon)r}
 \left[1-\epsilon\cos\!\left(\sqrt{2\lambda B^2(1-\epsilon)}\,r\right)\right].
 \label{eq:min}
\end{equation}
The oscillation persists because $-B^2h_{00}$ in \eq{eq:X} couples the stationary metric perturbation to the norm even when both nonminimal couplings vanish. As $B\to0$, \eq{eq:min} reproduces the Newton potential. For a nonzero oscillatory amplitude, $rV$ has no limit at infinity and the massless residue alone cannot define a long range Newton constant.

\subsection{Short distances and comparison with quadratic gravity}

To examine the origin, let us expand the exponential in \eq{eq:directional}. The term linear in the separation involves
\begin{equation*}
\left\langle|\mathbf n\cdot\mathbf r|
\sum_{j>0} R_j\mu_j^2\right\rangle_{\mathbf n}
=\frac{\mathcal C r}{2}\int_{-1}^1\dd v\,|v|
=\frac{\mathcal C r}{2},
\end{equation*}
where we used the second identity in \eq{eq:sumrules} before performing the angular integral. The value at zero separation is $V(0)=-m_a m_b\langle\sum_{j>0}R_j\mu_j\rangle_{\mathbf n}/(8\pi)$. At the next order the factor $(\mathbf n\cdot\mathbf r)^2$ remains inside the average. Writing $r_i$ and $n_i$ for the Cartesian components of $\mathbf r$ and $\mathbf n$, respectively, and summing repeated spatial indices, we find
\begin{equation}
V(\mathbf r)=V(0)+\frac{m_a m_b\mathcal C}{16\pi}r
-\frac{m_a m_b}{16\pi}r_i r_j
 \left\langle n_i n_j\sum_{k>0}R_k\mu_k^3\right\rangle_{\mathbf n}
 +\mathcal O(r^3).
 \label{eq:origin}
\end{equation}
The first sum rule removes the $1/r$ singularity for each direction of momentum transfer. The second fixes the same slope at the origin for all directions of separation. The first possible angular dependence is therefore of order $r^2$. For a timelike vacuum at rest, the coefficient of $s^2$ in the numerator $a h_X-sv_1^2$ of \eq{eq:time} is $-(4\beta-3\alpha/2)/(2B^2)$. Dividing by the leading term of $s\mathcal P_\perp$ gives \eq{eq:UV} with $\mathcal C$ replaced by
\begin{equation}
 \mathcal C_{\rm t}=\frac{4\beta-3\alpha/2}{2\alpha(3\beta-\alpha)}.
 \label{eq:ct}
\end{equation}
For a negative real $s_j$ in \eq{eq:timeV}, the expansion in \eq{eq:origin} is understood with the real part of each corresponding power of $\sqrt{s_j}$. These results require nonvanishing leading coefficients in the static denominators. If one removes the fourth derivatives before taking $r\to0$, the large momentum expansion changes, as illustrated by \eq{eq:min}.

Finiteness of $V(0)$ does not by itself imply finite tidal forces~\cite{Giacchini19,BurzCommit}. Indeed, the Hessian of the linear term in \eq{eq:origin} is proportional to $(\delta_{ij}-\widehat r_i\widehat r_j)/r$. For a nonzero slope, the acceleration has a finite limiting magnitude and a direction that depends on the path to the origin. For a localized source with $\mathbf b\ne0$, substituting $c_0=\alpha+3\ell/2$ into $\mathcal C$ gives $\mathcal C=(\alpha+2\ell)/(2\alpha c_0)$. In this view, the cusp disappears at $\ell=-\alpha/2$. In the strictly temporal case \eq{eq:ct} gives $\beta=3\alpha/8$ instead. The difference arises because the constraint on $X$ for $w\ne0$ adds $g_b^2/\lambda$ to $\ell$. These conditions concern the linear potential of a point source in \eq{eq:action}.

To recover quadratic gravity in empty Minkowski space, let $b_\mu$ vanish in the original action. The norm fluctuation then drops out and $\ell$ in the metric sector reduces to $4\beta-2\alpha$. The tensor denominator gives $m_2^2=F/\alpha$. The trace equation fixes $m_0^2=F/[2(3\beta-\alpha)]$. Substituting the curvature coefficients into the static kernel and separating the two massive poles gives
\begin{equation*}
 K_{\rm QG}(x)=-\frac{1}{2F}
 \left[\frac{1}{x}-\frac{4}{3(x+m_2^2)}+\frac{1}{3(x+m_0^2)}\right].
\end{equation*}
For positive squared masses, \eq{eq:monopole} then yields~\cite{Stelle78,Modesto15,Giacchini17}
\begin{equation}
 V_{\rm QG}(r)=-\frac{Gm_a m_b}{r}
 \left(1-\frac43 e^{-m_2r}+\frac13 e^{-m_0r}\right).
 \label{eq:Stelle}
\end{equation}
At the origin this gives $V_{\rm QG}(0)=-Gm_a m_b(4m_2-m_0)/3$. The coefficient of $r$ is $Gm_a m_b(4m_2^2-m_0^2)/6$. It vanishes for $m_0=2m_2$. The force near the origin changes sign as the scalar mass crosses twice the tensor mass. In Sec.~\ref{sec:scattering}, we shall encounter the same mass ratio in the nonrelativistic amplitude.

It is worth pointing out that setting $b_\mu=0$ at the outset differs from sending $B$ to zero in \eq{eq:solvea} at fixed $g_b\ne0$. The term $g_b^2/\lambda$ in $\ell$ survives in the latter procedure since solving for the longitudinal fluctuation involved division by $w$. For example, at $\xi=0$ the spatial result is precisely \eq{eq:Stelle} with $F$ replaced by $A$ and $m_0^2=A/c_0$. Agreement with the scalar mass at zero background requires $g_b^2/\lambda\to0$ as well. 

\subsection{Angular dependence at finite separation}

At fixed separation we expand the potential in Legendre polynomials $P_l$ of degree $l$, normalized by $P_l(1)=1$. The monopole corresponds to $P_0=1$ and the quadrupole to $P_2(\cos\theta)$, introduced after \eq{eq:ellipsoid}. We measure $r$ in units of $M^{-1}$ and $V$ in units of $G_A m_a m_b M$. The dimensionless coefficients $\mathcal U_l$ are defined by
\begin{equation}
 V(\mathbf r)=-G_Am_a m_bM
 \sum_{l=0,2,\ldots}\mathcal U_l(Mr)P_l(\cos\theta).
 \label{eq:mom}
\end{equation}
To project out the angular coefficients, we first expand $e^{-\mu_j r |v|}$ in Legendre polynomials at fixed $z=\cos\chi$, where $v=\mathbf n\cdot\widehat{\mathbf r}$. In this integral $\phi_q$ is the azimuth of $\mathbf n$ about $\widehat{\mathbf b}$. The integrand is even in $v$, so only even orders occur. The addition theorem gives
\begin{equation*}
 \int_0^{2\pi}\frac{\dd\phi_q}{2\pi}P_l(\mathbf n\cdot\widehat{\mathbf r})
 =P_l(z)P_l(\cos\theta).
\end{equation*}
Substituting the expansion into \eq{eq:directional} and comparing with \eq{eq:mom} gives
\begin{equation}
 \mathcal U_l=\frac{2A(2l+1)}{M}\int_0^1\dd z\,P_l(z)
 \sum_{j>0}R_j(z)\mu_j(z)\int_0^1\dd v\,P_l(v)e^{-\mu_j(z)rv}.
 \label{eq:mult}
\end{equation}
For $l=0$, the inner integral gives the monopole in \eq{eq:monopole}. In all three vacua we take $\alpha$ and $\lambda$ equal to unity and choose $\beta=2/3$. We set $\zeta$ to zero and fix $\xi=1/2$ with $B^2/A=0.6$.
For these couplings both $v_1$ and $v_2$ vanish. In the timelike case, the factor $h_X$ therefore cancels from \eq{eq:time}. In terms of $y=s/A$, the remaining polynomial is
\begin{equation*}
 \frac{a c_s-d_s^2}{A^2}=\frac{-17+53y-40y^2}{20}.
\end{equation*}
The two roots $s_\pm=A(53\pm\sqrt{89})/80$ are positive. This choice allows us to compare three decaying massive contributions in the spatial case with two in the timelike one. In particular, $\delta=0.3$ gives a low frequency tensor speed $\sqrt{1.3}$ parallel to a spacelike vacuum. A speed of this magnitude along the observed line of sight would be incompatible with the near coincidence of GW170817 and GRB~170817A under the usual assumptions on their emission times~\cite{GW170817}. Furthermore, \eq{eq:roots} restricts real tensor frequencies to $|k_\parallel|\leq M/(2\sqrt{\delta})$ in the spacelike example. The static calculation probes the zero frequency inverse operator. Its regularity is compatible with a loss of real frequencies at large wave numbers.

\twoplot{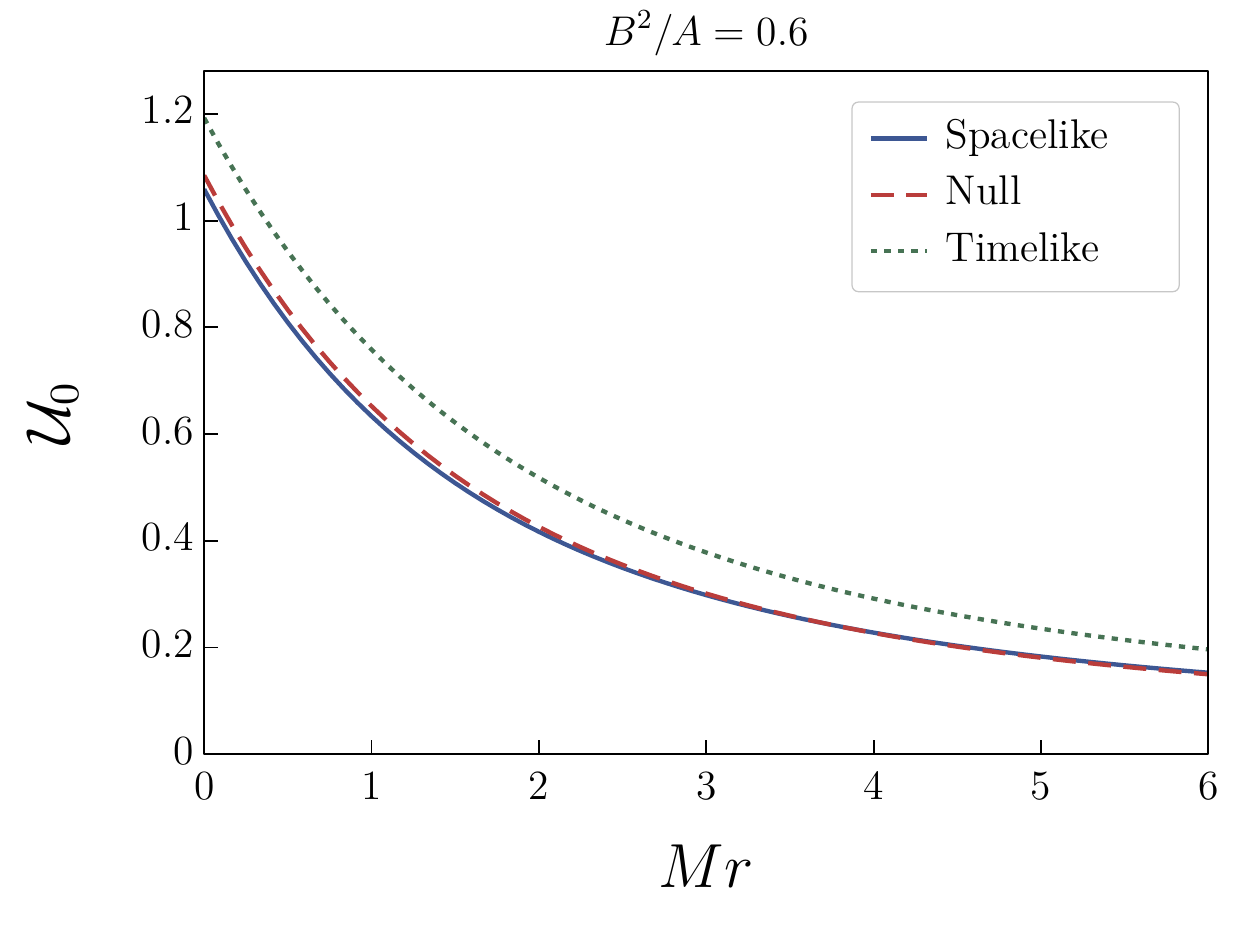}{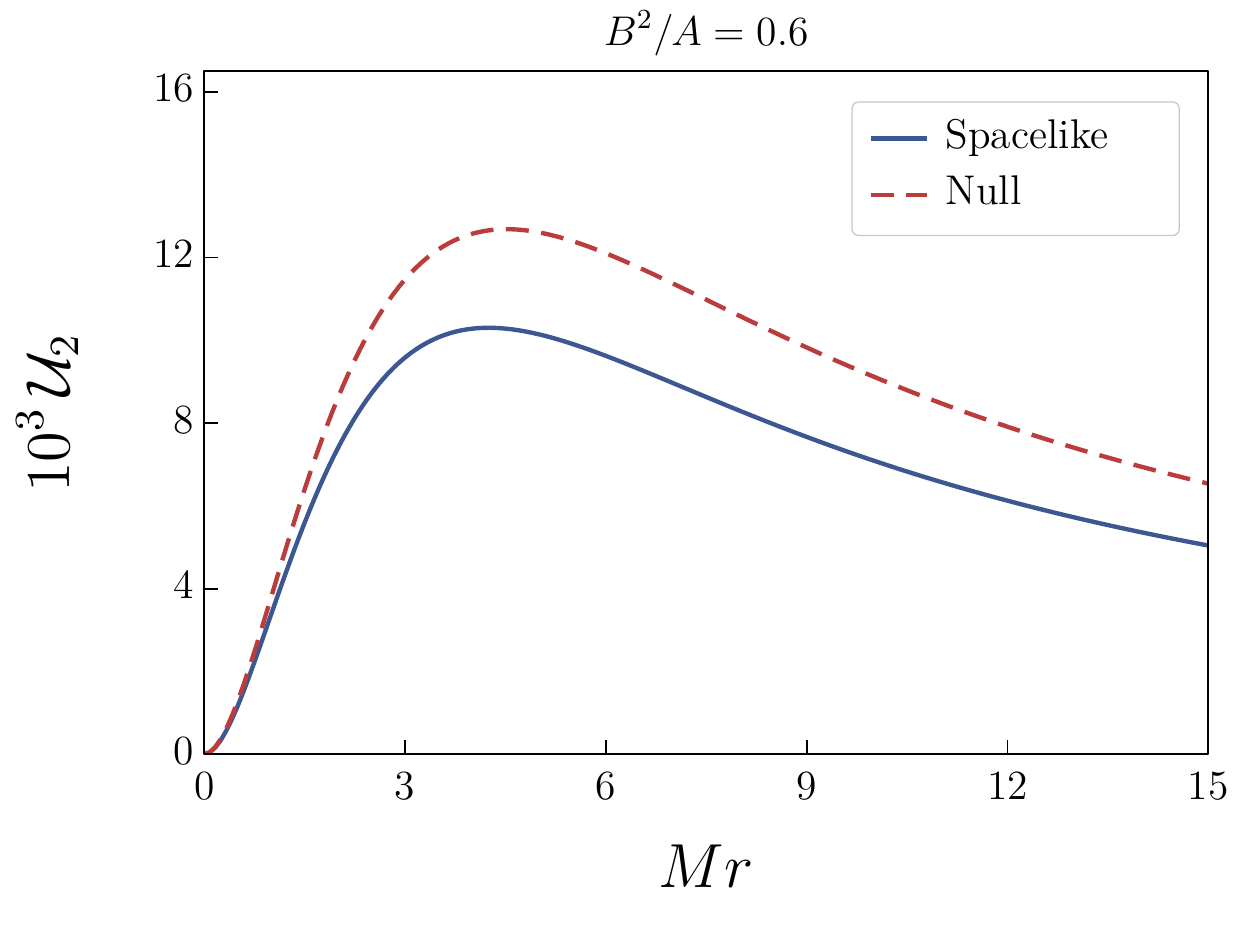}{The monopole of the gravitational potential is shown on the left for timelike, spacelike and null vacua. On the right, the quadrupole is shown for the spacelike and null vacua. It vanishes for a timelike vacuum at rest.}{fig:pot}

In the left panel of \fig{fig:pot}, $\mathcal U_0(0)$ is $1.193$, $1.059$ and $1.085$ for the timelike, spacelike and null configurations, respectively. The zero separation values are quite close for the last two cases. Their quadrupoles separate more clearly. At $Mr=5$ we find $\mathcal U_2=0.0101$ and $0.0126$, respectively. As shown in the right panel of \fig{fig:pot}, the quadrupole vanishes at the origin and at infinity. Close to the source it grows as $r^2$ by \eq{eq:origin}. Far from the source it falls as $1/r$ with the angular coefficients in Eqs.~\eqref{eq:ellipsoid} and \eqref{eq:nullLong}. In particular the ratio of the quadrupole to the monopole approaches a constant at large separations.

\subsection{Axial and equatorial potentials}

The coefficients in \fig{fig:pot} describe the angular content of the interaction. To obtain the potential along a given direction without truncating the multipole expansion, we return to \eq{eq:directional}. Along the preferred axis, $|\mathbf n\cdot\widehat{\mathbf r}|=|z|$. For an equatorial separation we choose the azimuthal origin along $\mathbf r$, so this projection becomes $\sqrt{1-z^2}|\cos\phi_q|$. The angular average of the exponential in the latter case reduces to
\begin{equation*}
 \frac{2}{\pi}\int_0^{\pi/2}\dd\phi_q\,
 \exp\!\left[-\mu_j(z)r\sqrt{1-z^2}\cos\phi_q\right].
\end{equation*}

\twoplot{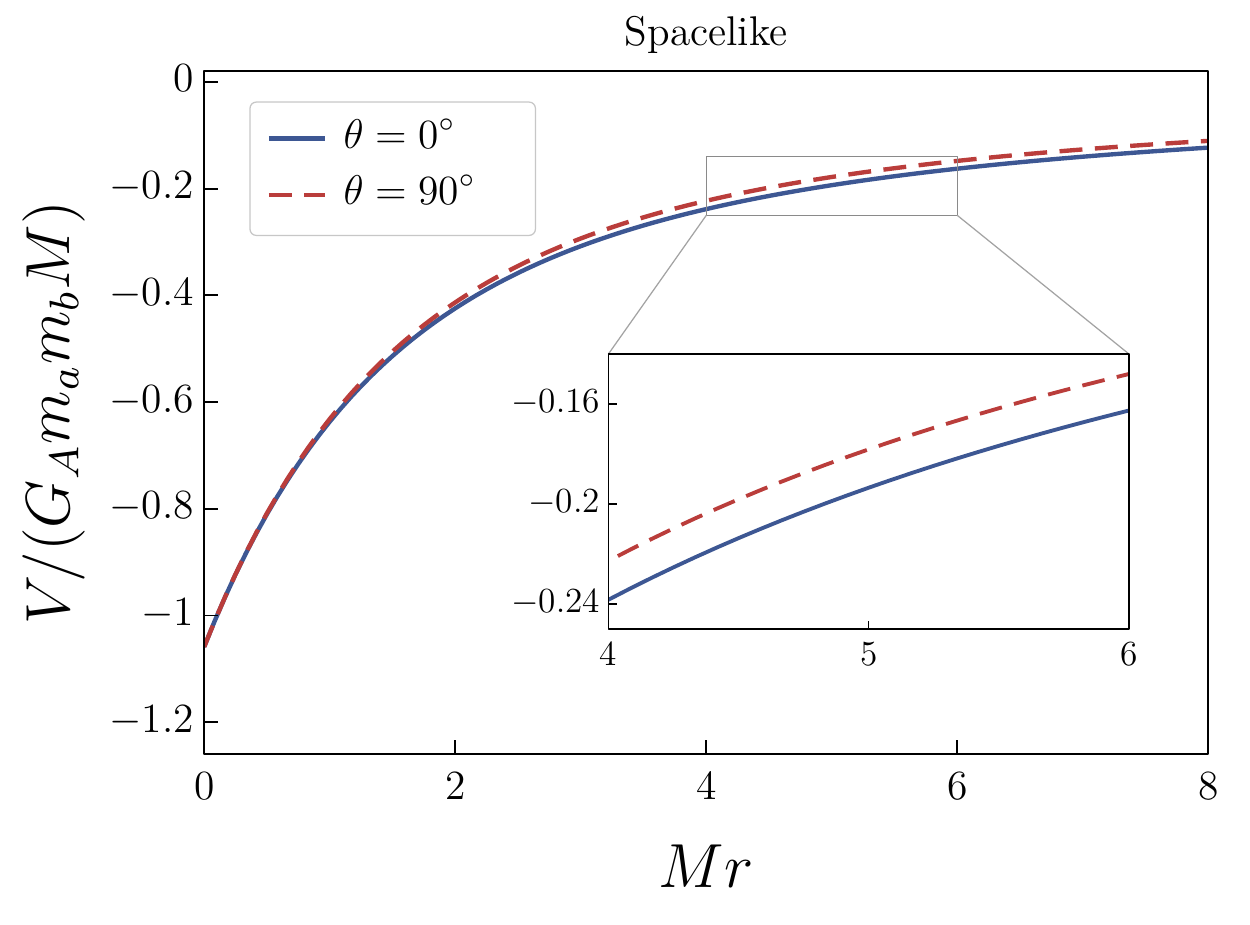}{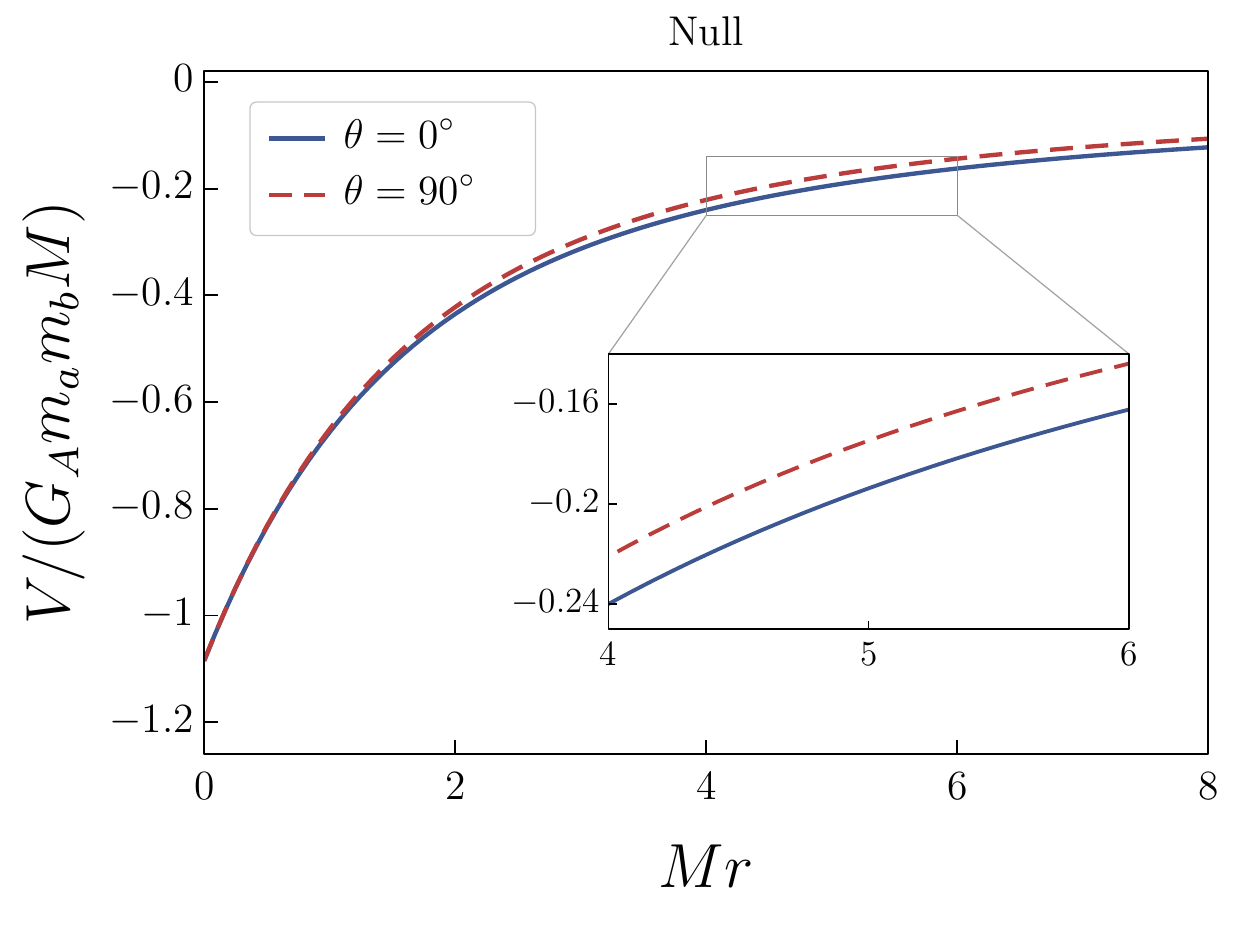}{Interparticle potential along the preferred axis and in the equatorial plane for a spacelike vacuum on the left and a null vacuum on the right. The insets magnify the same interval of separation.}{fig:profiles}

The two orientations in each panel of \fig{fig:profiles} give the same potential and slope at the origin. At $Mr=5$, the axial potentials in the two panels are still close, $-0.1934$ and $-0.1936$ in the chosen units. The corresponding equatorial values are $-0.1781$ and $-0.1746$. In this example, the larger anisotropy of the null vacuum comes mainly from the weaker equatorial attraction. Comparing only the two axial profiles would obscure this difference.

Taking the potential in the equatorial plane as a reference, we define the relative variation
\begin{equation}
 \mathcal C_V(r,\theta)=
 \frac{V(r,\theta)-V(r,\pi/2)}{V(r,\pi/2)} .
 \label{eq:contrast}
\end{equation}
For a negative equatorial potential, a positive $\mathcal C_V$ corresponds to a more negative potential. Inserting \eq{eq:mom} into \eq{eq:contrast}, we see that the monopole cancels from the numerator,
\begin{equation*}
 \mathcal C_V(r,\theta)=
 \frac{\displaystyle\sum_{l=2,4,\ldots}\mathcal U_l(Mr)
 \big[P_l(\cos\theta)-P_l(0)\big]}
 {\displaystyle\sum_{l=0,2,\ldots}\mathcal U_l(Mr)P_l(0)} .
\end{equation*}
Since $P_2(\cos\theta)-P_2(0)=3\cos^2\theta/2$, the leading quadrupolar correction gives $\mathcal C_V\simeq3\mathcal U_2\cos^2\theta/(2\mathcal U_0)$ for $|\mathcal U_2|\ll|\mathcal U_0|$ and negligible higher multipoles. At small $r$, \eq{eq:origin} gives $\mathcal C_V=O(r^2)$ provided $V(0)\ne0$. The direction independent slope cancels from the difference as well.

\twoplot{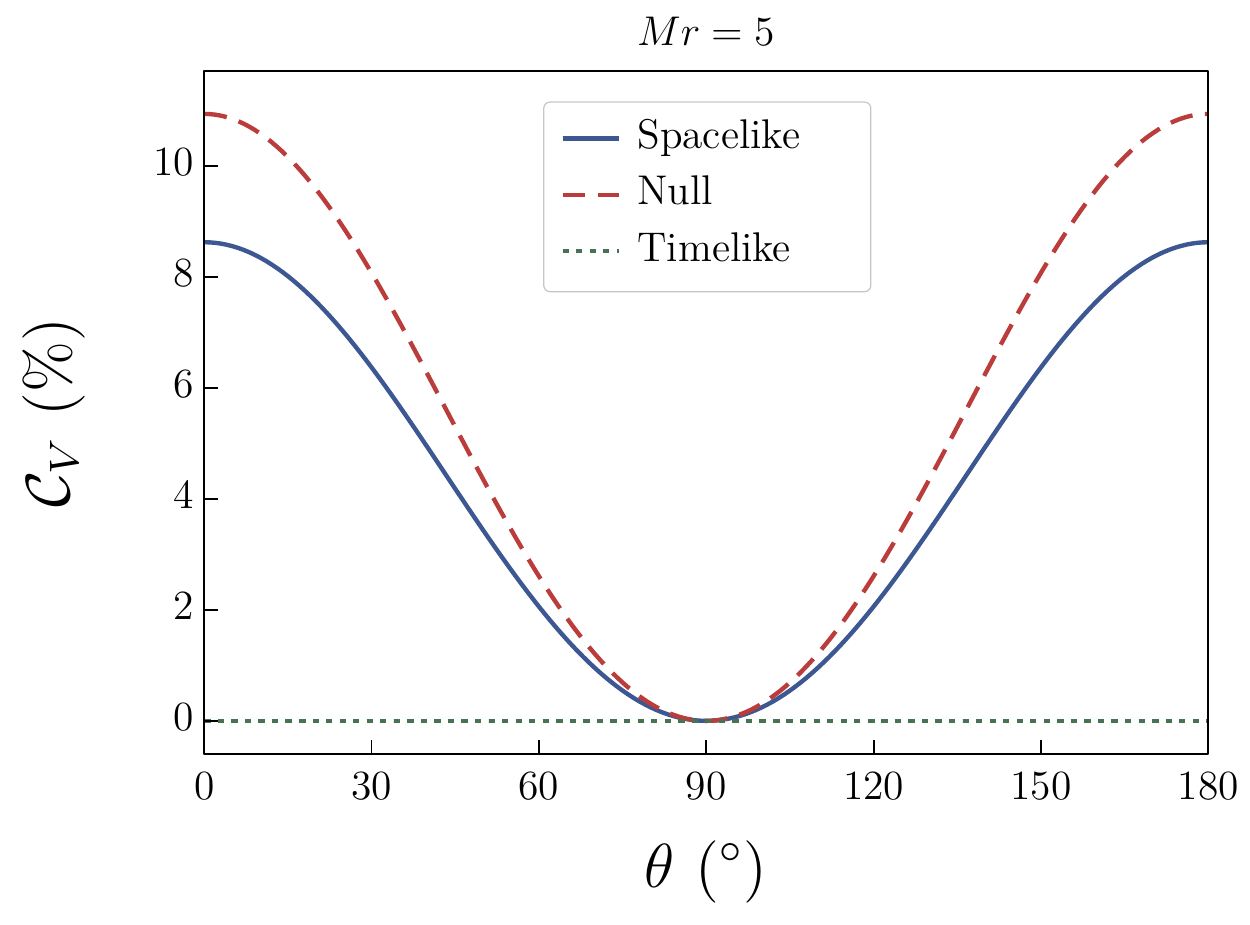}{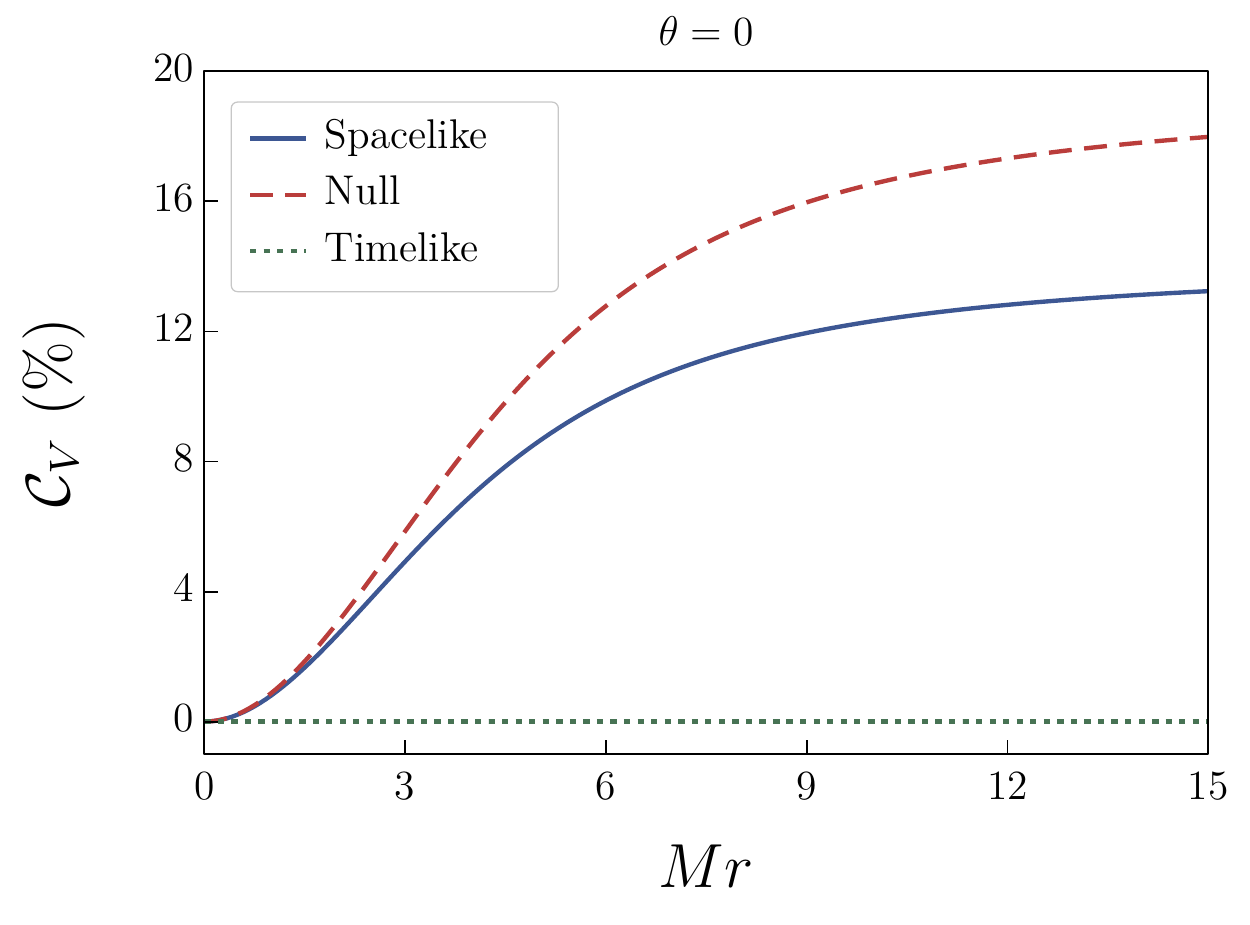}{Percentage change in the potential relative to its equatorial value. On the left, the orientation varies at fixed separation. On the right, the separation varies along the preferred axis. The timelike vacuum is at rest.}{fig:contrast}

The left panel of \fig{fig:contrast} shows the angular dependence at $Mr=5$. Along the preferred axis, the magnitude of the potential exceeds its equatorial value by $8.62\%$ for the spacelike vacuum and $10.93\%$ for the null vacuum. Reversing the separation leaves the interaction unchanged, even in the null case. Indeed, setting $\omega=0$ in the exchange removes the term odd in $k_\parallel$ present in the dispersion relation.

For the left panel we included even multipoles through $l=20$. Increasing the maximum order to $28$ and the quadrature order from $32$ to $42$ changed the curve by less than $10^{-7}$ percentage points. For the right panel we integrated \eq{eq:directional} directly along the axis and in the equatorial plane. The two calculations agree at $Mr=5$ to the same accuracy.

At large separations, the monopole and quadrupole of the spacelike and null potentials both decrease as $1/r$. The relative variations shown in the right panel of \fig{fig:contrast} therefore approach nonzero constants. For instance, dividing the axial potential in \eq{eq:ellipsoid} by its equatorial value gives
\begin{equation}
 \lim_{r\to\infty}\mathcal C_V^{\rm sp}(r,0)=\sqrt{1+\delta}-1 .
 \label{eq:axisLimit}
\end{equation}
For the parameters of \fig{fig:pot}, this amounts to $14.02\%$. For the null vacuum, the two angular factors in \eq{eq:nullLong} give an axial coefficient of unity and an equatorial coefficient of $1.69/\sqrt{1.30}-0.69/\sqrt{1.15}$. Their ratio gives a relative difference of $19.22\%$. 

\subsection{The oscillatory contribution in the timelike vacuum}

How sensitive is the timelike potential in the left panel of \fig{fig:pot} to the cancellation of the norm pole? Let us vary $\xi$ while keeping the other parameters fixed. In the rest frame of the vacuum, $v_1=0$ and the only dependence on $\xi$ in \eq{eq:time} comes from $v_2^2=(\xi-1/2)^2$. We denote the deviation from the cancellation point by $\epsilon_\xi=\xi-1/2$. With $y=s/M^2$ and $M^2=A$ for this example, the dimensionless polynomial $p_{\rm t}(y)=120\mathcal P_\perp(M^2 y)/A^2$ reads
\begin{equation}
 p_{\rm t}(y)=(6+5y)(17-53y+40y^2)+20\epsilon_\xi^2 y(3-7y).
 \label{eq:timepoly}
\end{equation}
The factor $6+5y$ also occurs in the numerator of \eq{eq:time}. At $\epsilon_\xi=0$ it cancels, leaving only the two positive roots already considered. For $\epsilon_\xi\ne0$, $p_{\rm t}(-6/5)<0$ and $p_{\rm t}(0)>0$. The negative root therefore moves into the interval $(-6/5,0)$, where the numerator is nonzero. The other two roots remain positive. Indeed, the polynomial is positive at $3/7$, negative at $(53-\sqrt{89})/80$ and positive for sufficiently large $y$.

Denoting the three roots by $y_j$, we evaluate the residue in \eq{eq:timeV} by differentiating \eq{eq:timepoly}. Relative to the massless pole, we obtain
\begin{equation}
 \frac{R_j}{R_0}=\frac{17(3-7y_j)(6+5y_j)}{3y_j p_{\rm t}'(y_j)} .
 \label{eq:timeratio}
\end{equation}
For the negative root $y_{\rm osc}$, \eq{eq:timepoly} gives $6+5y_{\rm osc}=O(\epsilon_\xi^2)$ near the cancellation point. In this manner, the oscillation loses its amplitude quadratically in $\epsilon_\xi$, while its wave number $\nu=M\sqrt{-y_{\rm osc}}$ approaches the nonzero value $M\sqrt{6/5}$.

\twoplot{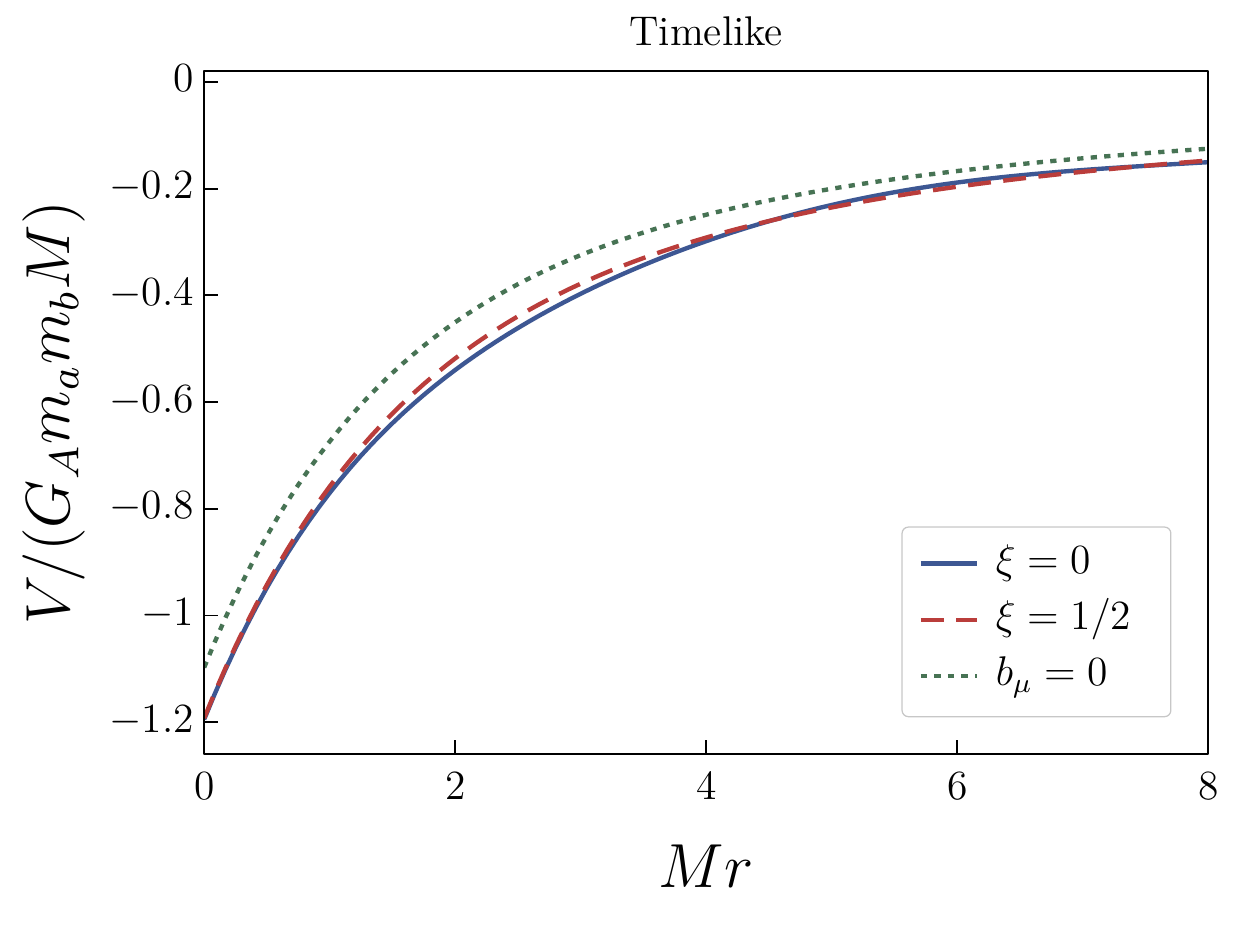}{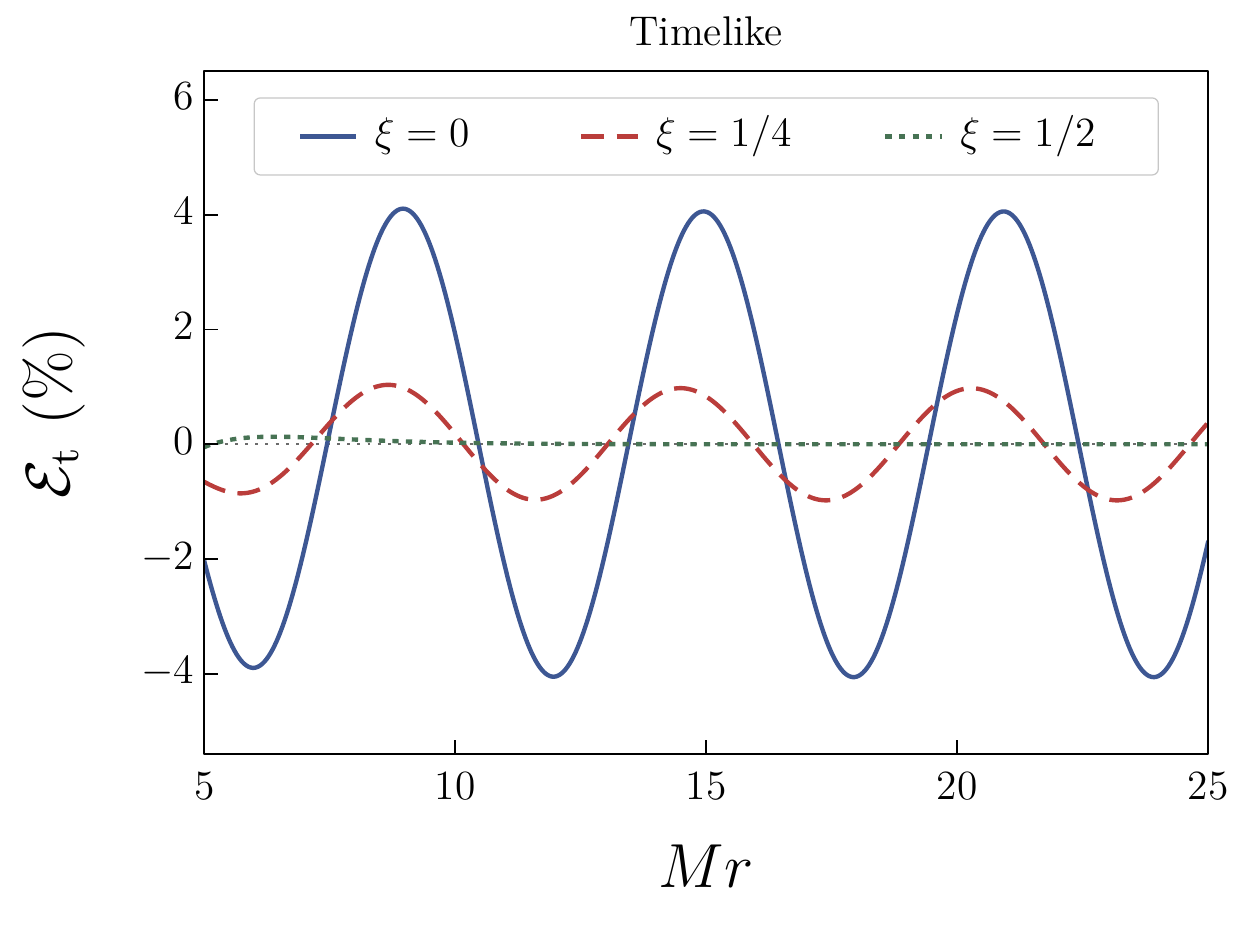}{On the left, we compare the timelike potentials for $\xi=0$ and $1/2$ with the potential at vanishing background. On the right, the percentage deviation from the massless contribution also includes the case $\xi=1/4$. We use the principal value prescription.}{fig:timeprofiles}

The left panel of \fig{fig:timeprofiles} shows the potential in the same units as \fig{fig:profiles}. The reference curve follows from \eq{eq:Stelle} with $m_2=M$ and $m_0=M/\sqrt{2}$. At the origin the dimensionless timelike potential changes only from $-1.195$ to $-1.193$ as $\xi$ increases from zero to $1/2$. Its slope is independent of $\xi$ by \eq{eq:origin}. To resolve the difference at large distances we divide by the massless contribution. With $G_{\rm t}=-R_0/(8\pi)=1/[16\pi(A-B^2/4)]$, the fractional deviation is
\begin{equation}
 \mathcal E_{\rm t}(r)=-\frac{rV_{\rm t}(r)}{G_{\rm t}m_a m_b}-1 .
 \label{eq:timerel}
\end{equation}
For $\epsilon_\xi\ne0$ we write $R_{\rm osc}$ for the residue at $y_{\rm osc}$. Once the two exponentials have decayed, $\mathcal E_{\rm t}$ reduces to $(R_{\rm osc}/R_0)\cos(\nu r)$. In the right panel of \fig{fig:timeprofiles}, the amplitude falls from $4.06\%$ for $\xi=0$ to $0.977\%$ for $\xi=1/4$. In the latter case, $y_{\rm osc}=-1.17548$ gives a period of $5.795$ in $Mr$. At $\xi=1/2$ only the exponentially decreasing terms remain.

It is important to distinguish the behavior of the potential from that of the force. The oscillatory potential tends to zero as $1/r$. Differentiating the cosine in \eq{eq:timerel}, however, gives a radial force proportional to $\nu\sin(\nu r)/r$. Even a small nonzero residue can therefore dominate the inverse square force at sufficiently large distances. This conclusion applies to the stationary principal value solution of \eq{eq:pv}. It also explains why we restrict the spectroscopic limits below to additional interactions that decay on laboratory scales.
\section{Elastic scattering of matter}\label{sec:scattering}

Two static masses probe $h_{00}$. A moving particle also couples to $h_{ij}$ through its spatial stresses and to $h_{0i}$ through its momentum density. In a spacelike vacuum, this difference suggests two distinct measurements. Initially, we change the inclination of the momentum transfer with respect to $\mathbf b$, as in the static interaction of Ref.~\cite{Maluf13}. We then rotate the scattering plane about a fixed momentum transfer. A potential depending only on $\mathbf q$ gives the same cross section under the second operation.

\subsection{Scattering of an electron by a static source}

Let us consider an electron of mass $m_e$ scattered by a spinless point source of mass $M_{\rm s}$ at rest in the frame $u^\mu=(1,\mathbf 0)$. We work in the first Born approximation and neglect recoil. Denote the incoming and outgoing four-momenta by $p^\mu=(E,\mathbf p)$ and $p'^\mu=(E',\mathbf p')$, respectively. The static field conserves energy, so $E'=E$ and both spatial momenta have magnitude $k=\sqrt{E^2-m_e^2}$. We denote the scattering angle by $\vartheta$ and put $y=\sin(\vartheta/2)$. The transfer $q=p'-p$ has $q^0=0$ and spatial magnitude $t$, with
\begin{equation}
 t^2=|\mathbf p'-\mathbf p|^2=2k^2(1-\cos\vartheta)=4k^2y^2.
 \label{eq:kinematics}
\end{equation}
In the propagator we now use the exchanged momentum $q$, so $s=q^2=-t^2$ and $w=b\cdot q$. For the electron we introduce the mean momentum $P=(p+p')/2$. Subtracting the two mass shell conditions $p'^2=p^2=m_e^2$ gives $P\cdot q=0$. Adding them gives $P^2=m_e^2+t^2/4$.

The distinction between a fixed incident beam and a fixed transfer will be essential below. Table~\ref{tab:angles} summarizes the angles used in the two configurations.

\begin{table}[!b]
\centering
\caption{Angular variables for a background with a nonzero spatial component. The two azimuths in the last two rows refer to different axes.}
\label{tab:angles}
\vspace{3pt}
\small
\renewcommand{\arraystretch}{1.1}
\begin{tabular*}{.90\linewidth}{@{\extracolsep{\fill}}cll@{}}
\toprule
Angle & Geometrical definition & Quantity varied\\
\midrule
$\theta$ & Angle between $\mathbf r$ and $\mathbf b$ & Orientation of the pair\\
$\chi$ & Angle between $\mathbf q$ and $\mathbf b$ & Direction of the transfer\\
$\psi$ & Angle between $\mathbf p$ and $\mathbf b$ & Beam inclination\\
$\vartheta$ & Angle between $\mathbf p$ and $\mathbf p'$ & Deflection\\
$\phi$ & Azimuth of $\mathbf p'$ about $\mathbf p$ & Outgoing direction at fixed beam\\
$\varphi$ & Azimuth of $\mathbf P$ about $\mathbf q$ & Scattering plane at fixed transfer\\
\bottomrule
\end{tabular*}
\end{table}

After factoring out $2\pi\delta(q^0)$, the field of the source reads $h_{\mu\nu}(\mathbf q)=M_{\rm s}H_{\mu\nu}$, where
\begin{equation}
 H_{\mu\nu}=\mathcal G_{\mu\nu,\rho\sigma}(0,\mathbf q)u^\rho u^\sigma .
 \label{eq:external}
\end{equation}
We choose $q^\mu H_{\mu\nu}=0$. In particular, $H_{00}=K(\mathbf q)$ in Eq.~\eqref{eq:static}.

Let $U_r(p)$ be a Dirac spinor with spin index $r$ and adjoint $\bar U_r=U_r^\dagger\gamma^0$, where $\gamma^\mu$ are the Dirac matrices. We normalize the spinors by $\bar U_r(p)U_r(p)=2m_e$. The matrix element of the symmetric energy--momentum tensor reads~\cite{AcciolyHerdy18,deBrito20}
\begin{equation}
 T_e^{\mu\nu}=\frac12\bar U_{r'}(p')
 \left(\gamma^\mu P^\nu+\gamma^\nu P^\mu\right)U_r(p).
 \label{eq:diract}
\end{equation}
The term proportional to the free Dirac Lagrangian vanishes between the external states. With $\gamma\cdot q=\gamma^\mu q_\mu$, the Dirac equation gives $\bar U_{r'}(p')\gamma\cdot q\,U_r(p)=0$. Together with $P\cdot q=0$, this implies $q_\mu T_e^{\mu\nu}=0$. In other words, the gauge dependent terms drop out of the exchange.

The symmetry of $H_{\mu\nu}$ makes the two terms in Eq.~\eqref{eq:diract} equal upon contraction with $h_{\mu\nu}/2$. Let $e>0$ denote the elementary charge. For a source of charge $Ze$, with signed charge number $Z$, we include the Coulomb interaction with the electron of charge $-e$. We use the fine structure constant $\alpha_{\rm em}=e^2/(4\pi)$ and write the amplitude between spins $r$ and $r'$ as $\mathcal A_{r'r}=\bar U_{r'}(p')\gamma^\mu C_\mu U_r(p)$, where
\begin{equation}
 C_\mu=\frac{M_{\rm s}}{2}H_{\mu\nu}P^\nu
       -\frac{4\pi Z\alpha_{\rm em}}{t^2}u_\mu .
 \label{eq:Cscatter}
\end{equation}
The Newton and Coulomb potentials are both attractive for $Z>0$, which fixes the relative sign of the two amplitudes. We use the Maxwell action for the electromagnetic field, so the bumblebee couplings enter through $H_{\mu\nu}$ alone.

The bar over $|\mathcal A|^2$ denotes a sum over final spins and an average over initial ones. An asterisk denotes complex conjugation. Using the completeness relation $\sum_r U_r(p)\bar U_r(p)=\gamma\cdot p+m_e$, we obtain
\begin{align*}
 \overline{|\mathcal A|^2}
 &=\frac12\sum_{r,r'}|\mathcal A_{r'r}|^2 =\frac{C_\mu C_\nu^*}{2}
 \operatorname{Tr}\big[(\gamma\cdot p'+m_e)\gamma^\mu
                 (\gamma\cdot p+m_e)\gamma^\nu\big]\\
 &=2C_\mu C_\nu^*\big[p'^\mu p^\nu+p'^\nu p^\mu +(m_e^2-p'\cdot p)\eta^{\mu\nu}\big].
\end{align*}
Since $p'\cdot p=m_e^2+t^2/2$, the tensor multiplying $C_\mu C_\nu^*$ reduces to $4P^\mu P^\nu-q^\mu q^\nu-t^2\eta^{\mu\nu}$. The second term vanishes by $q\cdot C=0$.

For an incident speed $v=k/E$, the differential cross section in the external field is
\begin{equation*}
 \mathrm{d}\sigma=\frac{\overline{|\mathcal A|^2}}{2Ev}
 \,2\pi\delta(E'-E)\,\frac{\mathrm{d}^3\mathbf p'}{(2\pi)^3\,2E'} .
\end{equation*}
Let $\mathrm{d}\Omega$ be the outgoing solid angle. With $k'=|\mathbf p'|$, the phase space measure contains $\mathrm{d}^3\mathbf p'=k'^2\mathrm{d}k'\mathrm{d}\Omega$ and $\mathrm{d}E'=k'\mathrm{d}k'/E'$. The radial integral of $k'^2\delta(E'-E)/E'$ therefore gives $k$, which cancels the factor $Ev$ in the incident flux. We find
\begin{equation}
 \begin{aligned}
 \frac{\mathrm{d}\sigma}{\mathrm{d}\Omega}
 &=\frac{\overline{|\mathcal A|^2}}{16\pi^2} =\frac{4|P\cdot C|^2-t^2 C_\mu C^{\mu *}}{16\pi^2}.
 \end{aligned}
 \label{eq:diracxs}
\end{equation}
Equation~\eqref{eq:diracxs} keeps the full velocity dependence. We consider regular values of the static response in the weak scattering regime. For a point charge the Born approximation further requires $|Z|\alpha_{\rm em}/v\ll1$. An extended target introduces distinct form factors for its charge and energy--momentum distributions~\cite{Hofstadter56,Hatta24}.

\subsection{The response for each orientation of the vacuum}

For $w=b\cdot q\ne0$, we can obtain the field in Eq.~\eqref{eq:external} directly from the exchange between conserved sources. To isolate the term linear in a test source $T^{\mu\nu}$, we replace it by $T^{\mu\nu}+\epsilon u^\mu u^\nu$ in Eq.~\eqref{eq:exchange}, with $\epsilon$ an auxiliary parameter. The coefficient of $\epsilon$ is $2T^{\mu\nu}H_{\mu\nu}$. For instance, the unit source has trace one and $B_T=(b^0)^2$. The mixed invariant therefore changes according to
\begin{equation*}
 \tau B_T\ \longrightarrow\
 (\tau+\epsilon)\big[B_T+\epsilon(b^0)^2\big]
 =\tau B_T+\epsilon\big[B_T+(b^0)^2\tau\big]+\mathcal O(\epsilon^2).
\end{equation*}
Denote the coefficients of $j^2$, $\tau B_T$ and $B_T^2$ in Eq.~\eqref{eq:exchange} by $d_1$, $2d_2$ and $d_3$, respectively. Since the probe is conserved, we can project $b_\mu$ onto $c_\mu=\theta_{\mu\nu}b^\nu$, where $\theta_{\mu\nu}=\eta_{\mu\nu}-q_\mu q_\nu/s$. Collecting the terms linear in $\epsilon$ and symmetrizing the indices with weight $1/2$, we obtain
\begin{equation}
\begin{aligned}
H_{\mu\nu}={}&\frac{u_\mu u_\nu-\theta_{\mu\nu}/2}{\mathcal T}
+\frac{\ell\,\theta_{\mu\nu}}{4\mathcal D} +d_1 b^0 u_{(\mu}c_{\nu)} +d_2\big[(b^0)^2\theta_{\mu\nu}+c_\mu c_\nu\big] +d_3 (b^0)^2 c_\mu c_\nu .
\end{aligned}
\label{eq:mixedH}
\end{equation}
In a null vacuum $b^\mu=B(1,\widehat{\mathbf b})$, the orthogonality of $P$ and $q$ gives $c\cdot P=B(E-\widehat{\mathbf b}\cdot\mathbf P)$. Notice that the mixed components of the metric can distinguish the two signs of $\widehat{\mathbf b}\cdot\mathbf P$. For a localized source we take the continuous limit at $\mathbf b\cdot\mathbf q=0$ in the absence of independent data on this plane.

On the other hand, in the rest frame of a timelike vacuum every static transfer has $w=0$. The source column in the $(r_{\rm s},z_{\rm s},X)$ basis of Eq.~\eqref{eq:wzero} is $(0,1,0)^{\rm T}$. If $(r_{\rm s},z_{\rm s},X_{\rm s})^{\rm T}$ denotes the solution for a unit mass, then
\begin{equation}
 H_{\mu\nu}P^\nu=z_{\rm s} E u_\mu+\frac{r_{\rm s}}{2}(P_\mu-Eu_\mu).
 \label{eq:timeH}
\end{equation}
The transverse spatial trace $r_{\rm s}$ contributes at finite velocity even though it drops out of the static potential. The differential cross section is independent of the azimuth. Equation~\eqref{eq:timeH} assumes a strictly stationary source. Recoil would give a nonzero frequency and require the dynamical response before taking any limit.

For a purely spacelike vacuum $b^\mu=(0,B\widehat{\mathbf b})$, the terms containing $b^0$ vanish. The remaining directional term has coefficient $d_2=\xi[f_s+2(\xi-1)\ell s]/(2\mathcal T\mathcal D)$. Since $\theta_{\mu\nu}P^\nu=P_\mu$, Eq.~\eqref{eq:mixedH} yields
\begin{equation}
 H_{\mu\nu}P^\nu
 =\frac{E u_\mu}{\mathcal T}+
 \left(\frac{\ell}{4\mathcal D}-\frac{1}{2\mathcal T}\right)P_\mu
 + d_2(c\cdot P)c_\mu .
 \label{eq:spaceH}
\end{equation}
The term proportional to $d_2$ drops out of $H_{00}$ in Eq.~\eqref{eq:spatial} because $c^0=0$. Its contribution to scattering depends on the projection of $\mathbf P$ along $\mathbf c$, the spatial part of $c^\mu$.

\subsection{The nonrelativistic limit and the angular acceptance}

At low velocities the time component of the electron current tends to $2m_e$ for equal spins. Substituting into Eq.~\eqref{eq:Cscatter} gives
\begin{equation}
 \frac{\mathrm{d}\sigma_{\rm NR}}{\mathrm{d}\Omega}
 \simeq\frac{m_e^2}{4\pi^2}
 \left|\frac{m_eM_{\rm s}}{2}H_{00}
       -\frac{4\pi Z\alpha_{\rm em}}{t^2}\right|^2.
 \label{eq:nrscatter}
\end{equation}
We recover the first Born result for the sum of the two potentials. For a neutral source the leading term depends only on the transfer, as in the potential approach of Refs.~\cite{AFNonmetric26,AFBB26}. A change in the direction of $\mathbf P$ at fixed $\mathbf q$ leaves Eq.~\eqref{eq:nrscatter} invariant.

Let us now keep the incident beam fixed in a purely spacelike vacuum and specify the directions accepted by the detector, as in Ref.~\cite{AFNonmetric26}. We take $\mathbf p$ along the $z$ axis and choose the $xz$ plane to contain $\mathbf b$. Let $\psi$ be the angle of the beam with $\mathbf b$, so $\widehat{\mathbf b}=(\sin\psi,0,\cos\psi)$. We measure the azimuth $\phi$ of the outgoing electron from the positive $x$ axis. The transfer makes an angle $\chi$ with $\mathbf b$. Projecting $\mathbf p'-\mathbf p$ along $\widehat{\mathbf b}$ gives
\begin{align*}
 \cos\chi&=\frac{k}{t}\big[\sin\psi\sin\vartheta\cos\phi
+\cos\psi(\cos\vartheta-1)\big] =\sin\psi\cos\phi\sqrt{1-y^2}-y\cos\psi .
\end{align*}
For $2k$ much smaller than each nonzero inverse range, only the massless pole in Eq.~\eqref{eq:lowK} contributes at leading order. The gravitational part of the potential in momentum space then reduces to
\begin{equation*}
 \frac{m_eM_{\rm s}}{2}H_{00}
 \simeq-\frac{4\pi G_A m_e M_{\rm s}}{t^2(1+\delta\cos^2\chi)}.
\end{equation*}
Taking $Z=0$ in Eq.~\eqref{eq:nrscatter} and using $k\simeq m_e v$, we obtain the nonrelativistic differential cross section
\begin{equation}
 \frac{\mathrm d\sigma_{\rm NR}}{\mathrm d\Omega}
 \simeq \frac{(G_A M_{\rm s})^2}{4v^4y^4(1+\delta\cos^2\chi)^2}.
 \label{eq:fixedBeam}
\end{equation}
To isolate the dependence on the outgoing direction, we divide \eq{eq:fixedBeam} by the isotropic cross section at the same $G_A$, $v$ and $\vartheta$. Denoting the ratio by $\Sigma_\psi$, we find
\begin{equation}
 \begin{aligned}
 \Sigma_\psi(\vartheta,\phi)&\equiv
 \frac{4v^4 y^4}{(G_A M_{\rm s})^2}\frac{\dd\sigma_{\rm NR}}{\dd\Omega} \simeq\left[1+\delta\left(
 \sin\psi\cos\phi\cos\frac{\vartheta}{2}
 -\cos\psi\sin\frac{\vartheta}{2}\right)^2\right]^{-2}.
 \end{aligned}
 \label{eq:beammap}
\end{equation}
At fixed $\vartheta$, changing $\phi$ preserves the magnitude of the transfer. Its projection onto $\mathbf b$ can vary unless the beam is aligned with the preferred axis.

\twoplot{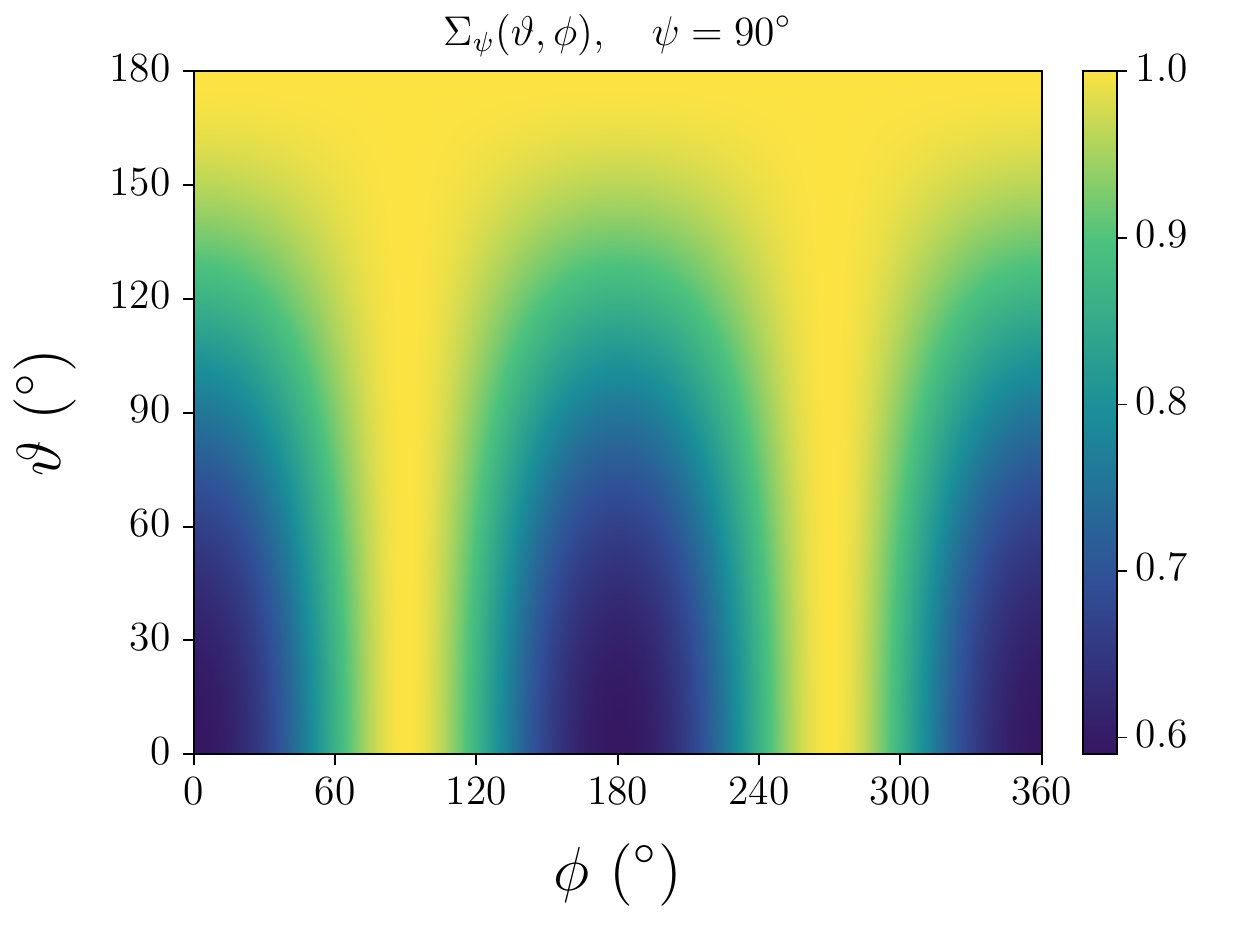}{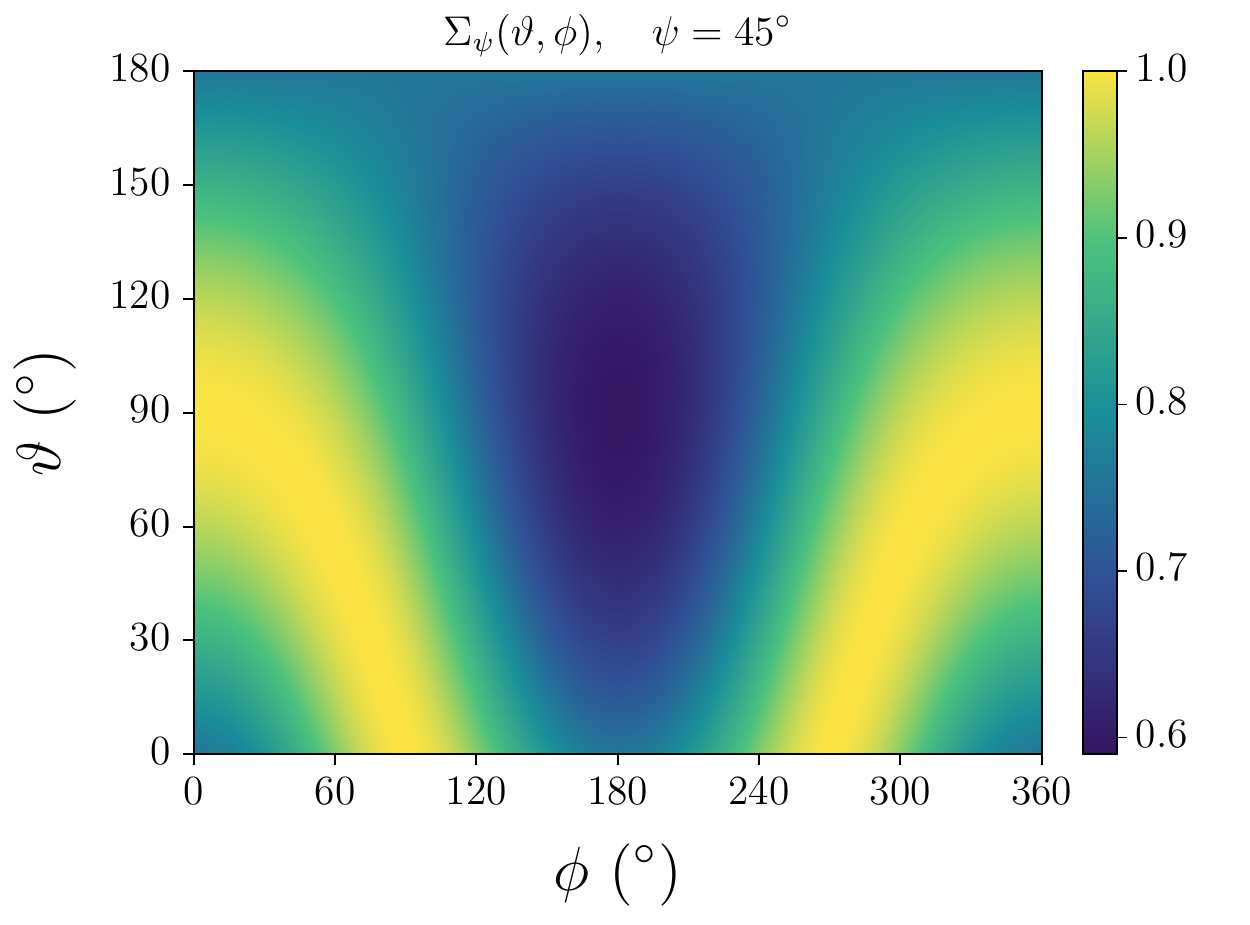}{Differential cross section for a neutral source relative to its isotropic value at small momentum transfer. The incident beam is perpendicular to the preferred direction on the left and inclined by $45^\circ$ on the right. Both panels use the same color scale. The lower edge gives the forward limit of the ratio.}{fig:beam}

In \fig{fig:beam} we take $\delta=0.3$ and retain the full angular factor in \eq{eq:beammap}. For a transverse beam, the projection of the transfer onto $\mathbf b$ changes sign under $\phi\to\phi+\pi$. Its square remains unchanged. This explains the repetition of the pattern after $180^\circ$ in the left panel. For the inclined beam on the right, the longitudinal projection is independent of $\phi$, whereas the transverse one changes sign. The two projections can then cancel on one side of the beam and add on the other.

Consider two detectors at the same polar angle and opposite azimuths. The values of $\cos\chi$ at $\phi=0$ and $\phi=\pi$ are $\sin(\psi-\vartheta/2)$ and $-\sin(\psi+\vartheta/2)$, respectively. Substitution into \eq{eq:beammap} gives
\begin{equation}
 \frac{\Sigma_\psi(\vartheta,0)}{\Sigma_\psi(\vartheta,\pi)}
 \simeq\left[\frac{1+\delta\sin^2(\psi+\vartheta/2)}
 {1+\delta\sin^2(\psi-\vartheta/2)}\right]^2.
 \label{eq:opposite}
\end{equation}
For arbitrary opposite azimuths $\phi$ and $\phi+\pi$, the ratio differs from unity by $2\delta\sin(2\psi)\sin\vartheta\cos\phi$ to first order in $\delta$. The effect vanishes at $\phi=\pi/2$. For the detectors in \eq{eq:opposite} its magnitude is largest at $\psi=45^\circ$ and $\vartheta=90^\circ$. The first transfer is then perpendicular to $\mathbf b$ and the second is antiparallel to it. For $\delta>0$ these directions give the largest and smallest cross sections at that polar angle. Their ratio in the right panel of \fig{fig:beam} is $(1+\delta)^2=1.69$. A full azimuthal average removes the part of the signal that distinguishes the two detectors.

The same massless pole determines the axial and equatorial potentials at large separation. By \eq{eq:axisLimit}, their ratio tends to $\sqrt{1+\delta}$. In momentum space the ratio of the two Born amplitudes is $1+\delta$, since the coefficient of $t^2$ in the denominator changes from $A$ to $a_0=A(1+\delta)$. Squaring the amplitude ratio, we obtain
\begin{equation}
 \frac{\Sigma_{\pi/4}(\pi/2,0)}{\Sigma_{\pi/4}(\pi/2,\pi)}
 \simeq\left[\lim_{r\to\infty}
 \frac{V_{\rm sp}(r,0)}{V_{\rm sp}(r,\pi/2)}\right]^4 .
 \label{eq:fourth}
\end{equation}
In this manner, the $14.02\%$ difference between the magnitudes of the potentials in the right panel of \fig{fig:contrast} corresponds to a $69\%$ difference between the differential cross sections. To compare event rates one must account for the incident flux, detector efficiencies and solid angles of the two detectors. Equation~\eqref{eq:fourth} concerns the gravitational interaction of a localized source in a purely spacelike vacuum. It assumes a neutral source, $A>0$, $1+\delta>0$ and a single long range pole, with all other contributions decaying faster than $1/r$. The perpendicular transfer is the continuous limit of the localized solution as $\mathbf b\cdot\mathbf q\to0$.

The same ratio follows from the light tensor mode. With $k=|\mathbf k|$ now denoting the wave number in \eq{eq:roots}, let $c_\parallel$ and $c_\perp$ be the limits of $\omega_-/k$ as $k\to0$ along and perpendicular to $\mathbf b$, respectively, in the source frame. On these two axes the phase and group velocities coincide in this limit. Setting $k_\parallel=k$ in the spacelike solution of \eq{eq:roots} gives $c_\parallel=\sqrt{1+\delta}$, whereas $k_\parallel=0$ gives $c_\perp=1$. Comparison with \eq{eq:axisLimit} yields
\begin{equation}
 \lim_{r\to\infty}\frac{V_{\rm sp}(r,0)}{V_{\rm sp}(r,\pi/2)}
 =\frac{c_\parallel}{c_\perp}.
 \label{eq:waveRatio}
\end{equation}
In this manner, the fourth root of the cross section ratio in \eq{eq:fourth} measures the same anisotropy as the ratio of the two limiting tensor speeds. For $|\delta|\ll1$, a fractional speed difference of $\delta/2$ gives a fractional difference of $2\delta$ between the cross sections. This agreement follows from the common massless pole. The additional vector contribution in \eq{eq:nullLong} prevents us from applying the same argument to a null vacuum.

We can also estimate the first correction due to the finite ranges. At leading order in the velocity, the left hand side of \eq{eq:fourth} is the square of the ratio of the two static kernels. Let $K_{\perp}^{\rm sp}$ and $K_{\parallel}^{\rm sp}$ denote \eq{eq:spatial} at $\cos^2\chi=0$ and $1$, respectively. Factoring $-1/(2L_1 t^2)$ out of \eq{eq:lowK} leaves the relative correction $t^2[\ell L_1/(2a_0^2)-\alpha/L_1]$. The correction to the squared ratio is twice the difference of these terms at $L_1=A$ and $L_1=a_0$. We obtain
\begin{equation*}
 \frac{1}{(1+\delta)^2}\left(\frac{K_{\perp}^{\rm sp}}{K_{\parallel}^{\rm sp}}\right)^2
 =1-\delta t^2\left(\frac{2\alpha}{a_0}+\frac{\ell A}{a_0^2}\right)+\mathcal O(t^4).
\end{equation*}
The scalar response generically enters at order $t^2$, even though its leading regular term in \eq{eq:lowK} is independent of direction. This expansion requires $t$ well below the nonzero inverse ranges. At the specified deflection $t=\sqrt{2}\,k$, with $k=|\mathbf p|$ the incident electron momentum, so a finite energy comparison must also retain the corrections of order $v^2$ in \eq{eq:diracxs}.

The cancellation of the forward singularity in \eq{eq:beammap} applies only to the ratio. The cross section itself diverges in the forward direction by \eq{eq:fixedBeam}. Let $\sigma_{\rm acc}$ be the cross section integrated over all azimuths and polar angles from the detector cutoff $\vartheta_{\min}>0$ to $\pi$. We put $y_{\min}=\sin(\vartheta_{\min}/2)$.

To first order in $\delta$, the angular factor in Eq.~\eqref{eq:fixedBeam} is $1-2\delta\cos^2\chi$. The azimuthal average, denoted by $\langle\cdot\rangle_\phi$, removes the term linear in $\cos\phi$ and replaces $\cos^2\phi$ by $1/2$. We recognize the second Legendre polynomial in the coefficient of $y^2$, since $\cos^2\psi-\tfrac12\sin^2\psi=P_2(\cos\psi)$. In this manner,
\begin{equation*}
 \langle\cos^2\chi\rangle_\phi
 =\tfrac12(1-y^2)\sin^2\psi+y^2\cos^2\psi
 =\tfrac12\sin^2\psi+y^2P_2(\cos\psi).
\end{equation*}
With $\mathrm d\Omega=4y\,\mathrm dy\,\mathrm d\phi$, integration up to $\vartheta=\pi$ gives
\begin{equation}
 \begin{aligned}
 \sigma_{\rm acc}(\psi)&\simeq
 \frac{2\pi(G_A M_{\rm s})^2}{v^4}
 \int_{y_{\min}}^1\mathrm dy\,
 \left[\frac{1-\delta\sin^2\psi}{y^3}
       -\frac{2\delta P_2(\cos\psi)}{y}\right]\\
 &=\frac{\pi(G_A M_{\rm s})^2}{v^4}
 \left[(1-\delta\sin^2\psi)(y_{\min}^{-2}-1)
 -4\delta P_2(\cos\psi)\ln\frac{1}{y_{\min}}\right].
 \end{aligned}
 \label{eq:accepted}
\end{equation}
For a beam along $\mathbf b$, small transfers are nearly perpendicular to the vacuum direction. The first correction to $\sigma_{\rm acc}$ is then logarithmic in $y_{\min}$. For a perpendicular beam the coefficient of $y_{\min}^{-2}$ changes by the fraction $-\delta$. Varying the angular acceptance can therefore distinguish this effect from an overall change in the strength of a Coulomb potential~\cite{AFNonmetric26}.

\subsection{Spin dependence and comparison with general relativity}

Let us compare Eq.~\eqref{eq:diracxs} with the scattering of a neutral, minimally coupled scalar of mass $m$. We use the same kinematics with $m_e$ replaced by $m$. The scalar energy--momentum matrix element reads
\begin{align*}
 T_0^{\mu\nu}
 &=p'^\mu p^\nu+p'^\nu p^\mu-\eta^{\mu\nu}(p'\cdot p-m^2) =2P^\mu P^\nu-\frac{t^2}{2}\theta^{\mu\nu}.
\end{align*}
Contracting with $M_{\rm s}H_{\mu\nu}/2$ and using $q^\mu H_{\mu\nu}=0$, we obtain
\begin{equation}
 \frac{\mathrm{d}\sigma_0}{\mathrm{d}\Omega}
 =\frac{M_{\rm s}^2}{16\pi^2}
 \left|P^\mu H_{\mu\nu}P^\nu-\frac{t^2}{4}H^\mu{}_\mu\right|^2.
 \label{eq:scalarxs}
\end{equation}
At small velocities $P^\mu\simeq m u^\mu$ and the trace term is of relative order $v^2$ for a regular, nonvanishing density response. The scalar and the electron therefore have the same leading gravitational cross section at equal mass. Their different dependence on the transfer follows from their energy--momentum tensors~\cite{AcciolyHerdy18,deBrito20}.

To recover general relativity (GR), we set $Z=0$ and use $H_{\mu\nu}=-(u_\mu u_\nu-\theta_{\mu\nu}/2)/(Ft^2)$. Since $\theta^\mu{}_\mu=3$, the trace is $H^\mu{}_\mu=1/(2Ft^2)$. The two terms proportional to $t^2$ in the scalar amplitude cancel,
\begin{align*}
 P^\mu H_{\mu\nu}P^\nu-\frac{t^2}{4}H^\mu{}_\mu
 &=-\frac{1}{Ft^2}\left(E^2-\frac{P^2}{2}+\frac{t^2}{8}\right) =-\frac{E^2+k^2}{2Ft^2}.
\end{align*}
For the electron, Eq.~\eqref{eq:Cscatter} gives $C_\mu=-4\pi GM_{\rm s}D_\mu/t^2$, where $D_\mu=2E u_\mu-P_\mu$ and $G=1/(16\pi F)$. As $u\cdot P=E$, we have $D^2=P^2$. Substituting $P\cdot D=2E^2-P^2$ into the spin average yields
\begin{align*}
 4(P\cdot D)^2-t^2D^2
 &=4\left(E^2+k^2-\frac{t^2}{4}\right)^2
-t^2\left(m_e^2+\frac{t^2}{4}\right) =4(E^2+k^2)^2-t^2(3E^2+k^2).
\end{align*}
Inserting $t=2ky$ into the two cross sections, we find
\begin{align}
 \left.\frac{\mathrm{d}\sigma_0}{\mathrm{d}\Omega}\right|_{\rm GR}
 &=\frac{(GM_{\rm s})^2}{4v^4y^4}(1+v^2)^2,\nonumber\\
 \left.\frac{\mathrm{d}\sigma_e}{\mathrm{d}\Omega}\right|_{\rm GR}
 &=\frac{(GM_{\rm s})^2}{4v^4y^4}
 \left[(1+v^2)^2-v^2(3+v^2)y^2\right].
 \label{eq:grscatter}
\end{align}
The subscripts $0$ and $e$ refer to the scalar and electron, respectively. The electron cross section agrees with Doran and Lasenby~\cite{DoranLasenby02}. The two results coincide in the leading forward term. For backward scattering, the electron cross section vanishes in the massless limit, while the scalar cross section remains finite.

For the Coulomb interaction alone, $C_\mu$ is proportional to $u_\mu$ and the spin average contains the factor $4E^2-t^2$. Equation~\eqref{eq:diracxs} then gives the Mott result
\begin{equation*}
 \left.\frac{\mathrm{d}\sigma_e}{\mathrm{d}\Omega}\right|_{\rm em}
 =\frac{Z^2\alpha_{\rm em}^2}{4k^2v^2y^4}(1-v^2y^2).
\end{equation*}
The same spin factor appears for electron scattering in a central bumblebee potential~\cite{AFNonmetric26}. The spatial components of the gravitational field account for the additional terms in Eq.~\eqref{eq:grscatter}.

The two massive poles of quadratic gravity affect the Dirac amplitude differently. We set $b_\mu=0$ in the action and introduce $\mathscr F_j=m_j^2/(m_j^2+t^2)$ for the scalar ($j=0$) and tensor ($j=2$) masses of Eq.~\eqref{eq:Stelle}. Each difference $1/t^2-1/(t^2+m_j^2)$ then gives $\mathscr F_j/t^2$. Acting on $u^\mu u^\nu$, the spin two projector gives $u_\mu u_\nu-\theta_{\mu\nu}/3$ and the spin zero projector gives $\theta_{\mu\nu}/3$. In this regard, we have
\begin{equation*}
 H_{\mu\nu}=-\frac{1}{Ft^2}\left[
 \mathscr F_2\left(u_\mu u_\nu-\frac{\theta_{\mu\nu}}{3}\right)
 -\frac{\mathscr F_0}{6}\theta_{\mu\nu}\right].
\end{equation*}
The gravitational part of Eq.~\eqref{eq:Cscatter} becomes
\begin{equation}
 C_\mu^{\rm grav}=-\frac{4\pi GM_{\rm s}}{t^2}
 \left[2E \mathscr F_2 u_\mu-\frac{2\mathscr F_2+\mathscr F_0}{3}P_\mu\right].
 \label{eq:stelleC}
\end{equation}
At low velocities $P_\mu\simeq m_e u_\mu$, so the amplitude relative to Einstein gravity is $(4\mathscr F_2-\mathscr F_0)/3$. Equating the two contributions gives $(m_0^2-4m_2^2)t^2=3m_2^2m_0^2$. In this manner, for $m_0>2m_2$, the leading amplitude vanishes at
\begin{equation}
 t_*^2=\frac{3m_2^2m_0^2}{m_0^2-4m_2^2}.
 \label{eq:scatternode}
\end{equation}
Such a minimum can occur in the nonrelativistic domain only if $t_*\leq 2k\ll 2m_e$. The cancellation concerns the leading gravitational amplitude. Finite velocity terms or a Coulomb field can fill the minimum. Conversely, $\bar U_{r'}\gamma\cdot P\,U_r=m_e\bar U_{r'}U_r$, so only $\mathscr F_2$ survives for a massless fermion. Its cross section then equals the Einstein result times $\mathscr F_2^2$ away from backward scattering. The suppression of the trace coupling provides a way to distinguish the two poles.

\twoplot{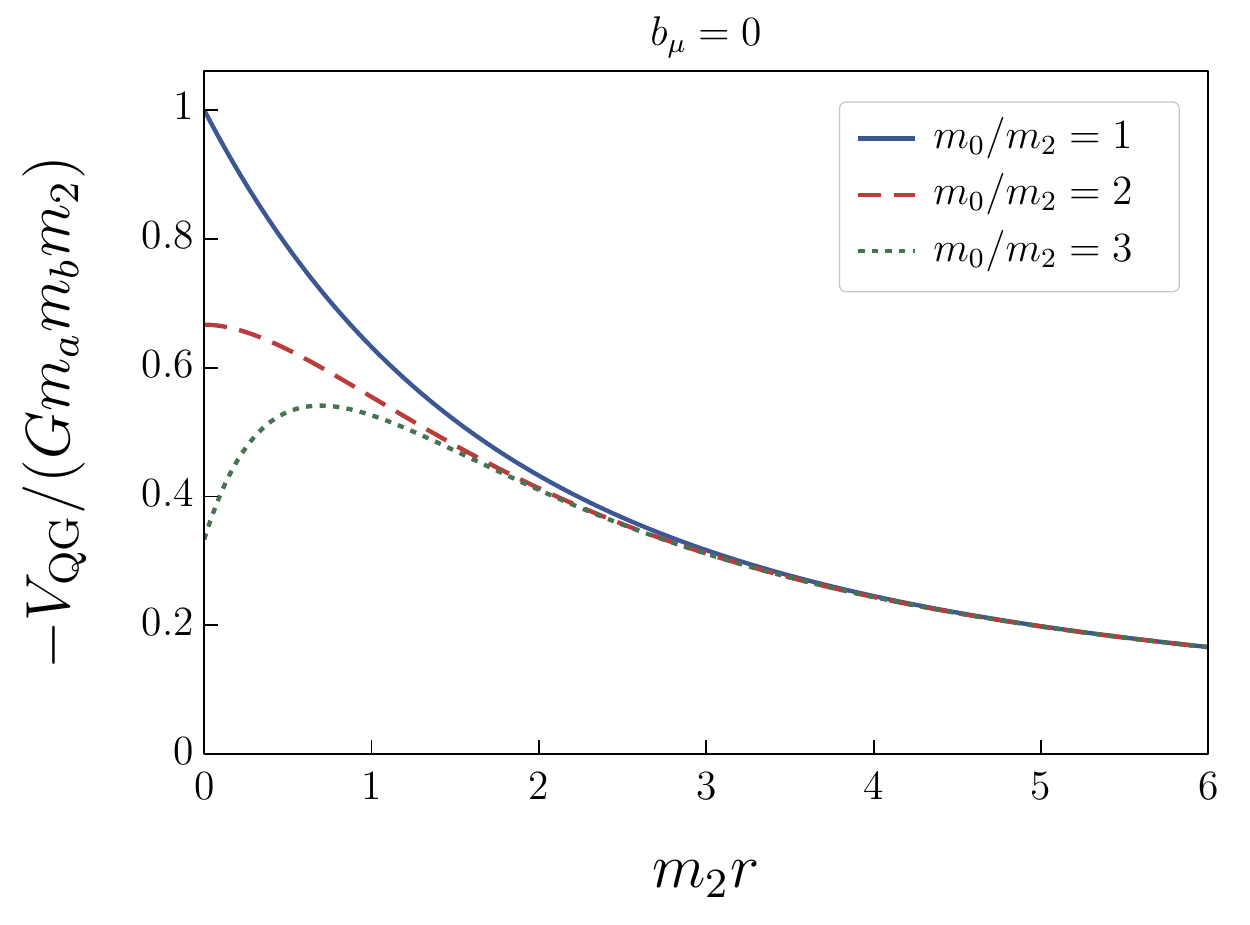}{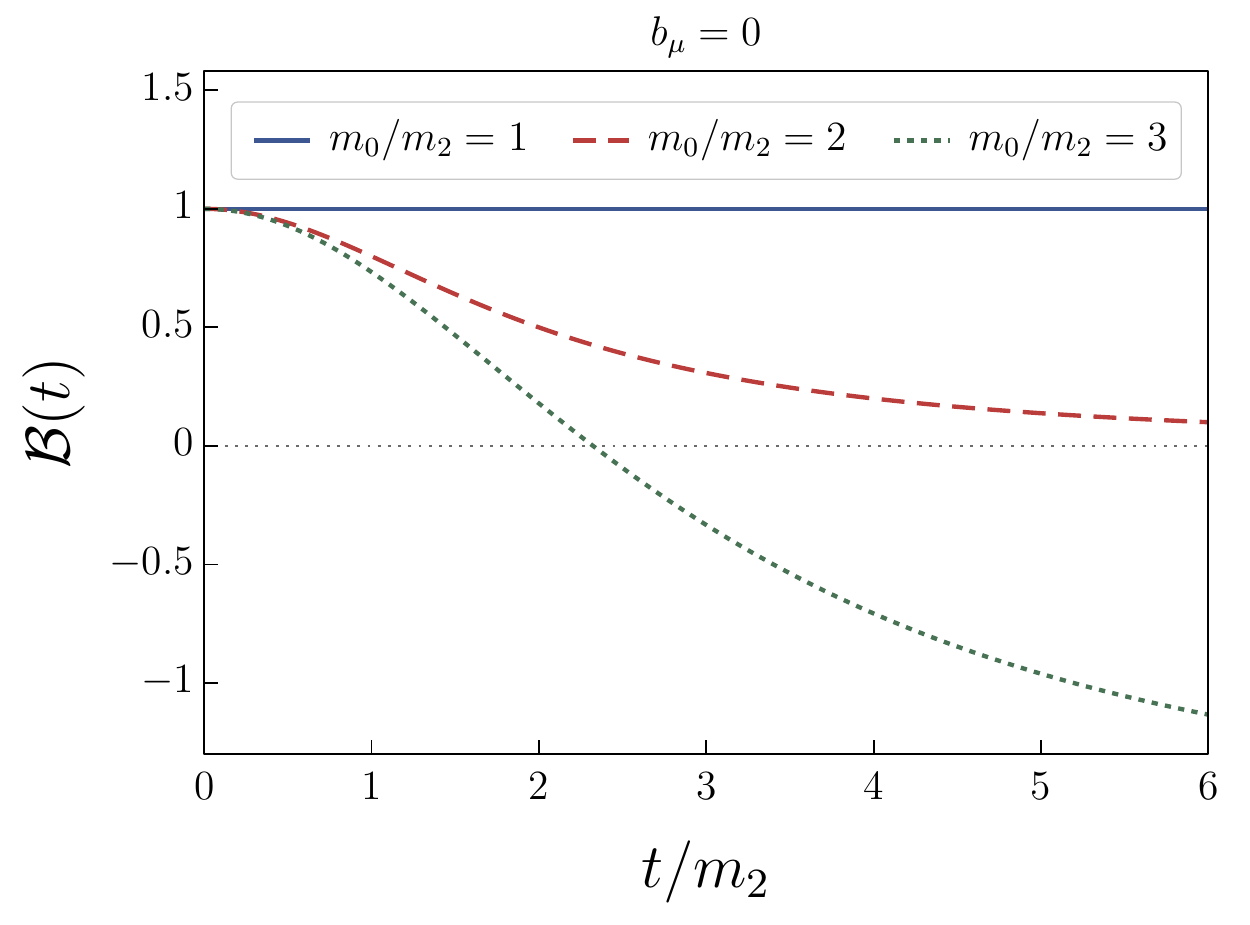}{The curves on the left show the scaled potential in quadratic gravity with its sign reversed for three mass ratios. On the right, the reduced scattering amplitude changes sign only when the force is repulsive near the origin.}{fig:node}

To compare the sign of the amplitude with the force at short distances, let
\begin{equation}
 \mathcal B(t)=\frac{4\mathscr F_2-\mathscr F_0}{3\mathscr F_2}
 =\frac{3m_0^2+(4-m_0^2/m_2^2)t^2}{3(m_0^2+t^2)} .
 \label{eq:reduced}
\end{equation}
For a neutral source the nonrelativistic cross section divided by its Einstein value is $\mathscr F_2^2\mathcal B^2$. Since $\mathscr F_2>0$, the sign of $\mathcal B$ is that of the amplitude relative to GR. The numerator of \eq{eq:reduced} contains the same combination $4m_2^2-m_0^2$ that determines the slope of \eq{eq:Stelle}. The left panel of \fig{fig:node} shows $-V_{\rm QG}/(Gm_a m_b m_2)$ as a function of $m_2r$. The force close to the origin is attractive for $m_0=m_2$ and repulsive for $m_0=3m_2$. In the latter case, the zero of $\mathcal B(t)$ in the right panel occurs at $t_*/m_2=\sqrt{27/5}$. At $m_0=2m_2$ the force vanishes at the origin and $\mathcal B$ tends to zero only at infinite transfer. In fact, at this mass ratio $\mathcal B=m_0^2/(m_0^2+t^2)$. For $m_0\ll t\leq 2k\ll 2m_e$, the factors $\mathscr F_2$ and $\mathcal B$ each supply two inverse powers of $t$ in addition to the Newtonian factor $t^{-2}$. The leading nonrelativistic amplitude therefore falls as $t^{-6}$. Terms of relative order $v^2$ in the individual contributions can become important when $\mathcal B$ is as small as $v^2$.

\subsection{Rotation of the scattering plane at fixed transfer}

We now change the geometry of the measurement. We keep the full vector $\mathbf q$ and the energy $E$ fixed and rotate both electron momenta about $\mathbf q$. The spatial part of $c^\mu$ is $\mathbf c=\mathbf b-(\mathbf b\cdot\mathbf n)\mathbf n$, where $\mathbf n=\mathbf q/t$. In a purely spacelike vacuum, $|\mathbf c|=B\sin\chi$. For $\sin\chi\ne0$ we measure the angle $\varphi$ of $\mathbf P$ from $\mathbf c$ in the plane perpendicular to $\mathbf q$. The azimuth $\phi$ in \eq{eq:beammap}, on the other hand, is measured about the incident beam.

For $m_e/E\to0$ and $Z=0$, the Dirac equation removes the term proportional to $P_\mu$ from Eq.~\eqref{eq:spaceH}. Factoring out $M_{\rm s}/(2\mathcal T)$ leaves $E u_\mu+\mathcal T d_2(c\cdot P)c_\mu$. We define the dimensionless coefficient
\begin{equation}
 \begin{aligned}
 \eta_\chi&=\mathcal T d_2 B^2\sin^2\chi =\frac{\xi B^2\sin^2\chi}{2\mathcal D}
 \left[a_0+\big(\alpha+2(1-\xi)\ell\big)t^2\right].
 \end{aligned}
 \label{eq:angularcoef}
\end{equation}
Since $\mathbf P$ bisects the angle between the electron momenta, $|\mathbf P|=E\sqrt{1-y^2}$ in the massless limit. Based on this, $c\cdot P=-BE\sin\chi\sqrt{1-y^2}\cos\varphi$. With the unit vector $\widehat c^\mu=c^\mu/(B\sin\chi)$, the remaining part of $C_\mu$ reads
\begin{equation*}
 C_\mu=\frac{M_{\rm s}E}{2\mathcal T}
 \underbrace{\left[u_\mu-\eta_\chi\sqrt{1-y^2}\cos\varphi\,\widehat c_\mu\right]}_{D_\mu^{(\varphi)}} .
\end{equation*}
The term along $\widehat c_\mu$ enters both contractions in Eq.~\eqref{eq:diracxs}. Its projection along $P$ interferes with the temporal part, giving $P\cdot D^{(\varphi)}=E[1+\eta_\chi(1-y^2)\cos^2\varphi]$. In the norm the cross term vanishes because $u\cdot\widehat c=0$. Since $\widehat c^2=-1$, we obtain $D^{(\varphi)}\cdot D^{(\varphi)}=1-\eta_\chi^2(1-y^2)\cos^2\varphi$.

At $\varphi=\pi/2$ the angular term vanishes. We denote the cross section relative to this orientation by $\mathcal A(\varphi)$. For $0<\vartheta<\pi$ and a real static response away from its poles, the common tensor factor cancels. We find
\begin{equation}
\begin{aligned}
\mathcal A(\varphi)
&\equiv\frac{(\mathrm{d}\sigma_e/\mathrm{d}\Omega)_\varphi}{(\mathrm{d}\sigma_e/\mathrm{d}\Omega)_{\pi/2}} =\frac{4(P\cdot D^{(\varphi)})^2-t^2 D^{(\varphi)}\cdot D^{(\varphi)}}{4E^2-t^2} =\big(1+\eta_\chi\cos^2\varphi\big)^2+
\eta_\chi^2 y^2\sin^2\varphi\cos^2\varphi .
\end{aligned}
 \label{eq:azimuth}
\end{equation}
In particular, the ratio of the two orthogonal configurations is $\mathcal R=\mathcal A(0)=(1+\eta_\chi)^2$. The ratio tends to unity as $\mathbf q$ approaches the preferred axis, where the transverse projection vanishes and there is no preferred plane. The scalar denominator $\mathcal D$ survives even in the massless limit because the electron couples to $c_\mu c_\nu$ through its spatial stress. A replacement of the Newton potential by an anisotropic function of $\mathbf q$ alone would give $\mathcal R=1$.

\twoplot{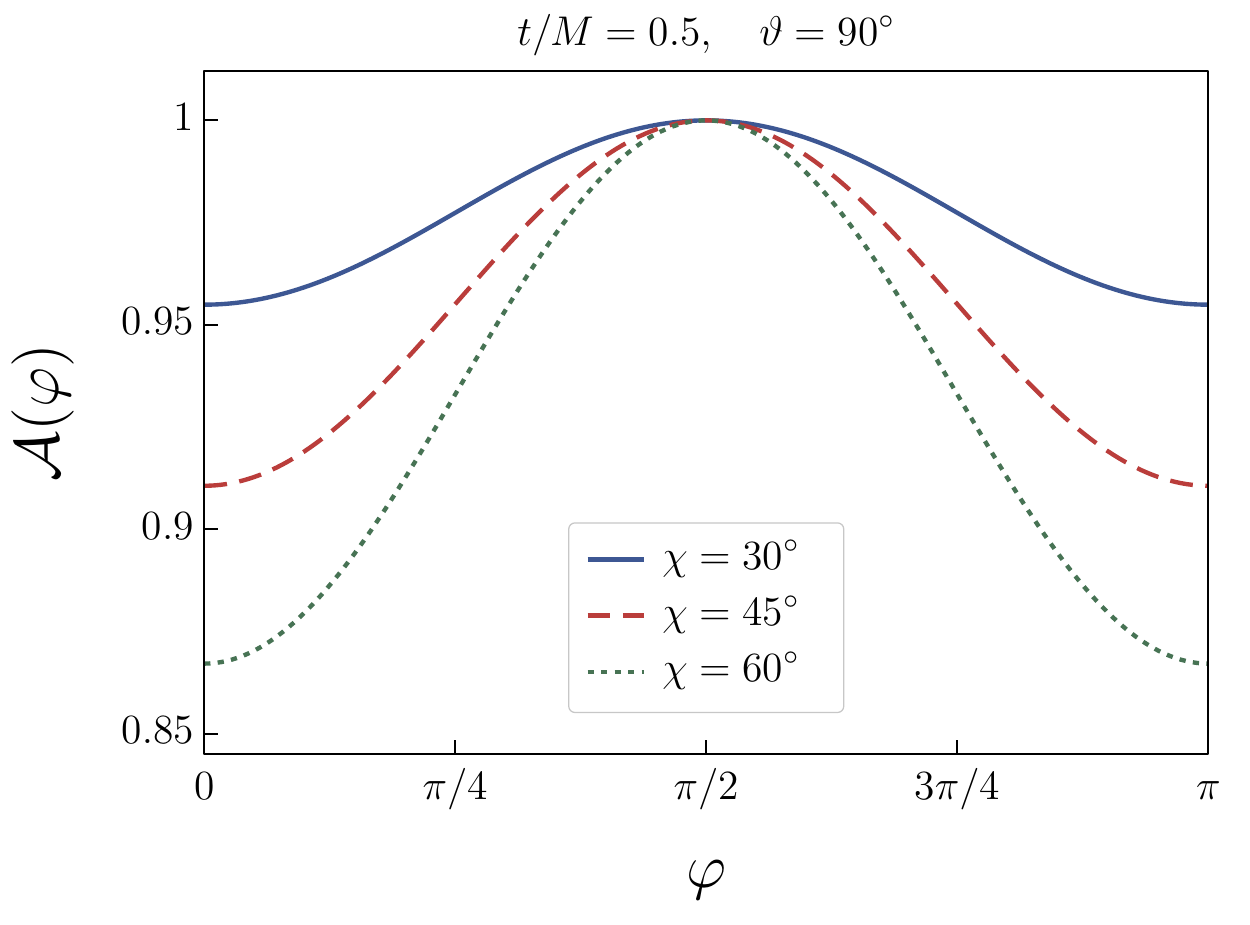}{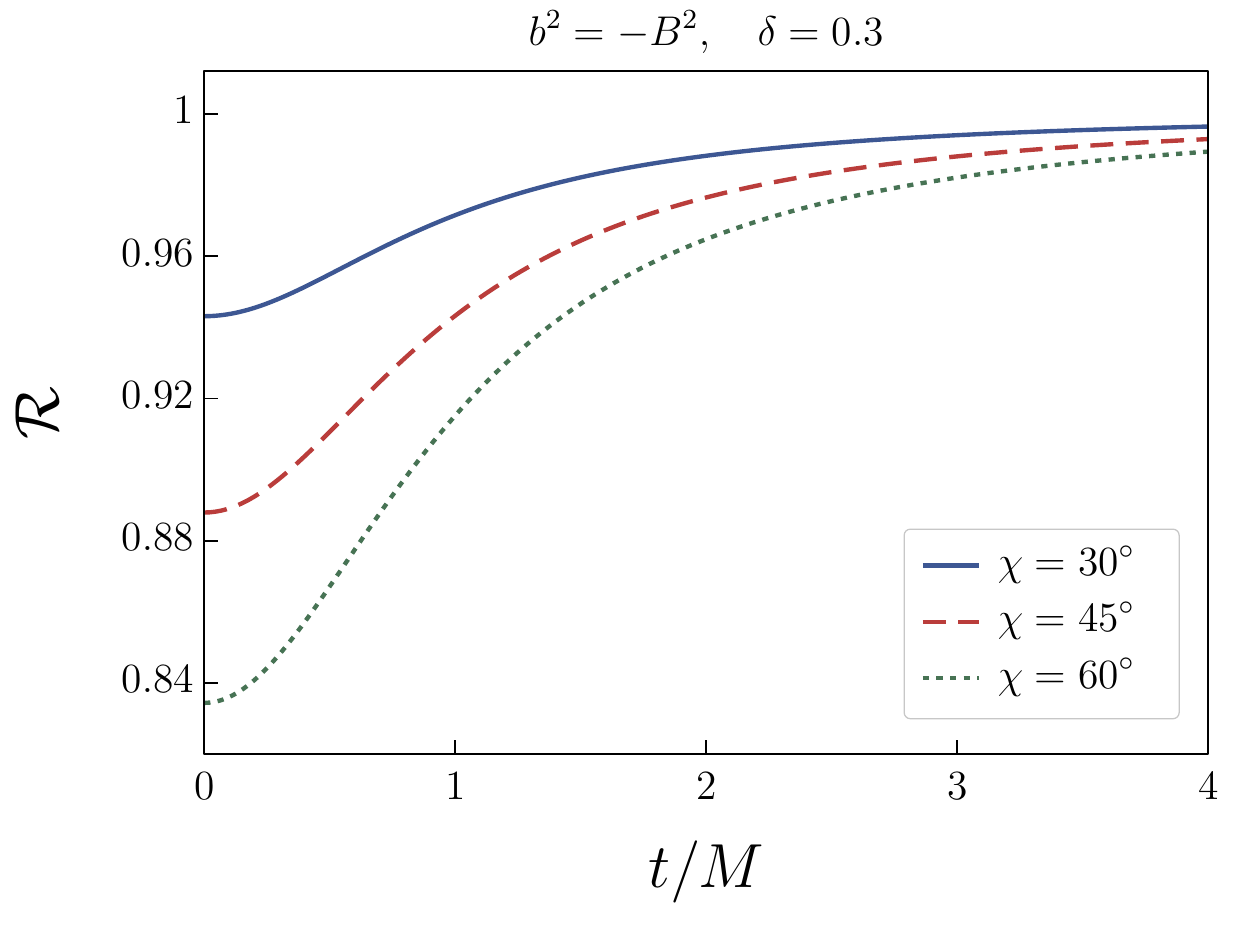}{On the left, the normalized differential cross section varies as the scattering plane rotates about the momentum transfer. On the right, the ratio for two orthogonal planes is shown as a function of the transfer magnitude. The curves correspond to three angles between the transfer and the preferred direction.}{fig:azimuth}

The two limits of the angular modulation follow from $\mathcal D\to-a_0^2$ at small $t$ and $\mathcal D\sim-\alpha c_0t^4$ at large $t$. For $a_0\alpha c_0\ne0$, we obtain
\begin{equation}
 \eta_\chi=
 \begin{cases}
 -\dfrac{\xi B^2\sin^2\chi}{2a_0}+\mathcal O(t^2),& t\to0,\\[6pt]
 -\dfrac{\xi B^2\sin^2\chi}{2\alpha c_0 t^2}
 \big[\alpha+2(1-\xi)\ell\big]+\mathcal O(t^{-4}),& t\to\infty .
 \end{cases}
 \label{eq:asymeta}
\end{equation}
Reducing the deflection angle at fixed high energy probes the first limit. In the second, $\mathcal R-1=2\eta_\chi+\eta_\chi^2$ generically decreases as $t^{-2}$. If $\alpha+2(1-\xi)\ell=0$, the leading term cancels and the difference decreases as $t^{-4}$ for a nonzero directional coupling and $\sin\chi\ne0$. These powers describe the local fourth order theory within the range of validity of the weak field and point source approximations.

In \fig{fig:azimuth} we use the spacelike parameters of \fig{fig:pot}. For the left panel we take $t/M=0.5$ and $\vartheta=90^\circ$. Increasing $\chi$ from $30^\circ$ to $60^\circ$ lowers $\mathcal R$ from $0.955$ to $0.867$. The larger transverse projection of $\mathbf b$ enhances the difference between the two planes. The right panel shows how this difference decreases as the curvature terms of fourth order become dominant.

Finally, the Coulomb interaction changes only the coefficient of $u_\mu$ in Eq.~\eqref{eq:Cscatter}. Provided this coefficient remains nonzero, we account for the charge of the target by replacing $\eta_\chi$ in Eq.~\eqref{eq:azimuth} by
\begin{equation}
 \eta_\chi^{(Z)}=\eta_\chi
 \frac{M_{\rm s}E/(2\mathcal T)}
 {M_{\rm s}E/(2\mathcal T)-4\pi Z\alpha_{\rm em}/t^2}.
 \label{eq:chargedeta}
\end{equation}
For ordinary charged matter this factor strongly suppresses the gravitational modulation. At small transfer, its magnitude is of order $2G_A M_{\rm s}E/(|Z|\alpha_{\rm em})$, where $G_A=1/(16\pi A)$, up to the directional factor from $\mathcal T$. The ratios in \fig{fig:azimuth} refer to the gravitational contribution alone. For a charged target the leading change in the rate is the interference of the two amplitudes, as in the study of graviton exchange in lepton scattering~\cite{Hatta24}.
\section{Bounds from muonic atoms}\label{sec:atoms}
\subsection{The gravitational contribution to the Lamb shift}

Let us consider a negative muon of mass $m_\mu$ bound to a nucleus of mass $m_N$ and charge $Ze$. The index $N$ labels the proton ($p$), the deuteron ($d$) or the alpha particle ($\alpha$). The charge number $Z$ is unity for hydrogen and deuterium and two for helium. The reduced mass $m_{\mathrm r}=m_\mu m_N/(m_\mu+m_N)$ fixes the Bohr radius $a_N=(Z\alpha_{\mathrm{em}}m_{\mathrm r})^{-1}$. For muonic hydrogen, $a_p\simeq285\,\mathrm{fm}$ corresponds to an inverse range of $0.693\,\mathrm{MeV}$. How much of a force acting over this distance survives in the Lamb shift $E_L=E(2P_{1/2})-E(2S_{1/2})$?

In the notation $nL_j$, $n$ is the principal quantum number and $j$ is the total angular momentum of the muon. The letters $S$ and $P$ correspond to orbital angular momenta $l=0$ and $l=1$, respectively. We use the static, spin independent interaction to first order in the rest frame of the atom. Averaging over the orbital projections $m$ selects the monopole, since the spherical harmonics satisfy $\sum_{m=-l}^{l}|Y_{lm}|^2=(2l+1)/(4\pi)$. Moreover, the quadrupole cannot shift either isolated level at this order. Its rank exceeds $2j$ for both states, since $j=1/2$. We therefore use \eq{eq:monopole} for the interval and neglect hyperfine mixing. An analysis of the $2P_{3/2}$ sublevels would also require the quadrupole and the experimental populations of these states.

The massless monopole fixes a universal coupling $G_{\mathrm N}=-\langle R_0\rangle_{\mathbf n}/(8\pi)$, common to all three nuclei. It reduces to $G=1/(16\pi F)$ for $b_\mu=0$. We use the measured Newton constant for this angular average, assuming that the massive terms decay on laboratory scales. In the pole sum, $j$ labels the inverse ranges $\mu_j$. We normalize each residue to the mean massless residue and write $c_j(\mathbf n)=R_j(\mathbf n)/\langle R_0\rangle_{\mathbf n}$. Subtracting the Newtonian monopole gives
\begin{equation}
 \delta\overline V_N(r)=-\frac{G_{\mathrm N}m_\mu m_N}{r}
 \left\langle\sum_{j>0}c_j(\mathbf n)\,e^{-\mu_j(\mathbf n)r}\right\rangle_{\mathbf n}.
 \label{eq:atomV}
\end{equation}

At fixed momentum direction $\mathbf n$, we denote the expectation of $e^{-\mu_j r}/r$ in the Coulomb state with quantum numbers $n$ and $l$ by $I_{nl}(z)$, where $z=a_N\mu_j$. With $\rho=r/a_N$, the radial probability for the $2S$ state is proportional to $\rho^2(2-\rho)^2e^{-\rho}$. Including the Yukawa factor and using $\int_0^\infty \mathrm d\rho\,\rho^k e^{-(1+z)\rho}=k!/(1+z)^{k+1}$ for a nonnegative integer $k$, we find
\begin{equation*}
 I_{2S}(z)=\frac{1}{8a_N}\int_0^\infty\mathrm d\rho\,\rho(2-\rho)^2e^{-(1+z)\rho}
 =\frac{1+2z^2}{4a_N(1+z)^4}.
\end{equation*}
The $2P$ probability contains two additional powers of $\rho$ near the origin. In this case,
\begin{equation}
 I_{2P}(z)=\frac{1}{24a_N}\int_0^\infty\mathrm d\rho\,\rho^3 e^{-(1+z)\rho}
 =\frac{1}{4a_N(1+z)^4}.
 \label{eq:atomI}
\end{equation}
Both expectation values reduce to $1/(4a_N)$ at $z=0$, so the Newtonian term cancels. The minus sign in \eq{eq:atomV} makes the correction to $E_L$ proportional to $I_{2S}-I_{2P}$. It is convenient to write the difference as
\begin{equation*}
 \mathscr W(z)=32a_N\big[I_{2S}(z)-I_{2P}(z)\big]=\frac{16z^2}{(1+z)^4}.
\end{equation*}
With $K_N=G_{\mathrm N}m_\mu m_N/(32a_N)$, the gravitational contribution to the Lamb shift reads
\begin{equation}
 \Delta E_N=K_N\left\langle\sum_{j>0} c_j(\mathbf n)\,
 \mathscr W\big(a_N\mu_j(\mathbf n)\big)\right\rangle_{\mathbf n}.
 \label{eq:atomShift}
\end{equation}
An attractive Yukawa term lowers the $2S$ level more than the $2P$ level and increases the interval, in agreement with Ref.~\cite{MatiasMuon26}. Complex conjugate poles contribute twice the real part of either term. For the principal value prescription giving $\cos(\nu r)/r$, the corresponding weight is $\operatorname{Re}\mathscr W(i\nu a_N)$.

For $z>0$, the logarithmic derivative $\mathrm d\ln\mathscr W/\mathrm d\ln z=2(1-z)/(1+z)$ vanishes at $z=1$. At this maximum $\mathscr W(1)=1$, so $K_N$ is the largest shift produced by a Yukawa term of unit strength. A force of very long range shifts the two levels almost equally. At short range only the $2S$ wave function is nonzero at the origin and the shift decreases as $1/\mu_j^2$. In fact, $\mathscr W(1/z)=\mathscr W(z)$, so two different ranges give the same shift for fixed strength.

\subsection{Cancellation between the massive modes}

Setting $b_\mu=0$ in the action gives the potential in \eq{eq:Stelle}. The tensor and scalar masses are then $m_2=\sqrt{F/\alpha}$ and $m_0=\sqrt{F/[2(3\beta-\alpha)]}$, respectively. We assume real, positive masses. Their strengths relative to the Newtonian term are $-4/3$ and $1/3$. With $z_i=m_i a_N$ for $i=0,2$, \eq{eq:atomShift} yields
\begin{equation}
 \frac{\Delta E_N}{K_N}=\frac{\mathscr W(z_0)-4\mathscr W(z_2)}{3}.
 \label{eq:atomStelle}
\end{equation}
The two contributions cancel when $\mathscr W(z_0)=4\mathscr W(z_2)$. Taking the positive square root and using $\sqrt{\mathscr W(z)}=4/(2+z+z^{-1})$, we find
\begin{equation*}
 z_2+\frac{1}{z_2}=2\left(1+z_0+\frac{1}{z_0}\right).
\end{equation*}
Multiplying by $z_2$ gives a quadratic equation with two positive roots whose product is unity. For $m_0=2\,\mathrm{MeV}$, the larger root gives $m_2=5.78\,\mathrm{MeV}$ in muonic hydrogen, $5.90\,\mathrm{MeV}$ in muonic deuterium and $9.00\,\mathrm{MeV}$ in muonic helium--4, as shown in the left panel of \fig{fig:atom}. The reduced mass and nuclear charge enter both $z_0$ and $z_2$. In this manner, a cancellation in one system need not persist in another.

For a purely spacelike vacuum in the atomic frame, the angular average keeps the dependence on $\delta=\xi B^2/A$. Let $\chi$ denote the angle between $\mathbf n$ and $\mathbf b$. The tensor denominator contains $L_1=A(1+\delta\cos^2\chi)$. It follows from \eq{eq:ranges} that the argument of $\mathscr W$ for the massive tensor pole is $z_M\sqrt{1+\delta\cos^2\chi}$, where $z_M=a_N M=a_N\sqrt{A/\alpha}$. For $A>0$, $\alpha>0$ and $\delta>-1$, the two tensor residues in \eq{eq:spatial} have opposite signs and magnitude $1/(2L_1)$. The massive tensor contribution to \eq{eq:atomShift} is therefore
\begin{equation}
 \frac{\Delta E_N^{(T)}}{K_N}
 =-\frac{\left\langle\mathscr W\big(z_M\sqrt{1+\delta\cos^2\chi}\big)/(1+\delta\cos^2\chi)\right\rangle_{\mathbf n}}
 {\left\langle 1/(1+\delta\cos^2\chi)\right\rangle_{\mathbf n}}.
 \label{eq:atomAxis}
\end{equation}
At fixed $A$ and $\alpha$, the leading term of the weight is independent of $\chi$. Its factor $\langle(1+\delta\cos^2\chi)^{-1}\rangle_{\mathbf n}$ cancels the denominator in \eq{eq:atomAxis}. Expanding the argument for $|\delta|\ll1$ and using $\langle\cos^2\chi\rangle_{\mathbf n}=1/3$, we find
\begin{equation*}
 \frac{\Delta E_N^{(T)}}{K_N}
 =-\mathscr W(z_M)-\frac{\delta}{6}z_M\mathscr W'(z_M)+\mathcal O(\delta^2).
\end{equation*}
The prime denotes differentiation with respect to the argument. To first order, the right hand side equals $-\mathscr W[z_M(1+\delta/6)]$. Since $\mathscr W$ is maximal at unity, the magnitude of the normalized tensor shift peaks at $z_M=1-\delta/6+\mathcal O(\delta^2)$. The height of the maximum is unchanged to this order. The full interval also depends on the scalar poles and on the change of $A=F-\zeta b^2$ at fixed $F$.

\subsection{Comparison with spectroscopy}

A charge radius determined from the same muonic transition would absorb the correction we wish to constrain. We denote the root mean square nuclear charge radius by $r_N$ and its independent estimate by $r_{N,\mathrm{ext}}$. Numbers in parentheses give one standard uncertainty in the last digits. For the proton we take $r_{p,\mathrm{ext}}=0.8406(15)\,\mathrm{fm}$ from electronic hydrogen~\cite{Maisenbacher26}. We obtain $r_{d,\mathrm{ext}}^2$ by adding the electronic isotope difference $3.8207(3)\,\mathrm{fm}^2$ to $r_{p,\mathrm{ext}}^2$~\cite{PartheyHD10,PachuckiHD18,PachuckiMuon24}. Electron scattering gives $r_{\alpha,\mathrm{ext}}=1.681(4)\,\mathrm{fm}$ for the alpha particle~\cite{SickRadius08}.

Following Ref.~\cite{PachuckiMuon24}, we separate the point nucleus prediction $E_{\mathrm{pt}}$ from the finite size term $-C_Nr_N^2$, with $C_N>0$, and denote the remaining nuclear structure correction by $E_{\mathrm{NS}}$. The predicted interval is $E_L^{\mathrm{th}}=E_{\mathrm{pt}}+E_{\mathrm{NS}}-C_Nr_N^2+\Delta E_N$. We denote the measured interval by $E_L^{\mathrm{exp}}$. Subtracting the prediction at the external radius with $\Delta E_N=0$ gives the residual $D_N$. Its standard uncertainty is $\sigma_N$. In this manner,
\begin{align}
 D_N&=E_L^{\mathrm{exp}}-E_{\mathrm{pt}}-E_{\mathrm{NS}}+C_Nr_{N,\mathrm{ext}}^2,\nonumber\\
 \sigma_N^2&=\sigma_{\mathrm{exp}}^2+\sigma_{\mathrm{pt}}^2+\sigma_{\mathrm{NS}}^2+
 C_N^2\sigma^2(r_{N,\mathrm{ext}}^2).
 \label{eq:atomResidual}
\end{align}
The standard uncertainties $\sigma_{\mathrm{exp}}$, $\sigma_{\mathrm{pt}}$ and $\sigma_{\mathrm{NS}}$ refer to the three energy terms in $D_N$, in the order shown. We denote the uncertainty in the squared external radius by $\sigma(r_{N,\mathrm{ext}}^2)$. Within each row of Table~\ref{tab:atom} we treat these inputs as independent Gaussian variables and keep $C_N$ fixed. For deuterium, we add the variance of the electronic isotope difference to $(2r_{p,\mathrm{ext}}\,\sigma(r_{p,\mathrm{ext}}))^2$. Hydrogen and deuterium share the uncertainty in the proton radius. We quote their bounds separately in what follows.

\begin{table}[tbp]
\centering
\caption{Lamb shifts, theoretical contributions, residuals and their uncertainties in meV for three muonic systems~\cite{AntogniniMuon13,PohlMuon16,KrauthMuon21,PachuckiMuon24}. The finite size coefficient is in $\mathrm{meV}/\mathrm{fm}^2$ and the inverse Bohr radius in MeV. Parentheses give one standard uncertainty in the last digits.}
\label{tab:atom}
\small
\setlength{\tabcolsep}{5pt}
\begin{tabular}{lrrrrrrr}
\toprule
System & $a_N^{-1}$ & $E_L^{\mathrm{exp}}$ & $E_{\mathrm{pt}}$ & $E_{\mathrm{NS}}$ & $C_N$ & $D_N$ & $\sigma_N$\\
\midrule
$\mu\mathrm H$ & 0.6930 & 202.3706(23) & 206.0344(3) & 0.0289(25) & 5.2259 & $-0.00004$ & 0.01361\\
$\mu\mathrm D$ & 0.7299 & 202.8785(34) & 228.7740(3) & 1.7503(200) & 6.1074 & $0.00428$ & 0.02554\\
$(\mu\,{}^4\mathrm{He})^+$ & 1.4995 & 1378.521(48) & 1668.491(7) & 9.276(433) & 106.209 & $0.875$ & 1.493\\
\bottomrule
\end{tabular}
\end{table}

The same gravitational interaction acts on the electron~\cite{Spectro20,Lemosssss}. To evaluate its effect on the external radii of hydrogen and deuterium, consider one isotropic Yukawa term with inverse range $\mu\gg Z\alpha_{\mathrm{em}}m_e$. Its dimensionless strength $c$ is measured relative to the Newtonian interaction $-G_{\mathrm N}m_e m_N/r$. Across this range the electronic wave function $\psi_{nS}$ is nearly constant. Since the volume integral of $e^{-\mu r}/r$ is $4\pi/\mu^2$, the leading correction is
\begin{equation*}
 \delta E_{nS}^{(e)}\simeq -\frac{4\pi G_{\mathrm N}m_em_Nc}{\mu^2}\,|\psi_{nS}(0)|^2.
\end{equation*}
A change $\delta r_N^2$ in the squared charge radius shifts the same level by
\begin{equation*}
 \delta E_{nS}^{(\mathrm{size})}=\frac{2\pi Z\alpha_{\mathrm{em}}}{3}\delta r_N^2\,|\psi_{nS}(0)|^2.
\end{equation*}
Equating the two shifts eliminates the wave function. Adding the pole contributions then yields
\begin{equation}
 r_{N,\mathrm{ext}}^2-r_N^2
 \simeq-\frac{6G_{\mathrm N}m_e m_N}{Z\alpha_{\mathrm{em}}}
 \left\langle\sum_{j>0}\frac{c_j}{\mu_j^2}\right\rangle_{\mathbf n}.
 \label{eq:atomElectron}
\end{equation}
An attractive interaction lowers the electronic $S$ levels and reduces the charge radius inferred from spectroscopy. For the hydrogen isotope difference we subtract the two corresponding shifts in \eq{eq:atomElectron}. We assume a negligible correction to the helium charge form factor extracted from scattering.

Substituting $E_L^{\mathrm{th}}$ for $E_L^{\mathrm{exp}}$ in \eq{eq:atomResidual}, we find the shift to be compared with $D_N$,
\begin{equation*}
 \Delta_N^{\mathrm{eff}}=\Delta E_N+C_N(r_{N,\mathrm{ext}}^2-r_N^2).
\end{equation*}
For hydrogen and deuterium, define the dimensionless coefficient $\varepsilon_N=6C_N G_{\mathrm N}m_e m_Na_N^2/(Z\alpha_{\mathrm{em}}K_N)$. For helium we set $\varepsilon_\alpha=0$. To express $C_N$ in $\mathrm{MeV}^3$, we multiply its tabulated value by $10^{-9}(197.32698)^2$, using $\hbar c=197.32698\,\mathrm{MeV\,fm}$. Equations~\eqref{eq:atomShift} and~\eqref{eq:atomElectron} then give the individual $95\%$ interval at fixed pole masses,
\begin{equation}
 \left|K_N\left\langle\sum_{j>0}c_j
 \left[\mathscr W(a_N\mu_j)-\frac{\varepsilon_N}{(a_N\mu_j)^2}\right]\right\rangle_{\mathbf n}
 -D_N\right|\leq 1.96\,\sigma_N .
 \label{eq:atomLimits}
\end{equation}
We apply \eq{eq:atomLimits} to real Yukawa masses between $0.5$ and $10\,\mathrm{MeV}$. Their ranges, from $20$ to $395\,\mathrm{fm}$, exceed the nuclear radii and are much shorter than the electronic Bohr radii. For hydrogen and deuterium the electronic contribution partially cancels the muonic shift of each pole. For ranges comparable to the nuclear radius one must convolve the point source potential with the nuclear mass density~\cite{Huang26}. Corrections to the electronic contact term are of relative order $Z\alpha_{\mathrm{em}}m_e/\mu_j$. Neutron scattering provides complementary tests over part of this interval and at longer ranges~\cite{Pokot06,Nesviz08}. Nuclear binding energies also probe ranges from $1$ to $10\,\mathrm{fm}$~\cite{XuNuclear13}.

\twoplot{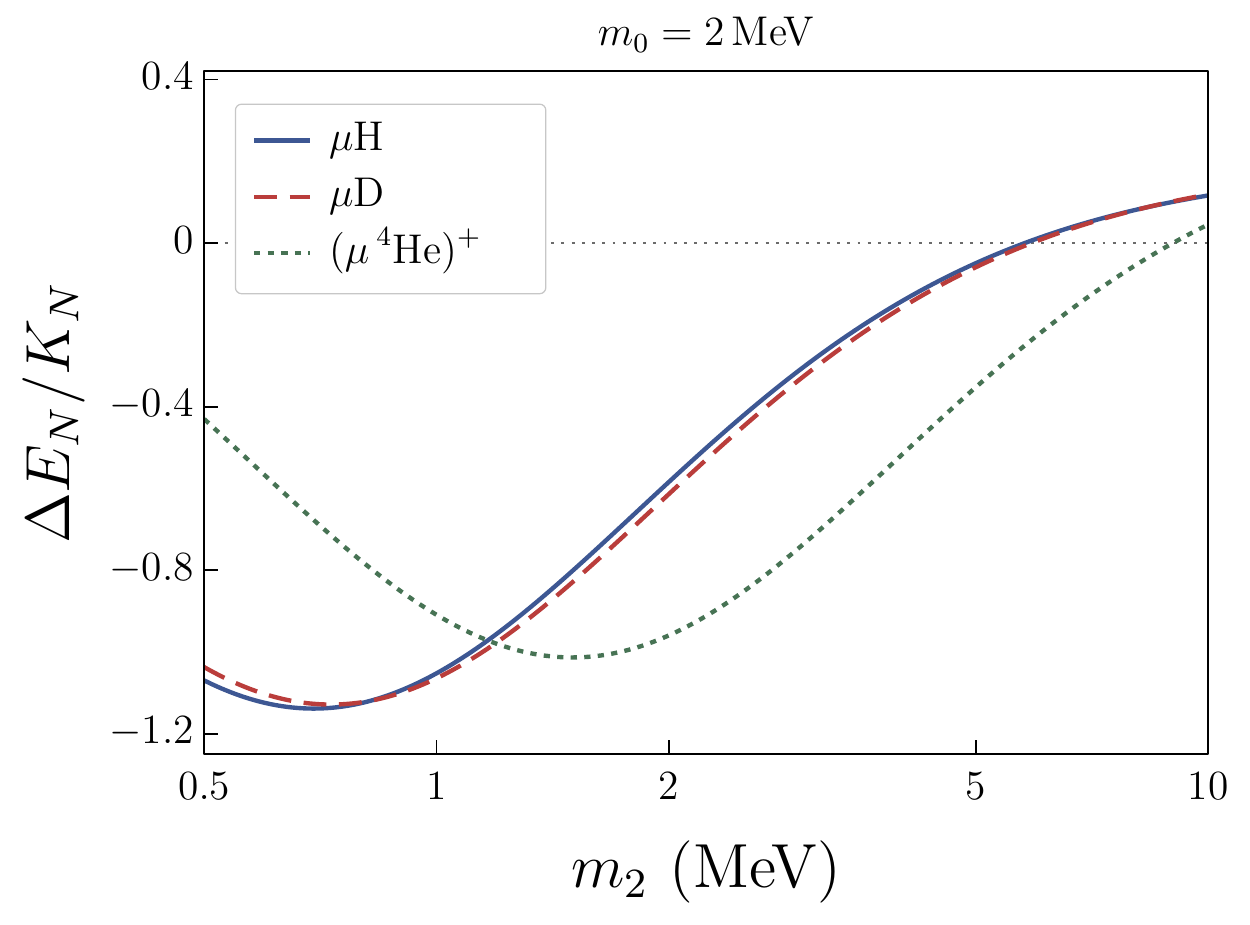}{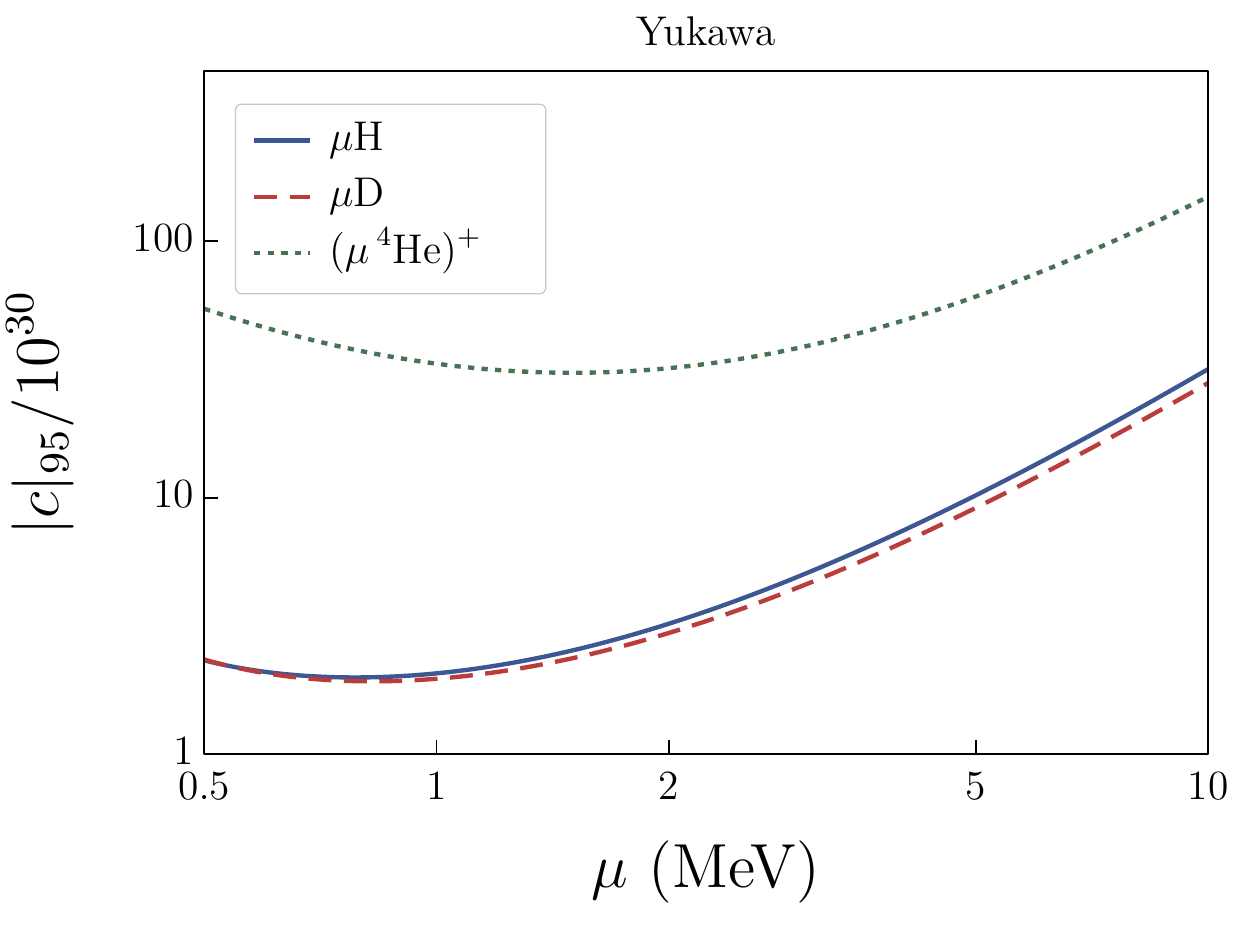}{On the left, the normalized muonic Lamb shift is shown as a function of the tensor mass for a scalar mass of $2\,\mathrm{MeV}$. On the right, the individual $95\%$ upper limits on the magnitude of a single Yukawa strength include the electronic radius corrections for hydrogen and deuterium.}{fig:atom}

We use the mass ratios and fine structure constant of Ref.~\cite{PachuckiMuon24}, with $m_\mu=105.6583755\,\mathrm{MeV}$, $m_e=0.51099895\,\mathrm{MeV}$ and $G_{\mathrm N}=6.70883\times10^{-45}\,\mathrm{MeV}^{-2}$~\cite{CODATA2022mu}. This gives $K_N=(1.44,3.03,12.38)\times10^{-32}\,\mathrm{meV}$ in the order of Table~\ref{tab:atom}. The corresponding electronic coefficients are $\varepsilon_N=(0.07780,0.07782,0)$. For a single Yukawa term of either sign, we denote the larger absolute endpoint of the $95\%$ interval in \eq{eq:atomLimits} by $|c|_{95}$. We obtain
\begin{equation}
 |c|\leq |c|_{95}\equiv\frac{|D_N|+1.96\,\sigma_N}
 {K_N\left|\mathscr W(a_N\mu)-\varepsilon_N/(a_N\mu)^2\right|}.
 \label{eq:atomOne}
\end{equation}
The right panel of \fig{fig:atom} displays $|c|_{95}$ in units of $10^{30}$. For example, the numerator for deuterium is $0.05434\,\mathrm{meV}$. To locate the minimum of the bound, we differentiate the weight in the denominator with respect to $z=a_N\mu$. The maximum of the corrected weight satisfies
\begin{equation*}
 \frac{z^4(z-1)}{(1+z)^5}=\frac{\varepsilon_N}{16}.
\end{equation*}
The electronic term moves the maximum from $z=1$ to $z\simeq1.13$ in both hydrogen and deuterium. Accordingly, the right panel of \fig{fig:atom} gives $|c|\leq1.99\times10^{30}$ at $0.784\,\mathrm{MeV}$ for hydrogen and $|c|\leq1.92\times10^{30}$ at $0.825\,\mathrm{MeV}$ for deuterium. The minimum for helium is $3.07\times10^{31}$ at $1.50\,\mathrm{MeV}$. Its smaller Bohr radius increases the gravitational shift, but the uncertainty in the scattering radius weakens the bound.

Matias \textit{et al.}~\cite{MatiasMuon26} used the difference of squared radii to cancel part of the nuclear uncertainty. We can compare this procedure with the individual limits made possible by the recent electronic determination of $r_p$~\cite{Maisenbacher26}. Let $r_{N,\mu}$ denote the radius inferred from the muonic transition with $\Delta E_N$ set to zero. Then $D_N/C_N=r_{N,\mathrm{ext}}^2-r_{N,\mu}^2$, so that
\begin{equation*}
 \frac{D_d}{C_d}-\frac{D_p}{C_p}
 =(r_d^2-r_p^2)_{\mathrm{ext}}-(r_d^2-r_p^2)_\mu .
\end{equation*}
The common external proton radius drops out. The muonic difference is $3.8200(7)_{\mathrm{exp}}(30)_{\mathrm{th}}\,\mathrm{fm}^2$~\cite{PachuckiMuon24}. Combining its quoted uncertainty, which includes the nuclear correlations, with the electronic isotope uncertainty gives $0.0007(31)\,\mathrm{fm}^2$ for the right hand side. The resulting interval is
\begin{equation}
 \left|\frac{\Delta_d^{\mathrm{eff}}}{C_d}-\frac{\Delta_p^{\mathrm{eff}}}{C_p}
 -0.0007\,\mathrm{fm}^2\right|\leq 0.0061\,\mathrm{fm}^2 .
 \label{eq:isotope}
\end{equation}
At $\mu=0.825\,\mathrm{MeV}$, the predicted isotope difference per unit strength is $2.063\times10^{-33}\,\mathrm{fm}^2$. Using the unrounded uncertainty, we find $|c|\lesssim3.28\times10^{30}$. The subtraction removes part of the force signal along with the common radius. This comparison uses the same muonic transitions as Table~\ref{tab:atom}.

The freedom to vary one strength independently is absent from \eq{eq:Stelle}. For $b_\mu=0$, $0\leq\mathscr W\leq1$ in \eq{eq:atomStelle} implies
\begin{equation*}
 -\frac{4K_N}{3}\leq\Delta E_N\leq\frac{K_N}{3}.
\end{equation*}
Even the largest absolute shift lies about thirty orders of magnitude below the sensitivity of these measurements. The intervals therefore set no lower bound on either mass in the range tested for $b_\mu=0$. For a vector vacuum, \eq{eq:atomLimits} constrains the sum over all poles, including their relative signs.

\subsection{Nearly coincident poles in the spacelike vacuum}

As the scalar poles approach each other, the residues in \eq{eq:sres} are proportional to $1/(\mu_+^2-\mu_-^2)$. Can this enhance the Lamb shift? Let $y_j=\mu_j^2$ and write the corrected weight in \eq{eq:atomLimits} as $f_N(y)=\mathscr W(a_N\sqrt y)-\varepsilon_N/(a_N^2y)$. The angular average $\mathcal I=\langle L_1^{-1}\rangle_{\mathbf n}$ fixes the mean massless residue $-\mathcal I/2$. Using $R_+=-R_-$, we obtain the dimensionless shift
\begin{align}
 \mathcal S_N&\equiv\frac{\Delta_N^{\mathrm{eff}}}{K_N} =-\frac{\langle f_N(y_T)/L_1\rangle_{\mathbf n}}{\mathcal I}
 +\frac{\ell}{2\alpha c_0\mathcal I}
 \left\langle\frac{f_N(y_-)-f_N(y_+)}{y_+-y_-}\right\rangle_{\mathbf n}.
 \label{eq:atomicSpatial}
\end{align}
For $y_+\to y_->0$, the ratio inside the last average tends to $-f_N'(y_-)$, where the derivative is taken with respect to $y$. The divergence of each residue cancels before we average over the direction of momentum transfer.

We can bound the sum for any separation of the poles. Suppose $a_0,\alpha,c_0,L_1>0$ and let all three inverse ranges lie between $\mu_{\min}=0.5\,\mathrm{MeV}$ and $\mu_{\max}=10\,\mathrm{MeV}$ for every direction. With $z=a_N\sqrt y$, differentiation gives
\begin{equation}
 \frac{\mathrm d f_N}{\mathrm d\ln y}=
 \mathscr W(z)\frac{1-z}{1+z}+\frac{\varepsilon_N}{z^2}.
\end{equation}
Since $|1-z|\leq1+z$, both $|f_N|$ and the absolute value of this derivative are bounded by $H_N=1+\varepsilon_N/(a_N\mu_{\min})^2$. Integrating with respect to $\ln y$ between the two roots gives
\begin{align*}
 \left|\frac{f_N(y_-)-f_N(y_+)}{y_+-y_-}\right|
 &\leq H_N\frac{\ln(y_+/y_-)}{y_+-y_-} \leq \frac{H_N}{\sqrt{y_+y_-}} .
\end{align*}
Indeed, for $u=\tfrac12\ln(y_+/y_-)$ the quotient $\ln(y_+/y_-)/(y_+-y_-)$ equals $u/(\sqrt{y_+y_-}\sinh u)$ and $\sinh u\geq u$ for $u\geq0$. The product $y_+y_-=a_0^2/(\alpha c_0)$ is independent of direction by \eq{eq:ranges}. Moreover, the tensor term in \eq{eq:atomicSpatial} is a normalized average with positive weights, up to its overall sign. We find
\begin{equation}
 |\mathcal S_N|\leq H_N\left(1+
 \frac{|\ell|}{2a_0\sqrt{\alpha c_0}\,\mathcal I}\right).
 \label{eq:spatialBound}
\end{equation}

For $\xi\geq0$, $L_1\leq a_0$ in every direction, so $a_0\mathcal I\geq1$. For illustration, we retain only the ratio $\ell/\alpha=11/12$ from \fig{fig:pot} and take the inverse ranges in the spectroscopic interval. Since $c_0/\alpha=19/8$ and $H_d\simeq1.166$, \eq{eq:spatialBound} gives $|\mathcal S_d|\leq1.52$.

The mass interval itself provides a bound for either sign of $\xi$. For momentum parallel to the vacuum, $Y=0$ and the polynomial $-\mathcal D$ in \eq{eq:staticden} factorizes as $(a_0+\alpha\mathbf q^2)(a_0+c_0\mathbf q^2)$. In this manner, the ratio $\varrho=\sqrt{c_0/\alpha}$ of the two inverse ranges in this direction lies between $1/20$ and $20$. Using $c_0=\alpha+3\ell/2$, we obtain
\begin{equation*}
 \frac{|\ell|}{2\sqrt{\alpha c_0}}=\frac{|\varrho-\varrho^{-1}|}{3}\leq6.65 .
\end{equation*}
The relation $L_1=\alpha y_T$ gives $L_1\leq\alpha\mu_{\max}^2$. Along the vacuum $L_1=a_0$, so $a_0\geq\alpha\mu_{\min}^2$. It follows that $1/(a_0\mathcal I)\leq(\mu_{\max}/\mu_{\min})^2=400$. Even this conservative estimate gives $|\mathcal S_d|<3.11\times10^3$, whereas the deuterium interval allows magnitudes up to $1.79\times10^{30}$. To bound the muonic shift itself, we omit the electronic correction by setting $\varepsilon_N=0$ in \eq{eq:spatialBound}. For each of the three nuclei, $|\Delta E_N|\leq 2661 K_N$. Even for helium, which has the largest $K_N$, this upper bound is below $3.30\times10^{-28}\,\mathrm{meV}$. Bringing the two scalar poles together cannot produce a detectable shift in this domain.
\section{Conclusions}\label{sec:conclusion}

We derived the static interaction and the elastic scattering amplitudes from the same metric response. The coefficient of $R^2$ changed the scalar part of the interaction while leaving both tensor frequencies unaltered.

For spacelike and null vacua, the residues cancelled the Newtonian singularity separately in each direction of momentum transfer. The potential had a common slope at the origin, and the first anisotropic term was quadratic in the separation. At large distances, the axial and equatorial potentials differed in magnitude by $14.02\%$ and $19.22\%$ in the spacelike and null examples, respectively. In the former case, we also obtained a quadrupolar term proportional to $\delta/r^3$. The first dispersive correction to the light tensor mode was of second order in $\delta$.

In the timelike rest frame, the divergence of the vector equation left the static norm fluctuation undetermined. For $B>0$, $A>B^2/4$, $\lambda>0$, $\alpha>0$ and $3\beta>\alpha$, the coupled static determinant had at least one negative real root. A nonzero residue at this root gave an oscillatory interaction under the principal value prescription. For $\zeta=0$, the amplitude of this term vanished quadratically as $\xi$ approached $1/2$ in the family of \fig{fig:timeprofiles}. The associated wave number remained finite.

For a fixed beam at small momentum transfer, the ratio of the differential cross sections at $\phi=0$ and $\phi=\pi$ differed from unity by $2\delta\sin(2\psi)\sin\vartheta$ to first order in $\delta$. For a beam inclined by $45^\circ$ and a deflection of $90^\circ$, the ratio of the nonrelativistic differential cross sections was the fourth power of the axial to equatorial potential ratio at large distances. We found the same axial to equatorial ratio for the long wavelength speeds of the light tensor mode in the source frame. The first correction to the scattering relation depended on the scalar response and was quadratic in the momentum transfer.

Rotating the scattering plane at fixed transfer left the nonrelativistic amplitude unchanged. For ultrarelativistic electrons, however, the ratio for two orthogonal planes retained the scalar denominator while the common tensor factor cancelled. The Coulomb amplitude strongly suppressed this angular variation for a charged target.

Finally, muonic deuterium gave the strongest individual limit on a freely varying Yukawa strength near $0.83\,\mathrm{MeV}$. For the spacelike vacuum, the sum of the two scalar contributions remained finite when the pole masses coincided. With positive $a_0$, $\alpha$, $c_0$ and $L_1$ and all three inverse ranges between $0.5$ and $10\,\mathrm{MeV}$ in every direction, we obtained $|\mathcal S_d|<3.11\times10^3$. The spectroscopic limit was of order $10^{30}$. Within this domain the muonic data placed no separate lower bound on the pole masses.

\section*{Acknowledgments}
A. A. Ara\'ujo Filho acknowledges financial support from the Conselho Nacional de Desenvolvimento Cient\'ifico e Tecnol\'ogico (CNPq), Grant No.~150223/2025-0.

\section*{Data availability}
Section~\ref{sec:atoms} and Table~\ref{tab:atom} give the spectroscopic inputs. The \textit{Mathematica} programs and numerical data are available from the authors upon reasonable request.

\renewcommand{\baselinestretch}{1.0}\normalsize
\bibliography{bib}
\end{document}